\documentclass[a4paper,10pt]{article}
\usepackage[english]{babel}
\usepackage{jheppub}
\usepackage[T1]{fontenc} 
\usepackage{graphicx}
\usepackage{amsmath}
\usepackage{color}
\usepackage{xpatch}
\usepackage{caption}
\usepackage{subcaption}
\usepackage{slashed}
\usepackage{tikz}
\usepackage{multicol}
\usepackage{multirow}
\usepackage{hyperref}
\usepackage[capitalise]{cleveref}
\usepackage{makecell}
\usetikzlibrary{decorations.pathreplacing}
\usepackage[normalem]{ulem}

\newcommand{\eps}{\ensuremath{\epsilon}}

\newcommand{\as}{{\alpha_s}}

\def\vareps{\varepsilon}
\newcommand{\GammaBold}{\mathbf{\Gamma}}
\newcommand{\GammaPrime}{\Gamma^\prime}
\def\mtset{\vec{x}_4}

\def\cD{\mathcal{D}}
\def\cH{\mathcal{H}}
\def\cS{\mathcal{S}}

\def\cT{\mathcal{T}}
\def\cM{\mathcal{M}}
\def\cA{\mathcal{A}}
\def\cF{\mathcal{F}}
\def\cO{\mathcal{O}}
\def\cR{\mathcal{R}}

\def\dZ{\delta Z}
\def\dk#1{\frac{\mathrm{d}^d k_{#1}}{\mathrm{i} \pi^{d/2} }}

\def\la{\langle}
\def\ra{\rangle}
\def\spA#1#2{\la#1#2\ra}
\def\spB#1#2{[#1#2]}
\def\spAB#1#2#3{\la#1|#2|#3]}

\def\spBB#1#2#3#4{[#1|#2|#3|#4]}
\def\tr{\mathrm{tr}}
\def\fl#1{#1^\flat}

\def\pol{\mathrm{pol}}
\def\GeV{\mathrm{GeV}}
\def\campind{r}

\def\tbgw{0\to t\bar{b}gW}
\def\tbgvl{0\to t\bar{b}g\bar{\nu}\ell}

\def\colhelsumpol{\underset{\mathrm{colour}}{\overline{\sum}}\;\underset{h_2 h_3 h_4 h_5}{\sum}}

\def\ren{\mathrm{ren}}
\def\mren{\mathrm{mren}}
\def\mct{\mathrm{mct}}

\def\zir{\mathbf{Z}}
\def\logA{\mathcal{L}_{23}}
\def\logB{\mathcal{L}_{13}}
\def\logC{\mathcal{L}_{12}}
\def\logM{\mathcal{L}_{m}}
\def\lmur{\log(\mu_R^2)}
\def\lmurp#1{\log^{#1}(\mu_R^2)}

\def\qqqqquad{\qquad\qquad\qquad\qquad\qquad}
\def\nn{\nonumber\\}

\newcommand{\topo}[1]{%
  \begin{subfigure}[t]{0.24\textwidth}
    \centering
    \textbf{#1}\\[2pt]
    \includegraphics[width=\linewidth]{figs/#1}
  \end{subfigure}}
  
\allowdisplaybreaks[4]

\title{Two-loop QCD helicity amplitudes for jet radiation in top-quark decay}

\author[a,b]{Colomba Brancaccio,}
\author[c,d]{Heribertus Bayu Hartanto}
\affiliation[a]{Max-Planck-Institut für Physik, Boltzmannstr. 8, 85748 Garching, Germany}
\affiliation[b]{Max Planck-IAS-NTU Center for Particle Physics, Cosmology and Geometry}
\affiliation[c]{Asia Pacific Center for Theoretical Physics, Pohang, 37673, Korea}
\affiliation[d]{Department of Physics, Pohang University of Science and Technology, Pohang, 37673, Korea}

\emailAdd{
	colomba@mpp.mpg.de, 
	bayu.hartanto@apctp.org
}
 
\preprint{MPP-2026-229}
 
\abstract{
We compute the helicity amplitudes for top-quark decay with the emission of an additional jet at two-loop order in perturbative QCD, including the
leptonic decay of the off-shell $W$ boson. These amplitudes constitute one of the key ingredients for the next-to-next-to-leading order
(NNLO) QCD description of $t\bar{t}j$ production at the LHC with top-quark decays included in the narrow-width approximation. We express the
mass-renormalised helicity amplitudes analytically in terms of master integrals and evaluate the finite remainders numerically. The master-integral
coefficients are reconstructed analytically using finite-field techniques, while the master integrals themselves are evaluated numerically by solving
their differential equations with the generalised series expansion method. 
We provide a script for the numerical evaluation of the helicity finite remainders and hard functions, 
which retains the full top-quark polarisation information and is suitable for
phenomenological applications, either through the construction of interpolation grids or through event reweighting.
}

\date{}
\begin{document}
\maketitle
\flushbottom

\section{Introduction}

The top-quark sector offers a unique opportunity to test the Standard Model (SM) with high precision and to search for physics beyond it. The large
data set collected at the LHC now allows for the measurement of high-multiplicity
processes involving top quarks in the final state, in particular
$2\to3$ scattering processes such as 
$t\bar{t}+j$~\cite{CMS:2024ttj,ATLAS:2024xkd},
$t\bar{t}+\gamma$~\cite{CMS:2022lmh,ATLAS:2024hmk},
$t\bar{t}+W$~\cite{CMS:2022tkv,ATLAS:2024moy},
$t\bar{t}+Z$~\cite{CMS:2024ttZ,ATLAS:2023eld}
and $t\bar{t}+H$~\cite{CMS:2024ttH,ATLAS:2024ttH}.
The upcoming high-luminosity phase
of the LHC is expected to further improve the experimental accuracy for this
class of processes, requiring the theoretical predictions to keep pace. Recent theoretical progress has enabled the
computation of several of these processes~\cite{Badger:2025ilt, Buonocore:2023ljm,Becchetti:2026awn,Catani:2022mfv,Devoto:2024nhl,Biello:2026nhj} at next-to-next-to-leading order (NNLO) in QCD, building on recent advances in the
computation of two-loop five-point amplitudes with massive propagators~\cite{Badger:2022mrb,  Bera:2025upg, Badger:2022hwf,Badger:2024fgb, Badger:2024gjs, Badger:2025ljy, Buccioni:2023okz, FebresCordero:2023pww, Agarwal:2024jyq, Becchetti:2025osw, Becchetti:2025qlu, Becchetti:2026yxl, Bera:2026qxx, Chen:2026bxb}. 

The production of a top-quark pair in association with a jet at the LHC is of particular interest. While $t\bar{t}$ production is the main production channel of top quarks at the LHC, a large fraction of these events is accompanied by additional jet radiation~\cite{CMS:2014mvm}. Moreover, higher-order calculations for $t\bar{t}j$ are of central interest for
determining the top-quark mass: the normalised differential cross section in
the invariant mass of the $t\bar{t}j$ system shows an enhanced sensitivity to
$m_t$ compared to inclusive $t\bar{t}$ production~\cite{Alioli:2013mxa,Bevilacqua:2017ipv,Alioli:2022lqo}, and it has indeed been used by the
ATLAS and CMS collaborations to extract the top-quark pole mass~\cite{ATLAS:2015pfy,ATLAS:2019guf,CMS:2022emx}. In addition,
$t\bar{t}$ production in association with jets constitutes a major background
in many Higgs-boson studies, for instance in measurements of Higgs-boson
production via vector-boson fusion in the $H\to WW^{*}$ decay channel, where
additional jet radiation in $t\bar{t}$ events can mimic the characteristic
forward tagging jets. It is likewise an important background in searches for
physics beyond the SM: owing to the neutrinos from leptonic $W$-boson decays,
$t\bar{t}+$jets events produce final states with multiple jets and missing
transverse momentum, which closely mimic the signatures expected in, for
example, searches for supersymmetric top-quark partners and dark-matter
production.

Theoretical predictions for $t\bar{t}j$ production at the LHC at next-to-leading
order (NLO) accuracy have been available for more than fifteen years~\cite{Dittmaier:2007wz,Dittmaier:2008uj}, 
including modelling of the top-quark decays with different approaches~\cite{Melnikov:2010iu,Melnikov:2011qx,Bevilacqua:2015qha,Bevilacqua:2016jfk,Kardos:2011qa,Alioli:2011as}.
Very recently, an NNLO QCD computation of
$t\bar{t}j$ production has become available for stable top quarks~\cite{Badger:2025ilt}. In that
calculation, the cancellation of infrared singularities is handled using the
sector-improved residue subtraction scheme (STRIPPER)~\cite{Czakon:2010td,Czakon:2014oma,Czakon:2019tmo}, 
and the analytic form of the two-loop five-point amplitude in the leading-colour approximation~\cite{Badger:2022mrb,Badger:2022hwf,Badger:2024fgb,Badger:2024gjs,Badger:2025ljy}
has been employed.
In order to provide a more realistic description of the $t\bar{t}j$ final state at NNLO QCD
accuracy, the top-quark decays must be incorporated. This can be done
efficiently by employing the narrow-width approximation (NWA)~\cite{Fadin:1993kt,Fadin:1993dz,Melnikov:2009dn,Campbell:2012uf,Czakon:2020qbd}, in which the
limit $\Gamma_t/m_t \to 0$ is taken and the cross section factorises into
production and decay stages. In this framework, the additional jet can be
emitted either in the production or in the decay of the top quarks, and
studies at NLO QCD have shown that jet radiation in the decays can have a
significant impact on the total cross section and on kinematic
distributions~\cite{Melnikov:2011qx}. At NNLO, one of the contributions is therefore the one
in which the $t\bar{t}$ pair is produced at LO, without additional
radiation, and the jet is emitted in the decay of the top (or antitop)
quark, $t\to bWg$, which has to be described at NNLO in QCD. While the
real--virtual and double-real corrections to this decay involve only
one-loop and tree-level amplitudes, which can be obtained with existing
tools, the two-loop helicity amplitudes for $t\to bWg$ are the missing
ingredient and the subject of this work.

The two-loop amplitudes for the $t \to bWg$ decay have been considered
previously in a different context, namely the
$bg \to tW$ scattering process~\cite{Chen:2021gjv,Chen:2022yni,Chen:2022pdw,Chen:2022wiu}, where the
two-loop contributions are a necessary ingredient for the NNLO QCD corrections to $tW$ production at the LHC.
The two processes, $t \to bWg$ and $bg \to tW$, are related by crossing of the external momenta, but they probe different physical regions of
phase space. In the existing two-loop computation for
$bg \to tW$~\cite{Chen:2022wiu}, a numerical grid (available upon request) was produced for the unpolarised matrix element
at a fixed value of the on-shell $W$-boson mass. To retain the
top-quark spin correlations in the NWA calculation, and to allow full
flexibility in a future NNLO QCD calculation of $t\bar{t}j$ production in the NWA,
in this work we compute the two-loop helicity amplitudes for jet radiation in
top-quark decay, including the off-shell $W$-boson decay and treating the bottom quark as massless. We also
derive analytic expressions for the two-loop helicity amplitudes in terms of
master integrals. Together with a numerical evaluation script, these expressions allow
flexible use in cross-section computations.
Furthermore, these two-loop amplitudes also enter the computation of the differential top-quark decay width at next-to-next-to-next-to-leading order (N3LO) in QCD~\cite{Chen:2023dsi,Chen:2023osm}.

This paper is organised as follows. In \cref{sec:amps}, we discuss the
partial-amplitude decomposition, the construction of the helicity amplitudes,
and the subtraction of ultraviolet (UV) and infrared (IR) singularities, which
allows the extraction of the finite remainders. In \cref{sec:MIs}, we present
our strategy for evaluating the master integrals. Our numerical results are
presented in \cref{sec:results}, and we conclude in \cref{sec:conclusions}.

\section{Helicity amplitudes}
\label{sec:amps}

We consider the top-quark decay process with gluon radiation
\begin{align}
	& 0 \rightarrow t(p_1) + \bar{b}(p_2) + g(p_3) + W^-(p_W) \nonumber  \,, \\[-0.75ex]
	& \hspace{4.9cm} \raisebox{1.3ex}{|}\hspace{-0.175cm}\rightarrow \bar\nu(p_4) +\ell(p_5)
	\label{eq:processdefinition}
\end{align}
where the off-shell $W$-boson decay to leptons is taken into account and the bottom quark is treated as massless. We use an all-outgoing convention for the external momenta,
which satisfy momentum conservation and the on-shell conditions as follows
\begin{equation}
\sum_{i=1}^{5} p_i = 0, \qquad p_1^2 = m_t^2\,,\quad p_2^2 = p_3^2 = p_4^2 = p_5^2 = 0\,.
\end{equation}
Here the momentum of the $W$ boson is the sum of the neutrino and charged-lepton momenta, $p_W = p_4+p_5$, and $m_t$ is the mass of the top quark.
We choose the scalar invariants in the five-point process as
\begin{equation}
\vec{d}_5 = (d_{12}, d_{23}, d_{34}, d_{45}, d_{15},m_t^2) \,, 
\label{eq:5ptinvariants}
\end{equation}
where $d_{ij} = p_i \cdot p_j$. We introduce a subset of scalar invariants corresponding to 
the four-point process $\tbgw$
\begin{equation}
\vec{d}_4 = (d_{12}, d_{23}, s_W, m_t^2) \,, 
\label{eq:4ptinvariants}
\end{equation}
where $s_W = p_W^2 = 2 d_{45}$.
In the all-outgoing convention, the decaying antitop quark carries the
physical momentum $-p_1$, so that the physical region of the radiative decay
$\bar t(-p_1)\to \bar b(p_2)+g(p_3)+W^-(p_W)$ corresponds to $p_1^0<0$ and
positive energies for all other particles. Denoting by $P_i\in\{p_1,p_2,p_3,p_W\}$
the four external momenta, this region is defined by the sign conditions
\begin{equation}
  p_2\cdot p_3>0\,,\quad p_2\cdot p_W>0\,,\quad p_3\cdot p_W>0\,,\quad
  p_1\cdot p_2<0\,,\quad p_1\cdot p_3<0\,,\quad p_1\cdot p_W<0\,,
  \label{eq:physregsigns}
\end{equation}
together with the Gram-determinant inequalities
\begin{equation}
  G(P_i)\ge 0\,,\qquad G(P_i,P_j)<0\,,\qquad G(P_i,P_j,P_k)>0\,,
  \label{eq:physreg}
\end{equation}
for all distinct $i,j,k$, where $G(P_1,\dots,P_n)=\det(P_i\cdot P_j)$.

In this paper, we focus on the $\tbgvl$ process defined in
\cref{eq:processdefinition}. The amplitudes for the conjugated process,
\begin{align}
  & 0 \rightarrow \bar{t}(p_1) + b(p_2) + g(p_3) + W^+(p_W) \,, \nonumber \\[-0.75ex]
  & \hspace{4.9cm} \raisebox{1.3ex}{|}\hspace{-0.175cm}\rightarrow \nu(p_4) + \bar\ell(p_5) 
  \label{eq:conjugatedprocessdefinition}
\end{align}
can be obtained from those of \cref{eq:processdefinition} by CP conjugation, 
as detailed in the following subsection.

\subsection{Partial amplitudes}
\label{sec:partialamps}

The colour decomposition of the $L$-loop $\tbgvl$ helicity amplitude is given by
\begin{equation}
  \cM^{(L)}_5\big(1_t^{h_1},2_{\bar{b}}^{h_2},3_g^{h_3},4_{\bar\nu}^{h_4},5_\ell^{h_5}\big)
  = \frac{g_W^2 \bar g_s}{\sqrt{2}} \, n^L \,
    \bigg(\frac{\bar\alpha_s}{4\pi}\bigg)^L \left( t^{a_3} \right)^{\;\bar{i}_2}_{i_1} \,
    \cA^{(L)}_5\big(1_t^{h_1},2_{\bar{b}}^{h_2},3_g^{h_3},4_{\bar\nu}^{h_4},5_\ell^{h_5}\big) \,,
\end{equation}
where $n = (4\pi)^\eps e^{-\eps \gamma_E}$, and $t^{a}$ are the fundamental
generators of $SU(N_c)$, normalised as $\tr(t^a t^b) = \delta^{ab}/2$. Here $h_i$
denotes the helicity of particle $i$, while $g_W$ and
$\bar{\alpha}_s = \bar{g}_s^2/(4\pi)$ are the weak and the bare strong coupling
constants, respectively. 
We take the CKM matrix to be diagonal, so that the matrix element $V_{tb} = 1$. The renormalisation scale is set to $\mu_R = 1$ throughout the amplitude computation.
We adopt the 't~Hooft--Veltman (tHV) scheme, where external
momenta and polarisations are four-dimensional and loop momenta live in
$d = 4 - 2\eps$ dimensions.

The five-point partial amplitude $\cA^{(L)}_5$ can be
further decomposed according to its dependence on the number of colours $N_c$,
the number of closed light-quark loops $n_l$, and the number of closed
heavy-quark loops $n_h$. The physical values are $n_l = 5$ and $n_h = 1$.
At one and two loops, the decomposition is given by
\begin{subequations}
\label{eq:ampNcNfdecomposition}
\begin{align}
\cA_5^{(1)} &= N_c A_5^{(1),N_c} + \frac{1}{N_c}  A_5^{(1),1/N_c} \,, \\
\cA_5^{(2)} &= N_c^2 A_5^{(2),N_c^2} + A_5^{(2),1} + \frac{1}{N_c^2} A_5^{(2),1/N_c^2}
            + N_c n_l A_5^{(2),N_c n_l} + \frac{n_l}{N_c} A_5^{(2),n_l/N_c} \nonumber \\
          & \quad  + N_c n_h A_5^{(2),N_c n_h} + \frac{n_h}{N_c} A_5^{(2),n_h/N_c} \,.
\end{align}
\end{subequations}

The $\tbgvl$ helicity amplitude can be factorised into the four-point $W$ production component and the $W\to\bar\nu\ell$ decay current 
\begin{equation}
        \cA^{(L)}_5\big(1_t^{h_1},2_{\bar{b}}^{h_2},3_g^{h_3},4_{\bar\nu}^{h_4},5_\ell^{h_5}\big) = 
	\cA^{(L)\mu}_4 \big(1_t^{h_1},2_{\bar{b}}^{h_2},3_g^{h_3},W\big) \; \cD_{\mu}(W\to\bar\nu\ell) \; P_W(s_W) \,,
\end{equation}
where
\begin{equation}
	\cD_{\mu}(W\to\bar\nu\ell) = \spAB{5}{\gamma_\mu}{4} \,,
\end{equation}
and the $W$ boson propagator is defined by
\begin{equation}
	P_W(s) = \frac{1}{s-\mu_W^2}\,,
\label{eq:Wpropagator}
\end{equation}
with $\mu_W$ the $W$-boson mass.

To compute the four-point $W$ production helicity amplitudes, we first decompose them into helicity form factors using 
a four-dimensional basis of spanning vectors $\xi_i$ as follows
\begin{equation}
  \cA^{(L)\mu}_4 \big(1_t^{h_1},2_{\bar{b}}^{h_2},3_g^{h_3},W\big) = 
        \sum_{i=1}^{4} \alpha_i^{(L)}\big(1_t^{h_1},2_{\bar{b}}^{h_2},3_g^{h_3},W\big) \, \xi_i^\mu \,,
\label{eq:A4mu_decomposition}
\end{equation}
where
\begin{equation}
    \xi_1^\mu = p_1^\mu,\qquad 
    \xi_2^\mu = p_2^\mu,\qquad 
    \xi_3^\mu = p_3^\mu,\qquad   
        \xi_4^\mu = \frac{\spAB{3}{1}{2}\spAB{2}{\gamma^\mu}{3}}{4 d_{23}} - \frac{\spAB{2}{1}{3}\spAB{3}{\gamma^\mu}{2}}{4 d_{23}}.
	\label{eq:spanningvectors}
\end{equation}
The vector $\xi_4$ is spurious and orthogonal to the other three physical spanning vectors $\xi_{1,2,3}$.
The helicity form factors $\alpha_i^{(L)}$ are then obtained by
\begin{equation}
\alpha_i^{(L)} = \sum_{j} \left(\Delta^{-1}\right)_{ij} \; \tilde\cA^{(L)}_{4,j} \,,
\end{equation}
where
\begin{align}
	\Delta_{ij} & = \xi^\dagger_i \xi_j \,, \\
	\tilde\cA^{(L)}_{4,i} & = \xi_i^\dagger \cdot \cA^{(L)}_4 \,. \label{eq:contracted4ptamp}
\end{align}
$\tilde\cA^{(L)}_{4,i}$ are the \textit{contracted four-point helicity amplitudes}, which we compute using the massive spinor helicity formalism of Ref.~\cite{Kleiss:1985yh}.
Specifically, in this formalism, the top-quark momentum is decomposed in terms of two massless momenta, $p_1^{\flat}$ and $\eta$,
\begin{equation}
	p_1^\mu = p_1^{\flat,\mu} + \frac{m_t^2}{2 p_1^{\flat} \cdot \eta} \eta^\mu \,,
	\label{eq:massivemomdecomposition}
\end{equation}
where $\eta^\mu$ is an arbitrary reference momentum. The top-quark spinor is then constructed as
\begin{equation}
	\bar{u}_+(p_1,m_t,\eta) = [1^\flat| +  \frac{m_t}{\spA{\eta}{1^\flat}} \la\eta| \,, \qquad\qquad
	\bar{u}_-(p_1,m_t,\eta) = \la 1^\flat| +  \frac{m_t}{\spB{\eta}{1^\flat}} [\eta| \,.
	\label{eq:massivespinors}
\end{equation}
From \cref{eq:massivespinors} we see that the $+$ and $-$ massive spinors are related by
\begin{equation}
	\bar{u}_-(p_1,m_t,\eta) = \frac{\spA{1^\flat}{\eta}}{m_t} \; \bigg(\bar{u}_+(p_1,m_t,\eta)\bigg|_{p_1^\flat\leftrightarrow \eta} \bigg) \,.
        \label{eq:massivespinorrelation}
\end{equation}
Within this massive spinor helicity formalism the contracted four-point helicity amplitude $\tilde\cA^{(L)}_{4,i}$ has an explicit dependence on the reference vector $\eta$.

For the next step, we construct a representation of the helicity amplitudes
that depends only on the four-point external kinematics. To
this end, we further decompose $\tilde\cA^{(L)}_{4,i}$ by expanding its
dependence on the reference spinor $\eta$ in the basis
$\{\spA{\eta}{2}, \spA{\eta}{3}\}$:
\begin{align}
        \tilde\cA^{(L)}_{4,i}\big(1_t^{+},2_{\bar{b}}^{+},3_g^{h_3},W;\eta\big) & = m_t^2 \frac{\Phi^{h_3}}{\spA{\fl{1}}{\eta}} \frac{\spBB{2}{3}{1}{2}}{4d_{23}^2}
 \bigg[
        \spA{\eta}{2} \, \tilde\cA^{(L),[2]}_{4,i} \big(1_t^{+},2_{\bar{b}}^{+},3_g^{h_3},W\big) \nonumber \\
& \qquad + \frac{\spA{\eta}{3}\spAB{2}{1}{3}}{2d_{23}} \, \tilde\cA^{(L),[3]}_{4,i} \big(1_t^{+},2_{\bar{b}}^{+},3_g^{h_3},W\big)
 \bigg] \,.
\label{eq:spindecomposition}
\end{align}
The coefficients $\tilde\cA^{(L),[\campind]}_{4,i}$, with $\campind=2,3$, are the
\textit{contracted four-point helicity sub-amplitudes}, which are the central
objects of this paper. In \cref{eq:spindecomposition}, the helicity of the
antibottom quark, $h_2$, is fixed to $+$ by the $V-A$ coupling of the $W$
boson, while the spin label of the top quark, $h_1$, is chosen to be $+$. The
configuration with $h_1=-$ can be obtained by applying
\cref{eq:massivespinorrelation}. 
The factor $\Phi^{h_3}$ carries the little-group weight of the gluon and depends on its helicity $h_3$. It is given by
\begin{equation}
\Phi^{+} = \frac{\spAB{2}{1}{3}}{\spA{2}{3}} \,, \qquad
\Phi^{-} = \frac{\spAB{3}{1}{2}}{\spB{2}{3}} \,.
\end{equation}
We note that the prefactors are chosen in such a way that $\tilde\cA^{(L),[\campind]}_{4,i}$ are dimensionless and free of spinor weights.
The contracted four-point helicity sub-amplitudes $\tilde\cA^{(L),[\campind]}_{4,i}$ are extracted by evaluating \cref{eq:spindecomposition}
at $\eta=p_2$ and $\eta=p_3$ and solving for $\tilde\cA^{(L),[2]}_{4,i}$ and $\tilde\cA^{(L),[3]}_{4,i}$ to get
\begin{subequations}
\label{eq:campsubamps}
\begin{align}
	\tilde\cA^{(L),[2]}_{4,i}\big(1_t^{+},2_{\bar{b}}^{+},3_g^{h_3},W\big) & = \Gamma_2^{h_3} \,
           \tilde\cA^{(L)}_{4,i}\big(1_t^{+},2_{\bar{b}}^{+},3_g^{h_3},W;p_3\big) \,, \\
	\tilde\cA^{(L),[3]}_{4,i}\big(1_t^{+},2_{\bar{b}}^{+},3_g^{h_3},W\big) & = \Gamma_3^{h_3} \,
           \tilde\cA^{(L)}_{4,i}\big(1_t^{+},2_{\bar{b}}^{+},3_g^{h_3},W;p_2\big) \,,
\end{align}
\end{subequations}
where
\begin{subequations}
\label{eq:extractcampsubamps}
\begin{align}
	\Gamma_2^{h_3} & = \frac{4d_{23}^2\spA{\fl{1}}{3}}{m_t^2 \Phi^{h_3}\spA{3}{2}\spBB{2}{3}{1}{2}}\bigg|_{\eta=p_3} \,, \\
	\Gamma_3^{h_3} & = \frac{8 \spA{\fl{1}}{2} d_{23}^3}{m_t^2 \Phi^{h_3}\spA{2}{3}\spAB{2}{1}{3}\spBB{2}{3}{1}{2}} \bigg|_{\eta=p_2} \,.
\end{align}
\end{subequations}
In this work, we derive the analytic form of 
$\tilde\cA^{(L),[2]}_{4,i}\big(1_t^{+},2_{\bar{b}}^{+},3_g^{\pm},W\big)$
and
$\tilde\cA^{(L),[3]}_{4,i}\big(1_t^{+},2_{\bar{b}}^{+},3_g^{\pm},W\big)$.

The partial helicity amplitudes for the conjugated process given in
\cref{eq:conjugatedprocessdefinition} are obtained from those of
\cref{eq:processdefinition} by
\begin{equation}
  \cA^{(L)}_5\big(1_{\bar t}^{h_1},2_{b}^{h_2},3_g^{h_3},4_{\nu}^{h_4},5_{\bar\ell}^{h_5}\big)
  = \cA^{(L)}_5\big(1_t^{-h_1},2_{\bar b}^{-h_2},3_g^{-h_3},4_{\bar\nu}^{-h_4},5_{\ell}^{-h_5}\big)
  \Big|_{\spA{i}{j} \leftrightarrow \spB{j}{i}} \,.
  \label{eq:CPconjugation}
\end{equation}
The contracted four-point helicity sub-amplitudes $\tilde\cA^{(L),[\campind]}_{4,i}$
depend only on scalar products and are therefore identical for the two
processes; hence, only the spinor prefactors in \cref{eq:spindecomposition} are
affected.

\subsection{Finite remainder}

In this subsection we use the generic notation $\cA^{(L)}$ for both the five- and four-point amplitudes.
The bare amplitudes contain both UV and IR singularities and, 
in addition, they are not gauge invariant. Including
the top-quark mass-renormalisation counterterms leads to gauge-invariant,
mass-renormalised amplitudes, which satisfy the Ward identities. Up to two-loop order,
the mass-renormalised amplitudes are given by
\begin{subequations}
\label{eq:mren}
\begin{align}
  \cA^{(1)}_{\mren} &= \cA^{(1)} - \dZ_m^{(1)} \, \cA^{(0)}_{\mct} \,, \\
  \cA^{(2)}_{\mren} &= \cA^{(2)} - \dZ_m^{(2)} \, \cA^{(0)}_{\mct}
    + \left(\dZ_m^{(1)}\right)^2 \cA^{(0)}_{2\mct} - \dZ_m^{(1)} \, \cA^{(1)}_{\mct} \,,
\end{align}
\end{subequations}
where $\dZ_m^{(L)}$ denotes the $L$-loop coefficient of the on-shell top-quark
mass-renormalisation constant, $\cA^{(L)}_{\mct}$ is the $L$-loop amplitude
with a single mass-counterterm insertion in the internal top-quark propagators,
and $\cA^{(0)}_{2\mct}$ is the tree-level amplitude with two such insertions.
The remaining UV divergences are completely removed by renormalisation of the strong coupling ($\alpha_s$) 
as well as renormalisation of the top-quark, bottom-quark and gluon wavefunctions according to 
\begin{subequations}
	\label{eq:ren}
\begin{align}
	\cA^{(1)}_{\ren} \; = \; & \cA^{(1)}_{\mren} + \frac{1}{2} \left(   \dZ_{\alpha_s}^{(1)} + \dZ_t^{(1)} 
	                                                +  \dZ_b^{(1)} +  \dZ_g^{(1)}  \right) \, \cA^{(0)} \,, 
	 \\
	\cA^{(2)}_{\ren} \; = \; & \cA^{(2)}_{\mren} + \bigg(\frac{3}{2} \dZ_{\alpha_s}^{(1)} + \frac{1}{2}\dZ_t^{(1)} 
	                                               + \frac{1}{2}\dZ_b^{(1)} + \frac{1}{2}\dZ_g^{(1)} \bigg) \, \cA^{(1)}_{\mren} \nn
	                         & + \bigg( 
					     \frac{1}{2} \dZ_{\alpha_s}^{(2)} 
					     + \frac{1}{2} \dZ_t^{(2)}
					     + \frac{1}{2} \dZ_b^{(2)} 
					     + \frac{1}{2} \dZ_g^{(2)} \nn
					& \qquad - \frac{1}{8} \big(\dZ_{\alpha_s}^{(1)}\big)^2 
					     - \frac{1}{8} \big(\dZ_t^{(1)}\big)^2 
					     - \frac{1}{8} \big(\dZ_b^{(1)}\big)^2 
					     - \frac{1}{8} \big(\dZ_g^{(1)}\big)^2  \\
					& \qquad + \frac{3}{4} \dZ_{\alpha_s}^{(1)} \dZ_{b}^{(1)} 
					     + \frac{3}{4} \dZ_{\alpha_s}^{(1)} \dZ_g^{(1)}  
					     + \frac{3}{4} \dZ_{\alpha_s}^{(1)} \dZ_t^{(1)} \nn
					   & \qquad + \frac{1}{4} \dZ_b^{(1)} \dZ_g^{(1)}
					     + \frac{1}{4} \dZ_b^{(1)} \dZ_t^{(1)} 
					     + \frac{1}{4} \dZ_g^{(1)} \dZ_t^{(1)}
				 \bigg) \, \cA^{(0)} \,. \nonumber
\end{align}
\end{subequations}
The strong coupling is renormalised in the $\overline{\rm MS}$ scheme with
$n_l+n_h$ active flavours, as in Refs.~\cite{Chen:2022pdw,Chen:2022wiu}, while the
top-quark mass and the wavefunctions are renormalised on shell.
All the renormalisation constants appearing in \cref{eq:mren,eq:ren} are explicitly given in \cref{app:renormalisation}.

The IR singularities in the amplitude are removed by exploiting the universal behaviour of QCD amplitudes 
in the soft and collinear limits~\cite{Catani:1998twoloopIR,Becher:2009IRPRL,Becher:2009IRstructure,
Becher:2009IRmassive,Gardi:2009softanomdim,Gardi:2009IRreview,Catani:2000oneloopmassive,Ferroglia:2009twoloopPRL,Ferroglia:2009twoloopJHEP}.
We subtract the IR poles from $\cA^{(L)}_{\ren}$ to derive the finite remainder $\cF^{(L)}$ following Refs.~\cite{Becher:2009IRPRL,Becher:2009IRstructure,Becher:2009IRmassive,Ferroglia:2009twoloopPRL,Ferroglia:2009twoloopJHEP}. 
Up to two loops, the finite remainders are obtained as 
\begin{subequations}
\label{eq:IRsubtraction}
\begin{align}
	\cF^{(0)} \; = \; & \cA^{(0)} \,, \\
	\cF^{(1)} \; = \; & \cA^{(1)}_{\ren} - \zir^{(1)} \, \cA^{(0)} \,, \\
	\cF^{(2)} \; = \; & \cA^{(2)}_{\ren} - \zir^{(1)} \, \cA^{(1)}_{\ren} - \left( \zir^{(2)} - \big(\zir^{(1)}\big)^2 \right) \, \cA^{(0)} \,, 
\end{align}
\end{subequations}
where all the IR singularities of the amplitude are encoded in $\zir^{(L)}$.
The explicit expressions for $\zir^{(1)}$ and $\zir^{(2)}$ are provided in \cref{app:zir}.
The finite remainder admits a decomposition in $N_c$, $n_l$ and $n_h$ analogous to that of the bare amplitude (see \cref{eq:ampNcNfdecomposition})
\begin{subequations}
\label{eq:finNcNfdecomposition}
\begin{align}
\cF^{(1)} &= N_c F^{(1),N_c} + \frac{1}{N_c} F^{(1),1/N_c} + n_h F^{(1),n_h} \,, \\
\cF^{(2)} &= N_c^2 F^{(2),N_c^2} + F^{(2),1} + \frac{1}{N_c^2} F^{(2),1/N_c^2}
            + N_c n_l F^{(2),N_c n_l} + \frac{n_l}{N_c} F^{(2),n_l/N_c} \nonumber \\
          & \quad  + N_c n_h F^{(2),N_c n_h} + \frac{n_h}{N_c} F^{(2),n_h/N_c}
	           + n_h^2 F^{(2),n_h^2} \,.
\end{align}
\end{subequations}
Note that, unlike the bare amplitudes, the finite remainders contain $n_h$ (at one loop) and $n_h^2$ (at two loops)
terms in their decomposition, which originate from the UV renormalisation
(see \cref{app:renormalisation,app:zir}). 

The colour-dressed $L$-loop helicity finite remainder for the $\tbgvl$ process is then given by
\begin{equation}
  \cR^{(L)}_5\big(1_t^{h_1},2_{\bar{b}}^{h_2},3_g^{h_3},4_{\bar\nu}^{h_4},5_\ell^{h_5}\big)
  = \frac{g_W^2 g_s}{\sqrt{2}} \, 
    \bigg(\frac{\alpha_s}{4\pi}\bigg)^L \left( t^{a_3} \right)^{\;\bar{i}_2}_{i_1} \,
    \cF^{(L)}_5\big(1_t^{h_1},2_{\bar{b}}^{h_2},3_g^{h_3},4_{\bar\nu}^{h_4},5_\ell^{h_5}\big) \,,
\end{equation}
where now $\alpha_s = g_s^2/(4\pi)$  is the renormalised strong coupling constant. From the colour-dressed finite remainder, we compute the
\textit{polarised} hard functions up to two loops as
\begin{subequations}
\label{eq:hardfunctions}
\begin{align}
	\cH^{(0) h_1} & = \colhelsumpol \; \cR_5^{(0)*} \cR_5^{(0)} \,, \\
	\cH^{(1) h_1} & = 2\, \mathrm{Re} \, \colhelsumpol \; \cR_5^{(0)*} \cR_5^{(1)} \,, \\
	\cH^{(2) h_1} & = 2\, \mathrm{Re} \, \colhelsumpol \; \cR_5^{(0)*} \cR_5^{(2)} + \colhelsumpol \; \cR_5^{(1)*} \cR_5^{(1)} \,, 
\end{align}
\end{subequations}
where we only sum over the bottom-quark, gluon, neutrino and charged-lepton helicities ($h_2,h_3,h_4,h_5$)
while keeping the top-quark spin $h_1$ fixed.
The overline corresponds to averaging over the colour of the decaying top quark.
The unpolarised hard functions are obtained by averaging  $\cH^{(L)+}$ and $\cH^{(L)-}$,
\begin{equation}
 \cH^{(L)} = \frac{1}{2} \left( \cH^{(L)+} + \cH^{(L)-} \right)\,.
\end{equation}
For top-quark spin correlations in the NWA, the full decay spin-density matrix, 
including the off-diagonal elements with $h_1\neq h_1'$, can be constructed from the helicity finite remainders
provided in the numerical evaluation script, 
with the production amplitudes evaluated using the same top-quark spinors, \cref{eq:massivespinors}, and the same reference vector $\eta$.

\subsection{Four-point amplitude computation}

We now discuss the construction of the four-point helicity amplitudes for the $\tbgw$ process.
We first generate the relevant Feynman diagrams for $\tbgw$ using \textsc{Qgraf}~\cite{Nogueira:1991qform} and write down the amplitude without including the $W$-boson polarisation vector.
After performing colour decomposition to extract the partial amplitudes appearing in \cref{eq:ampNcNfdecomposition},
we substitute explicit expressions for the Feynman rules and contract all the Lorentz indices.
All contractions of Lorentz indices, Dirac algebra and algebraic manipulations are performed with in-house scripts based on \textsc{Form}~\cite{Ruijl:2017form42} and \textsc{Mathematica}.
The $\tbgw$ amplitude currents, organised according to their $(N_c,n_l,n_h)$
dependence, now contain a spinor string with one open Lorentz index.
Let us now consider the decomposition of the $\tbgw$ amplitude currents in terms of independent 
four-dimensional tensor structures $\cT^\mu_i$~\cite{Peraro:2019projectors,Peraro:2020tensordecomp},
which is valid since the external states are four-dimensional in the tHV scheme:
\begin{equation}
	\cA^{(L)\mu}_4 \big(1_t,2_{\bar{b}},3_g,W\big) = \sum_{i=1}^{16} \cT^\mu_i \, \cS^{(L)}_i \,.
	\label{eq:tbgwtensordecomposition}
\end{equation}
Here $\cS^{(L)}_i$ are the scalar form factors, and the tensor structures $\cT^\mu_i$ are given by
\begin{align}
\begin{aligned}
	\cT^\mu_1 & = m_t^3 \; \bar{u}_1 v_2 \; \vareps^\mu_3 \,, &\qquad\qquad\qquad
	\cT^\mu_2 & = m_t \; \bar{u}_1 v_2 \; \vareps_3 \cdot p_1 \; p_1^\mu \,,  \\
	\cT^\mu_3 & = m_t \; \bar{u}_1 v_2 \; \vareps_3 \cdot p_1 \; p_2^\mu \,, &\quad
	\cT^\mu_4 & = m_t \; \bar{u}_1 v_2 \; \vareps_3 \cdot p_1 \; p_3^\mu \,,  \\
	\cT^\mu_5 & = m_t \; \bar{u}_1 \slashed{p}_3 \slashed{\vareps}_3 v_2 \; p_1^\mu \,, &\quad
	\cT^\mu_6 & = m_t \; \bar{u}_1 \slashed{p}_3 \slashed{\vareps}_3 v_2 \; p_2^\mu \,,  \\
	\cT^\mu_7 & = m_t \; \bar{u}_1 \slashed{p}_3 \slashed{\vareps}_3 v_2 \; p_3^\mu \,, &\quad
	\cT^\mu_8 & = m_t \; \bar{u}_1 \slashed{p}_3 \gamma^\mu v_2 \; \vareps_3 \cdot p_1 \,,  \\
	\cT^\mu_9    & = \bar{u}_1 \slashed{p}_3 v_2 \; \vareps_3 \cdot p_1 \; p_1^\mu \,, &\quad
	\cT^\mu_{10} & = \bar{u}_1 \slashed{p}_3 v_2 \; \vareps_3 \cdot p_1 \; p_2^\mu \,,  \\
	\cT^\mu_{11} & = \bar{u}_1 \slashed{p}_3 v_2 \; \vareps_3 \cdot p_1 \; p_3^\mu \,, & \quad
	\cT^\mu_{12} & = m_t^2 \bar{u}_1 \slashed{\vareps}_3 v_2 \; p_1^\mu \,,  \\
	\cT^\mu_{13} & = m_t^2 \bar{u}_1 \slashed{\vareps}_3 v_2 \; p_2^\mu \,, &\quad
	\cT^\mu_{14} & = m_t^2 \bar{u}_1 \slashed{\vareps}_3 v_2 \; p_3^\mu \,,  \\
	\cT^\mu_{15} & = m_t^2 \bar{u}_1 \gamma^\mu v_2 \; \vareps_3 \cdot p_1 \,, &\quad
	\cT^\mu_{16} & = m_t^2 \bar{u}_1 \slashed{p}_3 v_2 \; \vareps_3^\mu  \,,
\end{aligned}
\label{eq:tbgwtensorstructures} 
\end{align}
where we used the following abbreviations
\begin{equation}
	\bar{u}_1 = \bar{u}(p_1)\,, \qquad
	v_2 = v(p_2)\,, \qquad
	\vareps_{3 \mu} = \vareps_\mu(p_3,q_3) \,.
\end{equation}
In the tensor structures listed in \cref{eq:tbgwtensorstructures}, we have chosen the reference momentum 
for the gluon polarisation vector to be the bottom-quark momentum, i.e.\ $q_3 = p_2$.
The scalar form factors are obtained from
\begin{equation}
	\cS^{(L)}_i = \sum_{j=1}^{16} \left(\Theta^{-1}\right)_{ij} \, \mathfrak{A}^{(L)}_j \,,
	\label{eq:scalarFFs}
\end{equation}
where
\begin{align}
	\Theta_{ij} &= \sum_{\pol} \cT^{\mu \dagger}_i \cT_{j\mu} \,, \\
	\mathfrak{A}^{(L)}_{i} &= \sum_{\pol} \cT^{\mu\dagger}_i \cA^{(L)}_{4\mu} \big(1_t,2_{\bar{b}},3_g,W\big) \,.
	\label{eq:mathfrakA}
\end{align}
The amplitudes that we have generated are contracted with the conjugated tensor structures $\cT^{\mu\dagger}_i$ according to \cref{eq:mathfrakA}.
When performing such contractions, we use the following polarisation sum for the gluon
\begin{equation}
	\sum_{\pol} \vareps_3^\mu \; \vareps_3^{\nu *} = -g^{\mu\nu} + \frac{p_3^\mu p_2^\nu + p_2^\mu p_3^\nu}{p_3 \cdot p_2} \,.
\end{equation}
With $\mathfrak{A}^{(L)}_{i}$ at hand, we can compute the scalar form factors according to \cref{eq:scalarFFs}.

To derive the contracted four-point helicity amplitudes $\tilde\cA^{(L)}_{4,i}\big(1_t,2_{\bar{b}},3_g,W\big)$ defined in \cref{eq:contracted4ptamp},
we contract \cref{eq:tbgwtensordecomposition} with the conjugated spanning vectors $\xi_i^\dagger$ given in \cref{eq:spanningvectors}
\begin{align}
	\tilde\cA^{(L)}_{4,i}\big(1_t,2_{\bar{b}},3_g,W\big) = \sum_{j=1}^{16} \xi_i^\dagger \cdot  \cT_{j} \; \cS^{(L)}_j \,.
\end{align}
Furthermore, we fix the helicity states for the top quark, bottom quark and gluon in the tensor structures $\cT_{i\mu}$ as follows
\begin{align}
	\tilde\cA^{(L)}_{4,i}\big(1_t^{+},2_{\bar{b}}^{+},3_g^{h_3},W;\eta\big) 
	& = \sum_{j=1}^{16} \xi_i^\dagger \cdot  \cT_{j}^{++h_3}(\eta) \; \cS^{(L)}_j  \\
	& = \sum_{j,k=1}^{16} \xi_i^\dagger \cdot  \cT_{j}^{++h_3}(\eta) \;  \left(\Theta^{-1}\right)_{jk} \, \mathfrak{A}^{(L)}_k \,, 
\end{align}
where we explicitly fix the helicity configurations of the top- and bottom-quark spinors and gluon polarisation vector by performing the following replacements 
in \cref{eq:tbgwtensorstructures} 
\begin{equation}
	\cT_i^{\mu} \to \cT_i^{++h_3,\mu}(\eta):\quad
	\bar{u}_1 \to \bar{u}_+(p_1,m_t,\eta)\,, \quad
	v_2 \to v_+(p_2)\,, \quad
	\vareps^{h_3}_{3,\mu} \to \vareps^{h_3}_\mu(p_3,q_3) \,.
\end{equation}
Afterwards, the contracted four-point helicity sub-amplitudes $\tilde\cA^{(L),[\campind]}_{4,i}\big(1_t^{+},2_{\bar{b}}^{+},3_g^{h_3},W\big)$, with 
$\campind \in \lbrace 2,3\rbrace$, are 
obtained according to \cref{eq:campsubamps}
\begin{subequations}
\begin{align}
	\tilde\cA^{(L),[2]}_{4,i}\big(1_t^{+},2_{\bar{b}}^{+},3_g^{h_3},W\big)  & = \Gamma^{h_3}_2 \, \sum_{j,k=1}^{16} \xi_i^\dagger \cdot  
	                                                                        \cT_{j}^{++h_3}(p_3) \;  \left(\Theta^{-1}\right)_{jk} \, \mathfrak{A}^{(L)}_k \,,  \\
	\tilde\cA^{(L),[3]}_{4,i}\big(1_t^{+},2_{\bar{b}}^{+},3_g^{h_3},W\big)  & = \Gamma^{h_3}_3 \, \sum_{j,k=1}^{16} \xi_i^\dagger \cdot  
	                                                                        \cT_{j}^{++h_3}(p_2) \;  \left(\Theta^{-1}\right)_{jk} \, \mathfrak{A}^{(L)}_k \,.
\end{align}
\end{subequations}
For the one- and two-loop amplitudes, we introduce for each partial amplitude
a minimal set of Feynman integral families with the maximal number of
loop-momentum-dependent propagators (four at one loop and seven at two loops),
such that the integral topology of every diagram can be mapped onto one of
them. After the mapping, the amplitudes are written as linear combinations of
scalar Feynman integrals $G_i$. The bare amplitudes are then combined with the
mass-renormalisation counterterms according to \cref{eq:mren} to obtain the
gauge-invariant, mass-renormalised amplitudes. Since we use an integral
representation of the top-quark mass-renormalisation constants, given
explicitly in \cref{app:renormalisation}, the mass-renormalised amplitudes can also be expressed 
as linear combinations of scalar Feynman integrals,
\begin{equation}
  \tilde\cA^{(L),[\campind]}_{\mren;4,i} = \sum_{k} c^{(L),[\campind]}_{i,k}\big(\eps,\mtset\big) \, G_{k} \,.
  \label{eq:unreduced}
\end{equation}
We use a \textit{momentum-twistor parametrisation} to describe the four-point
kinematics entering the coefficients $c^{(L),[\campind]}_{i,k}$ in \cref{eq:unreduced}.
Specifically, we employ the following momentum-twistor variables (see \cref{app:4ptMomentumTwistors})
\begin{equation}
  \mtset = (s_{23}, t_{12}, t_1, t_W) \,,
  \label{eq:momtwistor}
\end{equation}
which are related to the four-point scalar invariants defined in
\cref{eq:4ptinvariants} by
\begin{equation}
  s_{23} = 2 d_{23}, \quad
  t_{12} = \frac{d_{12}}{d_{23}}, \quad
  t_1 = \frac{m_t^2}{2 d_{23}}, \quad \mathrm{and} \quad
  t_W = \frac{s_W}{2 d_{23}} \,.
  \label{eq:momtwistordefs}
\end{equation}

We compute the contracted four-point helicity sub-amplitudes
$\tilde\cA^{(L),[\campind]}_{4,i}$ using finite-field methods~\cite{vonManteuffel:2014ixa,Peraro:2016wsq}, as implemented in the
\textsc{FiniteFlow} package~\cite{Peraro:2019svx}, to sidestep large intermediate analytic
expressions. 
We first encode the scalar-integral coefficients
$c^{(L),[\campind]}_{i,k}$ in \cref{eq:unreduced} as a node in \textsc{FiniteFlow}.
The scalar Feynman integrals in \cref{eq:unreduced} are then reduced to master
integrals by means of integration-by-parts (IBP) identities~\cite{Chetyrkin:1981qh,Tkachov:1981wb,Laporta:2000dsw}. For each integral
family appearing in \cref{eq:unreduced}, we generate a compact system of IBP
relations using \textsc{NeatIBP}~\cite{Wu:2023upw} and solve it numerically over finite fields.
In addition, we find
relations among master integrals of different families with the help of
\textsc{LiteRed}~\cite{Lee:2013mka}. The master-integral basis used in this work is discussed in
\cref{sec:MIs}. The output node of the IBP reduction is chained to the
scalar-integral coefficient node, which allows a direct evaluation of the
master-integral coefficients. The mass-renormalised amplitudes are then
expressed as linear combinations of master integrals $I_k$,
\begin{equation}
  \tilde\cA^{(L),[\campind]}_{\mren;4,i} = \sum_{k} d^{(L),[\campind]}_{i,k}\big(\eps,\mtset\big) \, I_{k} \,.
  \label{eq:reduced}
\end{equation}

To make the analytic reconstruction from numerical samples efficient, we
perform a number of optimisations that reduce the polynomial degrees of the
master-integral coefficients. First, we set $s_{23} = 1$ (since the contracted four-point helicity sub-amplitudes $\tilde\cA^{(L),[\campind]}_{\mren;4,i}$
and the master integrals are by construction dimensionless for $\mu=1$, no dimensional restoration is needed), and Laurent-expand the
rational coefficients $d^{(L),[\campind]}_{i,k}$ up to the relevant order in $\eps$.
The master integrals are normalised such that their expansions start at
$\cO(\eps^0)$. This gives
\begin{equation}
\tilde\cA^{(L),[\campind]}_{\mren;4,i} = \sum_{k} \sum_{p=-p_0}^{n(L)} \eps^{p} \,
  \tilde{d}^{(L),[\campind]}_{i,kp}\big(\mtset\big) \, I_{k} \,,
  \label{eq:reducedepsexpanded}
\end{equation}
where $n(1)=2$ and $n(2)=0$.
Ideally, at two loops, the $\eps$ expansion starts at $p_0=4$, which is the case for most of
the coefficients. However, we find that a small number of coefficients start
at $p_0=5$, which necessitates the evaluation of the corresponding two-loop master
integrals up to $\cO(\eps^5)$. We have checked numerically that the resulting
$1/\eps^5$ poles cancel in the mass-renormalised amplitudes, before UV
renormalisation and IR subtraction. We then search for linear relations among the
$\tilde{d}^{(L),[\campind]}_{i,kp}$ to obtain an independent set of coefficients, expressing the
coefficients with the highest numerator degrees in terms of those with the lowest ones. Next, we determine the
denominator factors of these coefficients by matching them against an ansatz
built from the denominator factors appearing in the differential equations of
the master integrals~\cite{Abreu:2018zmy}, and we further perform a univariate partial-fraction
decomposition in the $t_{12}$ variable~\cite{Badger:2021nhg,Badger:2021imn}. These optimisations allow us to derive the analytic
form of the master-integral coefficients efficiently.

\section{Master integrals}
\label{sec:MIs}

The Feynman integrals in \cref{eq:reduced} belong to the one- and two-loop
families listed in \cref{tab:props1L,tab:props2L}. For a family with
propagators $D_1,\dots,D_m$ and irreducible scalar products
$D_{m+1},\dots,D_n$, we define
\begin{equation}
  I^{(L),\,{\rm fam}}_{a_1 \cdots a_{n}} =
  \left( e^{\eps\gamma_E} \right)^L \!\int\!
	\left(\prod_{l=1}^{L}\frac{\mathrm{d}^d k_l}{i\pi^{d/2}}\right)
  \frac{D_{m+1}^{a_{m+1}}\cdots D_{n}^{a_{n}}}{D_1^{a_1}\cdots D_m^{a_m}}\,,
  \qquad a_{m+1},\dots,a_n\ge 0\,,
  \label{eq:intdef}
\end{equation}
where $L$ is the number of loops and the exponents $a_i$ are integers.
Irreducible scalar products appear only in
the numerator. At one loop there are none, and $(m,n)=(4,4)$. At two loops
$(m,n)=(7,9)$ for all families except P8, whose highest sector has six
propagators, so that $(m,n)=(6,9)$.

\begin{figure}[t!]
  \centering
  \begin{subfigure}{\textwidth}
    \centering
    \topo{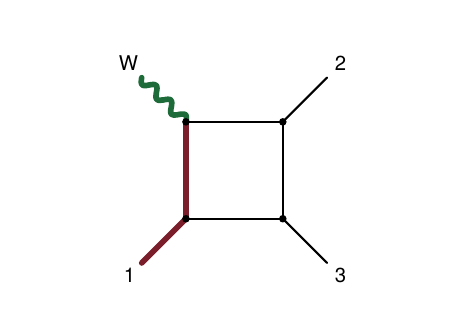}\hspace{0.0125\textwidth}\topo{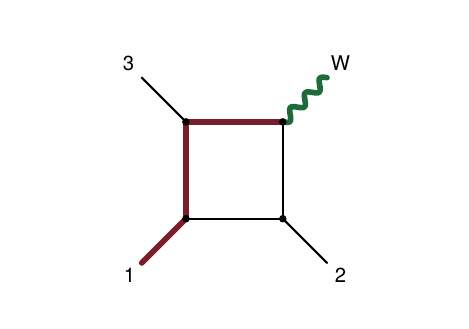}
    \caption{One-loop families.}
    \label{fig:topo1L}
  \end{subfigure}\\[1.5em]
  \begin{subfigure}{\textwidth}
    \centering
    \topo{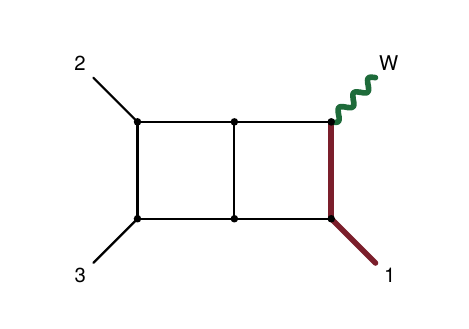}\hspace{0.0125\textwidth}\topo{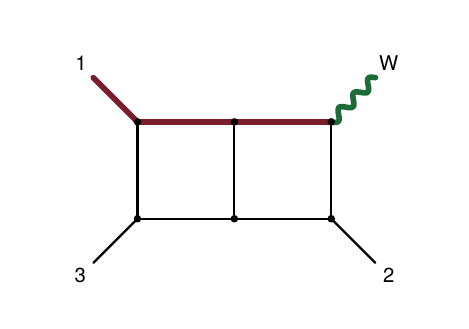}\hspace{0.0125\textwidth}\topo{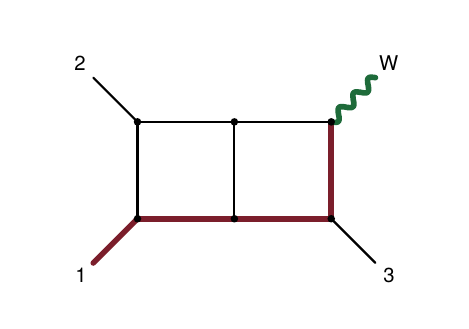}\hspace{0.0125\textwidth}\topo{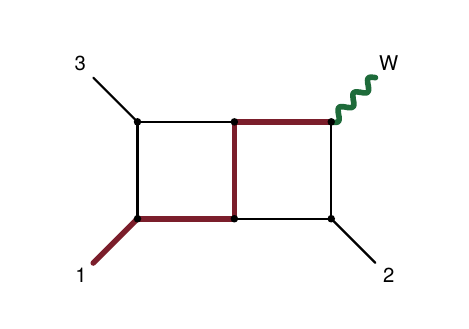}\\[1em]
    \topo{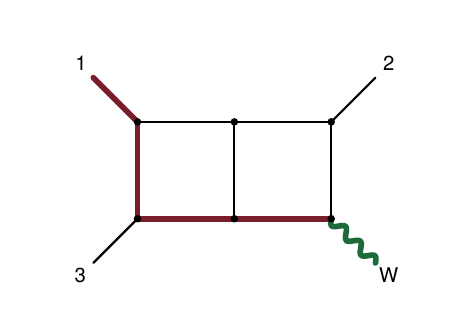}\hspace{0.0125\textwidth}\topo{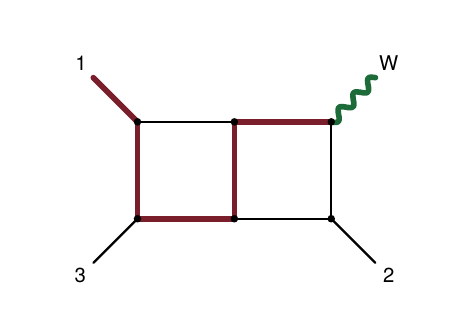}\hspace{0.0125\textwidth}\topo{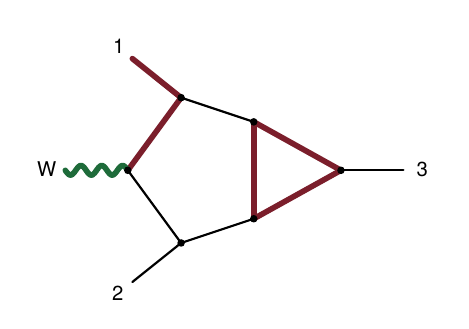}\hspace{0.0125\textwidth}\topo{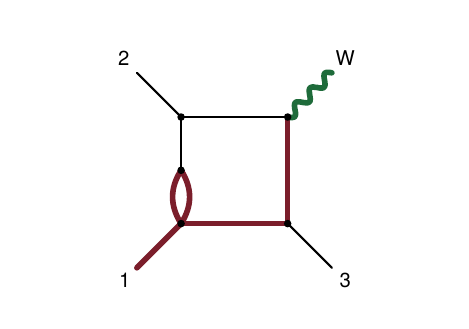}
    \caption{Two-loop planar families.}
    \label{fig:topo2Lplanar}
  \end{subfigure}\\[1.5em]
  \begin{subfigure}{\textwidth}
    \centering
    \topo{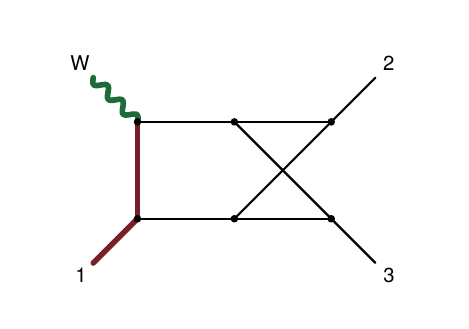}\hspace{0.0125\textwidth}\topo{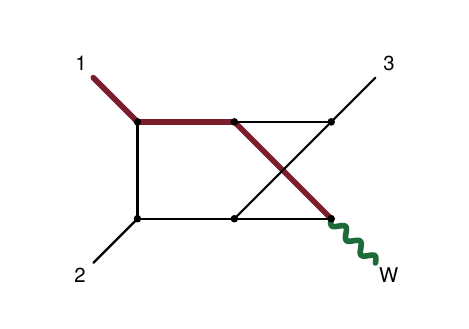}\hspace{0.0125\textwidth}\topo{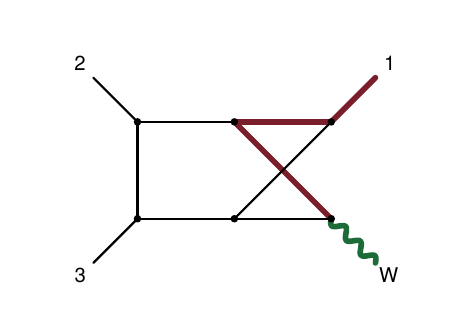}\hspace{0.0125\textwidth}\topo{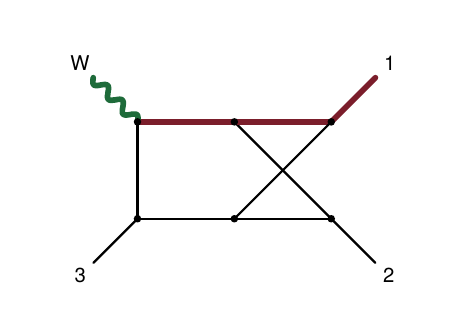}\\[1em]
    \topo{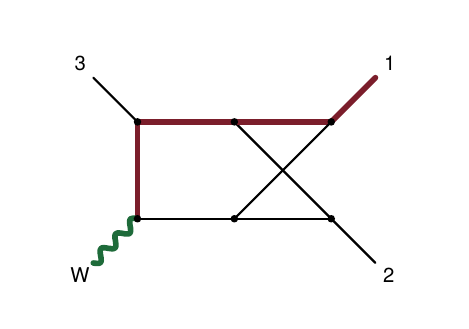}\hspace{0.0125\textwidth}\topo{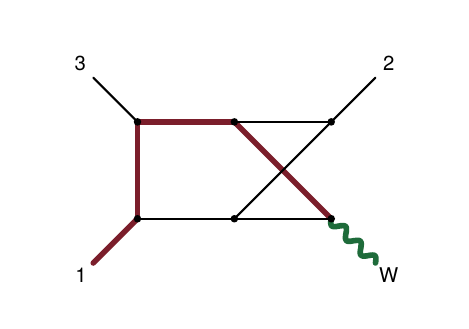}\hspace{0.0125\textwidth}\topo{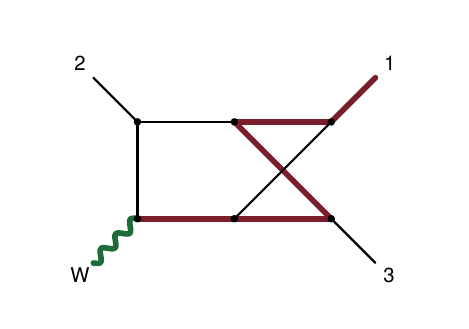}
    \caption{Two-loop non-planar families.}
    \label{fig:topo2Lnonplanar}
  \end{subfigure}
  \caption{Integral families contributing to the
    $0 \to t(p_1) + \bar b(p_2) + g(p_3) + W^-(p_W)$ scattering amplitude up to
    two loops, shown for a fixed ordering of the external momenta.
    Thick red lines represent massive top quarks, the wavy green line the
    $W$ boson and black lines massless partons. External legs are labelled by
    the index of their momentum.}
  \label{fig:topologies}
\end{figure}

At one loop we have two box families, B1 and B2, shown in
\cref{fig:topo1L}, with one and two massive propagators, respectively. At
two loops we follow the classification of Ref.~\cite{Chen:2022wiu}: eight
planar families, P1--P8 (\cref{fig:topo2Lplanar}), and seven non-planar
families, NP1--NP7 (\cref{fig:topo2Lnonplanar}), with up to four
massive propagators. The amplitude also contains integrals of the families
B1, P1, P2, P6, NP2 and NP3 with the momenta $p_2$ and $p_3$ exchanged, to
which we refer as permuted families.
In addition, the reduction of the two-loop amplitude produces products of two
one-loop integrals. These are written in terms of the one-loop master
integrals and are not included in the counting of \cref{tab:props2L}.

\begin{table}[htbp]
  \centering
  \renewcommand{\arraystretch}{1.25}
  \begin{tabular}{l l c}
    \hline
    family & propagators $D_1,\dots,D_4$ & \# MIs \\
    \hline
    B1 & $k^2,\ (k-p_1)^2-m_t^2,\ (k-p_1-p_W)^2,\ (k-p_1-p_2-p_W)^2$ & 6 \\
    B2 & $k^2,\ (k-p_1)^2-m_t^2,\ (k-p_1-p_3)^2-m_t^2,\ (k-p_1-p_3-p_W)^2$ & 7 \\
    \hline
  \end{tabular}
  \caption{Propagator definitions and number of master integrals (MIs) for
    each one-loop integral family contributing to
    $0 \to t(p_1) + \bar b(p_2) + g(p_3) + W^-(p_W)$.}
  \label{tab:props1L}
\end{table}

\begin{table}[htbp]
  \centering\small
  \renewcommand{\arraystretch}{1.25}
  \begin{tabular}{l p{0.80\textwidth} c}
    \hline
    family & propagators $D_1,\dots,D_m \,|\, D_{m+1},\dots,D_9$ & \# MIs \\
    \hline
    P1 & $k_1^2,\ (k_1-p_3)^2,\ (k_1-p_2-p_3)^2,\ k_2^2,\ (k_2-p_1)^2-m_t^2,\ (k_2+p_2+p_3)^2,\ (k_1+k_2)^2\ |\ (k_1+p_1)^2-m_t^2,\ (k_2+p_3)^2$ & 31 \\
    P2 & $k_1^2,\ (k_1-p_3)^2,\ (k_1-p_1-p_3)^2-m_t^2,\ k_2^2,\ (k_2-p_2)^2,\ (k_2+p_1+p_3)^2-m_t^2,\ (k_1+k_2)^2\ |\ (k_1+p_2-p_3)^2,\ (k_2+p_3)^2$ & 38 \\
    P3 & $k_1^2-m_t^2,\ (k_1-p_1)^2,\ (k_1-p_1-p_2)^2,\ k_2^2-m_t^2,\ (k_2-p_3)^2-m_t^2,\ (k_2+p_1+p_2)^2,\ (k_1+k_2)^2\ |\ (k_1-p_1-p_3)^2,\ (k_2+p_1)^2$ & 49 \\
    P4 & $k_1^2-m_t^2,\ (k_1-p_1)^2,\ (k_1-p_1-p_3)^2,\ k_2^2,\ (k_2-p_2)^2,\ (k_2+p_1+p_3)^2-m_t^2,\ (k_1+k_2)^2-m_t^2\ |\ (k_1+p_2)^2,\ (k_2-p_2+p_3)^2$ & 53 \\
    P5 & $k_1^2-m_t^2,\ (k_1-p_3)^2-m_t^2,\ (k_1-p_1-p_3)^2,\ k_2^2-m_t^2,\ (k_2+p_1+p_2+p_3)^2,\ (k_2+p_1+p_3)^2,\ (k_1+k_2)^2\ |\ (k_2+p_1)^2,\ (k_1-p_1-p_2-p_3)^2$ & 51 \\
    P6 & $k_1^2-m_t^2,\ (k_1-p_3)^2-m_t^2,\ (k_1-p_1-p_3)^2,\ k_2^2,\ (k_2-p_2)^2,\ (k_2+p_1+p_3)^2-m_t^2,\ (k_1+k_2)^2-m_t^2\ |\ (k_1-p_1-p_2-p_3)^2,\ (k_2+p_3)^2$ & 60 \\
    P7 & $k_1^2,\ (k_1-p_1)^2-m_t^2,\ (k_1+p_2+p_3)^2,\ (k_1+p_3)^2,\ k_2^2-m_t^2,\ (k_2-p_3)^2-m_t^2,\ (k_1+k_2)^2-m_t^2\ |\ (k_2+p_2)^2,\ (k_2+p_1+p_2+p_3)^2$ & 38 \\
    P8 & $k_1^2,\ (k_1-p_2)^2,\ (k_1+p_1+p_3)^2-m_t^2,\ (k_1+p_1)^2-m_t^2,\ k_2^2-m_t^2,\ (k_1+k_2)^2-m_t^2\ |\ (k_2-p_1)^2,\ (k_2-p_1-p_2)^2,\ (k_1+k_2+p_3)^2$ & 42 \\
    NP1 & $k_1^2,\ (k_1+p_1+p_2+p_3)^2-m_t^2,\ (k_1+p_2+p_3)^2,\ k_2^2,\ (k_2-p_2)^2,\ (k_1+k_2)^2,\ (k_1+k_2+p_3)^2\ |\ (k_1+p_3)^2,\ (k_2-p_1-2p_2-p_3)^2$ & 34 \\
    NP2 & $k_1^2-m_t^2,\ (k_1-p_1)^2,\ (k_1-p_1-p_2)^2,\ k_2^2,\ (k_2-p_3)^2,\ (k_1+k_2)^2-m_t^2,\ (k_1+k_2-p_1-p_2-p_3)^2\ |\ (k_1-p_1-p_3)^2,\ (k_2+p_2)^2$ & 64 \\
    NP3 & $k_1^2,\ (k_1-p_2)^2,\ (k_1-p_2-p_3)^2,\ k_2^2-m_t^2,\ (k_2-p_1)^2,\ (k_1+k_2)^2-m_t^2,\ (k_1+k_2-p_1-p_2-p_3)^2\ |\ (k_1+k_2-p_1-p_2)^2,\ (k_1+p_1-p_2)^2-m_t^2$ & 76 \\
    NP4 & $k_1^2-m_t^2,\ (k_1+p_1+p_2+p_3)^2,\ (k_1+p_1+p_2)^2,\ k_2^2-m_t^2,\ (k_2-p_1)^2,\ (k_1+k_2)^2,\ (k_1+k_2+p_2)^2\ |\ (k_1+p_1+p_3)^2,\ (k_1+k_2+p_2+p_3)^2$ & 56 \\
    NP5 & $k_1^2-m_t^2,\ (k_1-p_3)^2-m_t^2,\ (k_1+p_1+p_2)^2,\ k_2^2-m_t^2,\ (k_2-p_1)^2,\ (k_1+k_2)^2,\ (k_1+k_2+p_2)^2\ |\ (k_1+p_1)^2,\ (k_2-p_1+p_3)^2$ & 70 \\
    NP6 & $k_1^2-m_t^2,\ (k_1-p_3)^2-m_t^2,\ (k_1-p_1-p_3)^2,\ k_2^2,\ (k_2-p_2)^2,\ (k_1+k_2)^2-m_t^2,\ (k_1+k_2-p_1-p_2-p_3)^2\ |\ (k_1-p_1-p_2-p_3)^2,\ (k_2+p_3)^2$ & 80 \\
    NP7 & $k_1^2,\ (k_1-p_2)^2,\ (k_1+p_1+p_3)^2-m_t^2,\ k_2^2-m_t^2,\ (k_2-p_1)^2,\ (k_1+k_2)^2-m_t^2,\ (k_1+k_2+p_3)^2-m_t^2\ |\ (k_1+2p_1+p_3)^2,\ (k_1+k_2-p_1-p_2+p_3)^2$ & 89 \\
    \hline
  \end{tabular}
  \caption{Propagator definitions and number of master integrals (MIs) for
    each two-loop integral family contributing to
    $0 \to t(p_1) + \bar b(p_2) + g(p_3) + W^-(p_W)$. The propagators
    $D_1,\dots,D_m$ are followed, after the vertical bar, by the irreducible
    scalar products $D_{m+1},\dots,D_9$.}
  \label{tab:props2L}
\end{table}

We compute the master integrals with the method of differential equations
(DEs)~\cite{Kotikov:1990kg,Remiddi:1997ny,Gehrmann:1999as}. For each family
we generate IBP relations with \textsc{LiteRed}~\cite{Lee:2013mka}.
The resulting numbers of master integrals are given in
\cref{tab:props1L,tab:props2L}. As in
the amplitude reduction, we solve the IBP system over finite
fields~\cite{vonManteuffel:2014ixa,Peraro:2016wsq} with
\textsc{FiniteFlow}~\cite{Peraro:2019svx} and reconstruct the analytic DEs
from finite-field samples.

We set $m_t^2=1$, since each integral is a homogeneous function of the
kinematic invariants, and restore the $m_t$ dependence in the finite
remainders by dimensional analysis. The DEs then depend on three dimensionless variables,
$\tilde d_{12}=d_{12}/m_t^2$, $\tilde d_{23}=d_{23}/m_t^2$ and
$\tilde s_W=s_W/m_t^2$, and take the form
\begin{equation}
  \partial_x\,\vec{I}(\eps,\vec{x}) = A_x(\eps,\vec{x})\,\vec{I}(\eps,\vec{x})\,,
  \qquad x\in\{\tilde{d}_{12},\,\tilde{d}_{23},\,\tilde{s}_W\}\,.
  \label{eq:DEs}
\end{equation}

Our basis of master integrals builds on
Refs.~\cite{Chen:2021gjv,Chen:2022yni,Chen:2022wiu}. For P1, P2 and NP1 we
use canonical bases~\cite{Henn:2013pwa}. No canonical basis is known for
the other families, whose analytic structure is more involved, since they
contain sectors associated 
with elliptic and possibly higher-genus geometries. For these we
use the master integrals of Ref.~\cite{Chen:2022wiu}, 
chosen so that the denominators of the reduction coefficients factorise into 
an $\epsilon$-dependent and a kinematics-dependent part.
We also rescale every master
integral by a polynomial in $\eps$ so that its $\eps$ expansion starts at $\cO(\eps^0)$ while
the matrices $A_x(\eps,\vec x)$ are regular at $\eps=0$.
Thus, we can expand the DEs in $\eps$ and solve them order by order. The
finite remainder requires the master integrals up to $\cO(\eps^4)$, and a few
integrals of P1, P4, P5, NP2 and NP6 up to $\cO(\eps^5)$.
For the family P4, the differential equation in the original basis contains a
spurious singularity that lies inside the physical region and leads to
numerical instabilities. 
This singularity is removed by replacing the two P4 master integrals of Ref.~\cite{Chen:2022wiu} 
that carry an irreducible numerator by integrals with doubled propagators, 
and by rescaling some of the P4 master integrals with powers of $\eps$.

We solve the DEs numerically with the \textsc{C++} implementation of
\textsc{DESolver}, the differential-equation solver of
\textsc{AMFlow}~\cite{Liu:2017jxz,Liu:2022chg}. \textsc{DESolver} transports
the solution from a boundary point to the target point by means of
generalised power-series expansions~\cite{Moriello:2019yhu,Hidding:2020ytt}.

For every family, we compute the boundary values with \textsc{AMFlow} at
fourteen points in the physical region defined in \cref{eq:physregsigns,eq:physreg},
with a target precision of 35 digits.
The DEs are solved along the straight line
$\vec x(t)=\vec x_0+t\,(\vec x_1-\vec x_0)$, $t\in[0,1]$, which connects the
boundary point $\vec x_0$ to the target point $\vec x_1$. For each target
point and each family, we use the boundary point that needs the fewest
expansion segments along this line. If a singularity of the DEs lies on the
line, the path is deformed into the lower half of the complex plane by the
\textsc{AMFlow} routine \texttt{RunSegmentAnyway}.
Physical thresholds are never crossed, since both the boundary and the target
points lie in the physical region and the physical thresholds are linear in the kinematic
invariants.

For the families B1, P1, P2, P6, NP2 and NP3, the permutation
$p_2\leftrightarrow p_3$ corresponds to the change of variables
\begin{equation}
  d_{12}\to \tfrac12 s_W-d_{12}-d_{23}-\tfrac12 m_t^2\,, \qquad
  d_{23}\to d_{23}\,, \qquad s_W\to s_W\,.
  \label{eq:perm23}
\end{equation}
We evaluate the master integrals of these permuted families numerically by
solving the DEs of the original family at the permuted kinematic point.

Finally, each phase-space point is evaluated twice, with two different truncation
orders of the series expansions, which allows us to estimate the numerical
precision of the hard functions, as described in \cref{sec:results}.

\section{Results}
\label{sec:results}

The analytic expressions for the mass-renormalised contracted four-point
helicity sub-amplitudes, whose computation is discussed in \cref{sec:amps},
combined with the numerical evaluation strategy for the master integrals
described in \cref{sec:MIs}, allow us to construct a script that numerically evaluates
the four-point finite remainders and, after contracting them with
the leptonic decay current, the hard functions of the five-particle process
defined in \cref{eq:hardfunctions}. The analytic form of the master-integral
coefficients, the differential equations for the master integrals together
with their boundary values, and the script for the numerical
evaluation of the hard functions (for both the $0 \to t \bar{b}g\bar\nu\ell$ and 
$ 0 \to \bar{t} bg\nu\bar\ell$ processes) are provided in \textsc{Mathematica} format
and are publicly available in the following repository:
\begin{center}
  \href{https://doi.org/10.5281/zenodo.25053710}{https://doi.org/10.5281/zenodo.25053710}
\end{center}
We refer to the \texttt{README.txt} file in the repository for a description
of the ancillary files and for usage instructions.

\subsection*{Numerical evaluation of the hard functions}

To compute the hard functions, we first evaluate the mass-renormalised
amplitudes numerically. Recall that the amplitudes are computed at $\mu_R=1$,
and that the master integrals are evaluated with $m_t=1$. The numerical evaluation
is therefore performed at $\mu_R=m_t=1$. To obtain the values of the hard
functions at an arbitrary value of $\mu_R$ and at the physical value of $m_t$,
we make use of the $\mu_R$ dependence of the finite remainders, which is derived
in \cref{app:mudep}.

The evaluation proceeds as follows. The kinematic input is a five-particle
phase-space point for the $\tbgvl$ process, given by the four-momenta $p$ at
a fixed precision. We first divide these momenta by $m_t$ to obtain the
rescaled phase-space point $\tilde{p}=p/m_t$, from which we compute the
scalar invariants of the rescaled four-particle kinematics,
$(\tilde{d}_{12},\tilde{d}_{23},\tilde{s}_{W}) = (d_{12},d_{23},s_W)/m_t^2$.
These invariants are rationalised, as required by the DE solver,
and we minimally modify the rescaled
phase-space point such that the invariants computed from it agree with the
rationalised values to around 80 digits. This yields a rescaled
phase-space point with around 80-digit precision, which we denote by
$\tilde{p}_{\mathrm{hp}}$. The corresponding high-precision physical point is
simply $p_{\mathrm{hp}} = m_t\, \tilde{p}_{\mathrm{hp}}$.

The point $\tilde{p}_{\mathrm{hp}}$, the rationalised invariants
$\tilde{d}_{ij}$, and the numerical values of the master integrals (evaluated
at $m_t=1$ and $\mu_R=1$) are then used to evaluate the mass-renormalised amplitudes, from
which the UV and IR poles are subtracted numerically to obtain the finite
remainders. To restore the physical value of $m_t$ and set the
renormalisation scale to a value $\mu_{R,0}$, we evaluate the $\mu_R$-dependent
terms of \cref{app:mudep} at $\mu_R = \mu_{R,0}/m_t$, and multiply the
four-point finite remainders by $m_t$, which restores their mass dimension.
The resulting four-point finite remainders are finally contracted with the
leptonic decay current, evaluated with the physical momenta
$p_{\mathrm{hp}}$, to obtain the hard functions.

We assess the accuracy of the hard-function evaluation by computing the hard
functions twice, with two sets of master-integral results that differ only in
the truncation order of the generalised series expansions performed by the
\textsc{AMFlow} \textsc{C++} solver~\cite{Liu:2017jxz,Liu:2022chg}. We denote
by $n_{\mathrm{exp}}$ this expansion-order parameter, i.e.\ the order at which
the series solution of the differential equations is truncated in each
segment, and we label the two sets of master integrals by $A$ and $B$, with
$n_{\mathrm{exp};B} > n_{\mathrm{exp};A}$. Since the truncation
error of set $B$ is much smaller than that of set $A$, the number of correct
digits of the hard function is estimated from the relative difference of the
two results,
\begin{equation}
	-\log_{10} \bigg|\frac{\cH^{(L)}( n_{\mathrm{exp};A} ) - \cH^{(L)}( n_{\mathrm{exp};B} )}
  {\cH^{(L)}( n_{\mathrm{exp};A} ) + \cH^{(L)}( n_{\mathrm{exp};B} )}\bigg| \,,
\end{equation}
where $\cH^{(L)}(n_{\mathrm{exp}})$ denotes the hard function evaluated with
expansion-order parameter $n_{\mathrm{exp}}$ and, to be conservative, the evaluation with $n_{\mathrm{exp};A}$ is taken for the hard functions. The master-integral coefficients are
always evaluated in high-precision arithmetic with at least 80 significant
digits, so that the precision of the hard functions is limited by the master
integrals rather than by their coefficients.
In addition, since the UV and IR
poles are subtracted numerically to obtain the finite remainders, the
cancellation of the poles can be used as a probe of numerical stability. We are
particularly interested in the cancellation of the $1/\eps$ pole in the hard
functions, since it is the pole closest to the finite part and hence the most
sensitive probe of its numerical precision. 
We define the number of $1/\eps$ 
pole-cancellation digits as
\begin{equation}
  -\log_{10} \bigg|\frac{ \cH^{(L)}\big|_{1/\eps} }{ \cH^{(L)}\big|_{\mathrm{finite}} }\bigg| \,,
\end{equation}
where $\cH^{(L)}\big|_{1/\eps}$ is the $1/\eps$ coefficient of the hard functions before the poles are dropped.

\subsection*{Validations}

We have performed a number of checks to validate our results:
\begin{itemize}
\item In the numerical evaluation of the hard functions, we verify that the
  UV and IR poles cancel within the working precision.
\item We check the validity of the Ward identity: the mass-renormalised contracted four-point helicity amplitudes 
      $\tilde\cA^{(L)}_{4,i}\big(1_t,2_{\bar{b}},3_g,W\big)$ vanish when the
  polarisation vector of the gluon is replaced by its momentum,
  $\varepsilon_3 \to p_3$.
\item The unpolarised tree-level and one-loop renormalised squared matrix
	elements are cross-checked against \textsc{OpenLoops2}~\cite{Buccioni:2019sur}.
\item The $\mu_R$-dependent terms of the finite remainders are validated by
  comparing the results at $\mu_R = \mu_{R,0} \neq 1$, obtained using
  \cref{eq:deltaF1L,eq:deltaF2L}, with the results obtained at $\mu_R = 1$
  for the rescaled kinematics $p \to p/\mu_{R,0}$, $m_t \to m_t/\mu_{R,0}$.
\item We explicitly check at several phase-space points that restoring the
  physical value of $m_t$ through the $\mu_R$ dependence of the finite
  remainders agrees with an evaluation that keeps the full $m_t$ dependence.
  For the latter, the master integrals with $m_t \neq 1$ are evaluated with
  \textsc{AMFlow}.
\item We verify that the unpolarised hard functions are independent of the
  choice of the reference vector $\eta$ defining the top-quark spin states.
  Evaluating them with several different reference vectors at the same
  phase-space point gives identical results within the working precision,
  whereas the individual polarised hard functions change, as expected.
\item We reproduce the benchmark result for the unpolarised hard function of
  $bg\to tW$ production of Ref.~\cite{Chen:2022wiu}. 
\end{itemize}

\subsection*{Benchmark evaluations}

We provide a benchmark numerical evaluation for the following radiative decay process
\begin{equation}
	\bar{t}(-p_1) \to \bar{b}(p_2) + g(p_3) + \bar{\nu}_\ell(p_4) + \ell(p_5) \,,
\end{equation}
using the following, randomly selected, phase-space point (in units of GeV):
\begin{align}
\begin{aligned}
	p_1 & = \left(-257.015841646, 0, 0, -192.761881235 \right)\,, \\
	p_2 & = \left(93.9789124400, 33.4581842147, -35.9030210748, 80.1471083082 \right) \,, \\
	p_3 & = \left(42.0389603441, 26.4538041639, 22.8098606000, 23.3918937130 \right)\,, \\
	p_4 & = \left(94.1377209011, -34.0430321495, 19.3533539209, 85.6062506511 \right)\,, \\
	p_5 & = \left(26.8602479611, -25.8689562292, -6.26019344615, 3.61662856248 \right)\,, 
\end{aligned}
\label{eq:PSpoint}
\end{align}
which corresponds to $m_t=170~\GeV$, with the reference momentum defining the top-quark spinors chosen as
\begin{equation}
	\eta = \left(3,2,2,1\right) \,, 
\label{eq:refmom}
\end{equation}
together with the following parameters:
\begin{equation}
\begin{alignedat}{2}
        \alpha_s &= 0.118 \,,  \hspace{7em} \alpha^{-1} &&= 137 \,, \\
        M_Z &= 91.188~\GeV\,, \hspace{4em} \Gamma_Z &&= 2.4414~\GeV\,, \\
        M_W &= 80.419~\GeV\,, \hspace{4em} \Gamma_W &&= 2.0476~\GeV\,, \\
	n_l &= 5 \,, \hspace{9em}  n_h &&= 1\,.
\end{alignedat}
\label{eq:inputparameters}
\end{equation}
We employ the complex-mass scheme, in which the vector-boson masses and the electroweak couplings are complex. The weak
mixing angle is obtained from the complex gauge-boson masses,
\begin{equation}
  \sin^2\theta_W = 1 - \frac{\mu_W^2}{\mu_Z^2} \,, \qquad
  \mu_V^2 = M_V^2 - i\, M_V \Gamma_V \quad (V = W, Z) \,,
  \label{eq:complexmass}
\end{equation}
and the weak coupling is given by $g_W^2 = e^2/\sin^2\theta_W$, with
$e^2 = 4\pi\alpha$. $M_V$ and $\Gamma_V$ are the physical mass and width of the vector boson. 
The resulting complex coupling enters the squared
amplitudes through $|g_W^2|^2$. The $W$-boson propagator is defined in \cref{eq:Wpropagator}.

The values of the polarised and unpolarised hard functions (in units of GeV$^{-2}$), 
defined in \cref{eq:hardfunctions}, at the phase-space point and with the input 
parameters specified in \cref{eq:PSpoint,eq:inputparameters} for $\mu_R = 1$~GeV are
\begin{subequations}
\begin{align}
  \cH^{(0)+} &= 2.2357619 \cdot 10^{-3} \,, &
  \cH^{(1)+} &= -4.6579531 \cdot 10^{-3} \,, &
  \cH^{(2)+} &= 5.0374859 \cdot 10^{-3} \,, \\
  \cH^{(0)-} &= 2.0800128 \cdot 10^{-3} \,, &
  \cH^{(1)-} &= -4.3334391 \cdot 10^{-3} \,, &
  \cH^{(2)-} &= 4.6966171 \cdot 10^{-3} \,, \\
  \cH^{(0)\phantom{-}} &= 2.1578874 \cdot 10^{-3} \,, &
  \cH^{(1)\phantom{-}} &= -4.4956961 \cdot 10^{-3} \,, &
  \cH^{(2)\phantom{-}} &= 4.8670515 \cdot 10^{-3} \,,
\end{align}
\end{subequations}
while for $\mu_R = 19$~GeV,
\begin{subequations}
\begin{align}
  \cH^{(0)+} &= 2.2357619 \cdot 10^{-3} \,, &
  \cH^{(1)+} &= 2.4845849 \cdot 10^{-4} \,, &
  \cH^{(2)+} &= 3.6072011 \cdot 10^{-5} \,, \\
  \cH^{(0)-} &= 2.0800128 \cdot 10^{-3} \,, &
  \cH^{(1)-} &= 2.3117881 \cdot 10^{-4} \,, &
  \cH^{(2)-} &= 4.3688771 \cdot 10^{-5} \,, \\
  \cH^{(0)\phantom{-}} &= 2.1578874 \cdot 10^{-3} \,, &
  \cH^{(1)\phantom{-}} &= 2.3981865 \cdot 10^{-4} \,, &
  \cH^{(2)\phantom{-}} &= 3.9880391 \cdot 10^{-5} \,.
\end{align}
\end{subequations}
The high-precision values for the phase-space points and hard functions, together with the values of the mass-renormalised amplitudes, renormalised amplitudes
and finite remainders for specific helicity configurations can be accessed from the numerical evaluation script included in the ancillary files.
The evaluation time of the hard functions depends largely on the number of
segments\footnote{The number of segments is obtained with \textsc{AMFlow}'s 
routine \texttt{RunSegment}, which takes as input the singularities of the differential
equation along the straight path from the boundary point to the target point
and returns the expansion points the solver would use.}
needed to transport the master integrals from the boundary point to
the target point with the generalised series expansion
method~\cite{Moriello:2019yhu}. To illustrate this dependence, we evaluate the
hard functions at the phase-space point in \cref{eq:PSpoint} using three
different boundary points, which require on average 7, 33 and 43 segments per family and lead to
evaluation times for the hard functions of 3, 7.6 and 10.5 minutes, respectively, on a single core of
an \textit{Intel(R) Xeon(R) w5-2465X CPU}. 
On average, about 90\% of the evaluation time is
spent on the evaluation of the master integrals.
In \cref{app:benchmark_tw} we provide benchmark values of the unpolarised hard functions 
in the case of $tW$ production both for on-shell and off-shell $W$ bosons.

\subsection*{Evaluation on phase-space slices}

We now present the numerical evaluation of the hard functions on two- and one-dimensional slices of the phase space.
To achieve this, we employ the phase-space parametrisation of Ref.~\cite{Brucherseifer:2013iv},
which maps the four-body decay kinematics, $p_t = p_b + p_g + p_\nu + p_\ell$,\footnote{
The map to the momenta used in the amplitude computation in
\cref{eq:processdefinition} is $p_t=-p_1$, $p_b=p_2$, $p_g=p_3$,
$p_\nu = p_4$, $p_\ell = p_5$.}
onto six dimensionless parameters $\lbrace x_1,x_2,x_3,x_7,x_8,x_9\rbrace$ with $0 \le x_i \le 1$,
following the labelling convention of Ref.~\cite{Brucherseifer:2013iv}.
We repeat the four-momenta construction here for clarity.
We start with the parametrisation of the top-quark, bottom-quark and gluon momenta:
\begin{align}
p_t^\mu &=
m_t(1,0,0,0),
\\
p_b^\mu &=
E_b(1,0,0,1),
\\
p_g^\mu &=
E_g
\left(
1,\,
\sin\theta_g\cos\phi_g,\,
\sin\theta_g\sin\phi_g,\,
\cos\theta_g
\right).
\end{align}
The momentum of the off-shell $W$ boson follows from
momentum conservation,
\begin{align}
p_W^\mu &=
p_t^\mu-p_b^\mu-p_g^\mu
\nonumber\\
&=
\left(
m_t-E_b-E_g,\,
-E_g\sin\theta_g\cos\phi_g,\,
-E_g\sin\theta_g\sin\phi_g,\,
-E_b-E_g\cos\theta_g
\right).
\end{align}
The gluon energy and direction are specified by $x_1, x_2, x_3$ as follows
\begin{equation}
E_g=x_1 \frac{m_t^2-p_W^2}{2m_t} \,,\qquad \cos\theta_g = 1-2x_2 \,, \qquad \phi_g=2\pi x_3 \,,
\end{equation}
while the bottom-quark energy is given by
\begin{equation}
E_b =
\frac{(m_t^2-p_W^2)(1-x_1)}
{2m_t\left[
1-x_1\left(1-\frac{p_W^2}{m_t^2}\right)x_2
\right]} .
\end{equation}
The $W$-boson virtuality is generated using the variable $x_7$ as follows
\begin{equation}
p_W^2 = M_W^2+M_W\Gamma_W\tan\xi \,,
\end{equation}
where
\begin{align}
	\xi &=\xi_{\min}+\left(\xi_{\max}-\xi_{\min}\right)x_7 \,, \\
	\xi_{\min} & = -\arctan\left(\frac{M_W}{\Gamma_W}\right) \,, \\
	\xi_{\max} & = \arctan\left(\frac{m_t^2-M_W^2}{M_W\Gamma_W}\right) \,.
\end{align}
The leptonic decay is constructed in the rest frame of the
$W$ boson. In this frame, the neutrino and charged lepton are
back-to-back and their momenta are given by
\begin{align}
\bar{p}_\nu^{\mu} &=
\frac{\sqrt{p_W^2}}{2}
\left(
1,\,
\sin\theta_5\cos\phi_5,\,
\sin\theta_5\sin\phi_5,\,
\cos\theta_5
\right),
\\
\bar{p}_\ell^{\mu} &=
\frac{\sqrt{p_W^2}}{2}
\left(
1,\,
-\sin\theta_5\cos\phi_5,\,
-\sin\theta_5\sin\phi_5,\,
-\cos\theta_5
\right),
\end{align}
where the leptonic decay angles are parametrised by
\begin{align}
\cos\theta_5 &= 1-2x_8,
\qquad
\phi_5=2\pi x_9.
\end{align}
Finally, the neutrino and charged-lepton momenta in the top-quark rest
frame are obtained by boosting the corresponding momenta from the $W$-boson rest frame
\begin{align}
p_\nu^\mu &= \Lambda^\mu{}_{\rho}(p_W)\,\bar{p}_\nu^{\rho},
\qquad
p_\ell^\mu = \Lambda^\mu{}_{\rho}(p_W)\,\bar{p}_\ell^{\rho}.
\end{align}

\begin{figure}[t!]
    \centering
    \includegraphics[width=0.31\linewidth]{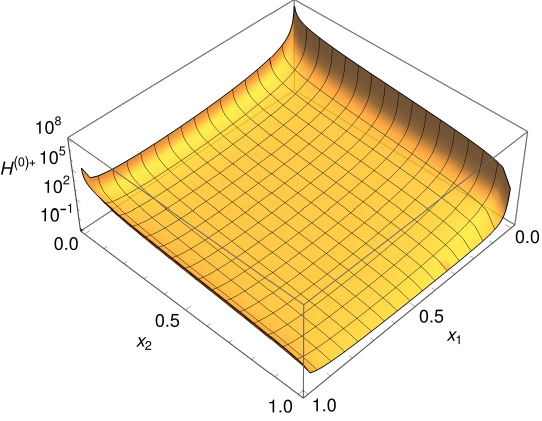} 
    \includegraphics[width=0.31\linewidth]{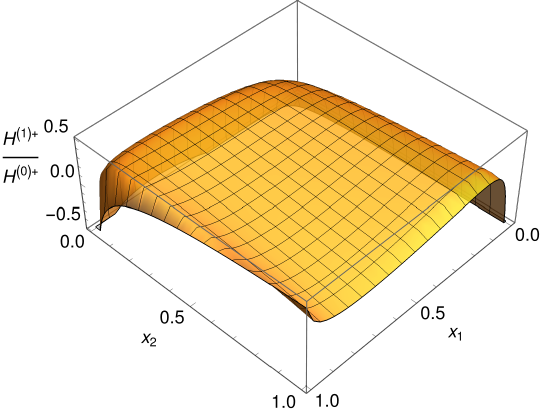} 
    \includegraphics[width=0.31\linewidth]{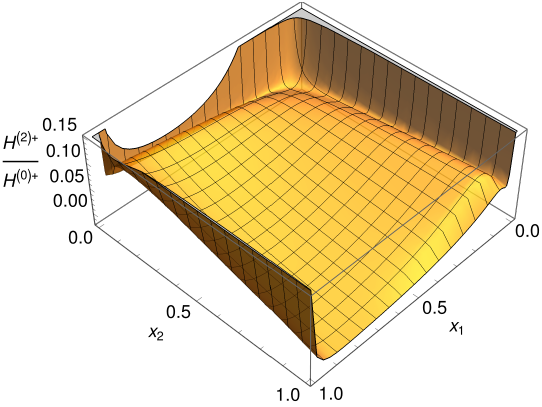}  \\
	\vspace{0.4cm} 
	$\cH^{(0)+}[\GeV^{-2}]$ \qquad\qquad \qquad\qquad \quad
	$\cH^{(1)+}/\cH^{(0)+}$ \qquad\qquad \qquad\qquad \quad
	$\cH^{(2)+}/\cH^{(0)+}$ \\
	\vspace{0.4cm} 
    \includegraphics[width=0.31\linewidth]{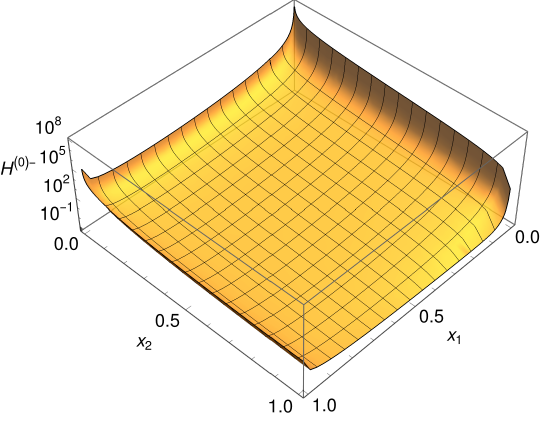} 
    \includegraphics[width=0.31\linewidth]{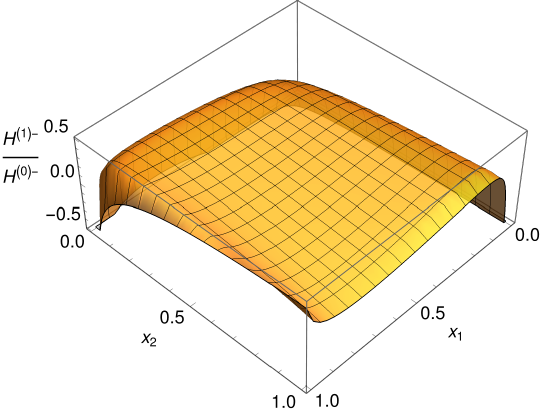} 
    \includegraphics[width=0.31\linewidth]{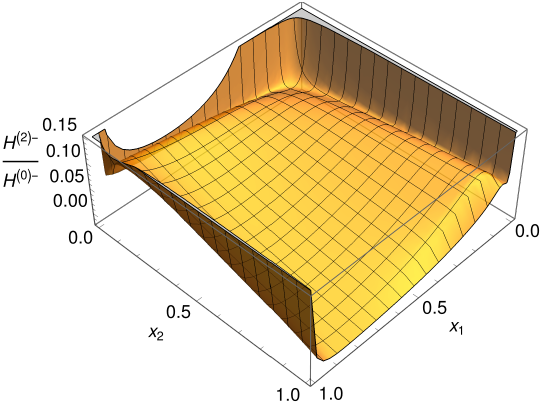}  \\
	$\cH^{(0)-}[\GeV^{-2}]$ \qquad\qquad \qquad\qquad \quad
	$\cH^{(1)-}/\cH^{(0)-}$ \qquad\qquad \qquad\qquad \quad
	$\cH^{(2)-}/\cH^{(0)-}$ 
	\caption{Polarised hard functions at tree level, one loop and two loops defined in \cref{eq:hardfunctions} 
	for the $\bar{t} \to \bar{b} g \bar{\nu} \ell$ decay process 
	evaluated on the $(x_1, x_2)$ surface (see text for the description of the phase-space parametrisation).
	Both one- and two-loop hard functions are normalised to tree level.}
\label{fig:hardfunctions_x1x2}
\end{figure}

\begin{figure}[t]
    \centering
    \includegraphics[width=0.31\linewidth]{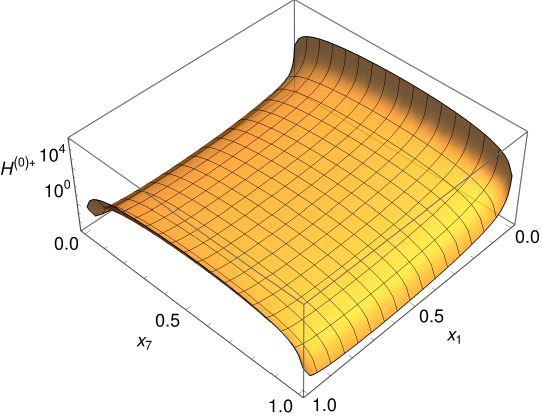} 
    \includegraphics[width=0.31\linewidth]{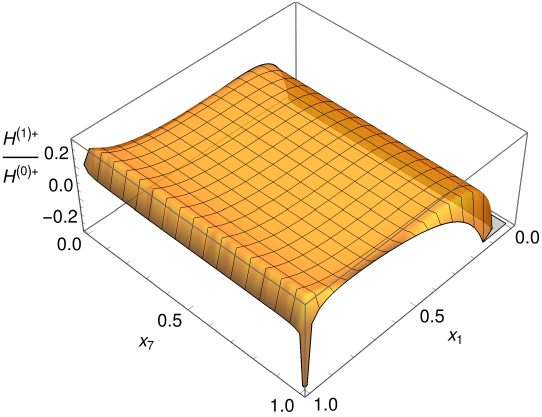} 
    \includegraphics[width=0.31\linewidth]{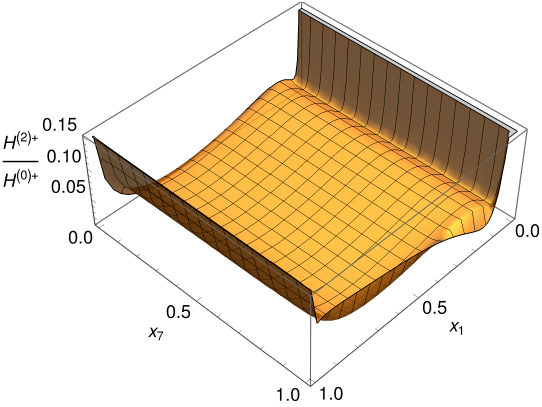}  \\
	\vspace{0.4cm} 
	$\cH^{(0)+}[\GeV^{-2}]$ \qquad\qquad \qquad\qquad \quad
	$\cH^{(1)+}/\cH^{(0)+}$ \qquad\qquad \qquad\qquad \quad
	$\cH^{(2)+}/\cH^{(0)+}$ \\
	\vspace{0.4cm} 
    \includegraphics[width=0.31\linewidth]{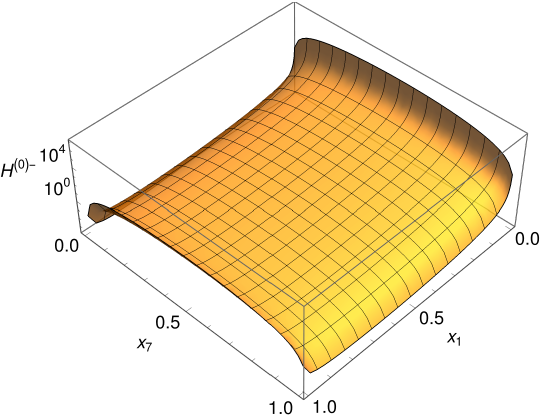} 
    \includegraphics[width=0.31\linewidth]{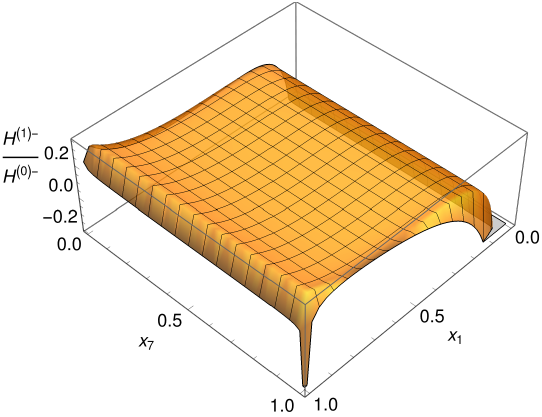} 
    \includegraphics[width=0.31\linewidth]{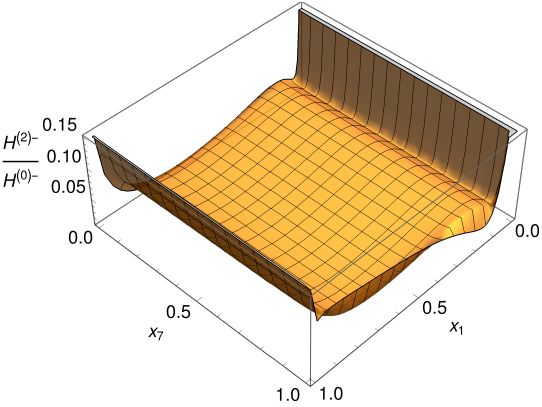}  \\
	$\cH^{(0)-}[\GeV^{-2}]$ \qquad\qquad \qquad\qquad \quad
	$\cH^{(1)-}/\cH^{(0)-}$ \qquad\qquad \qquad\qquad \quad
	$\cH^{(2)-}/\cH^{(0)-}$ 
	\caption{Same as \cref{fig:hardfunctions_x1x2} but for the $(x_1, x_7)$ surface.}
\label{fig:hardfunctions_x1x7}
\end{figure}

\begin{figure}[t]
    \centering
    \includegraphics[width=0.328\linewidth]{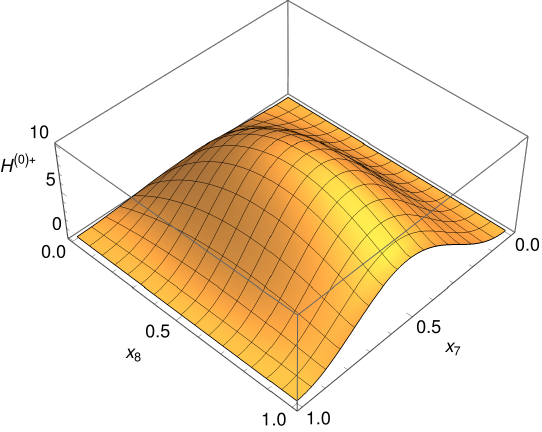} 
    \includegraphics[width=0.328\linewidth]{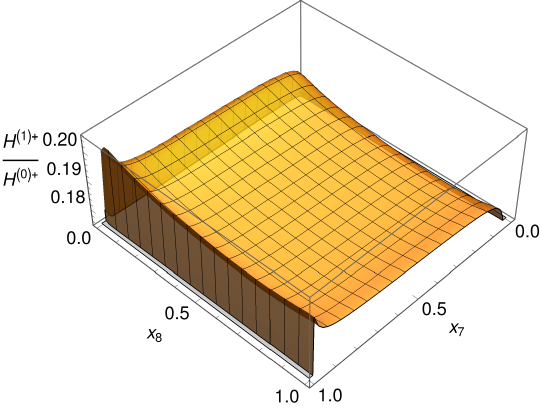} 
    \includegraphics[width=0.328\linewidth]{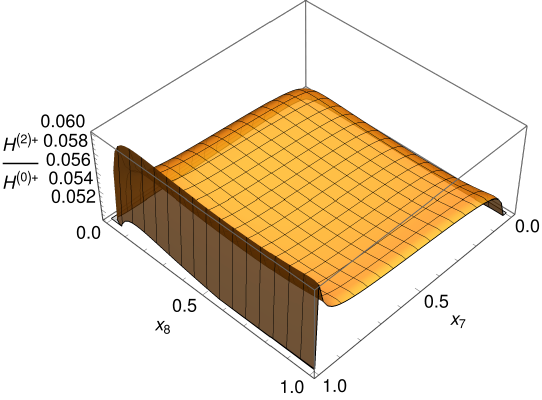}  \\
	\vspace{0.4cm} 
	$\cH^{(0)+}[\GeV^{-2}]$ \qquad\qquad \qquad\qquad \quad
	$\cH^{(1)+}/\cH^{(0)+}$ \qquad\qquad \qquad\qquad \quad
	$\cH^{(2)+}/\cH^{(0)+}$ \\
	\vspace{0.4cm} 
    \includegraphics[width=0.328\linewidth]{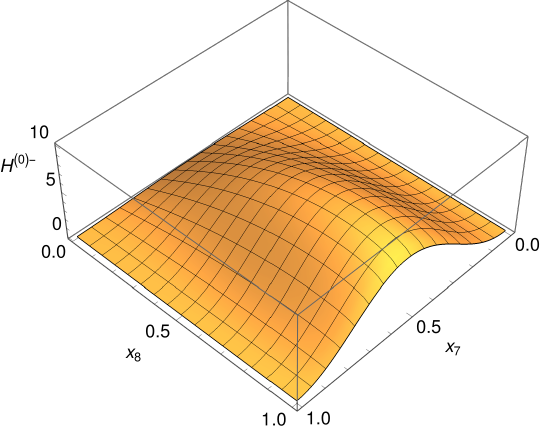} 
    \includegraphics[width=0.328\linewidth]{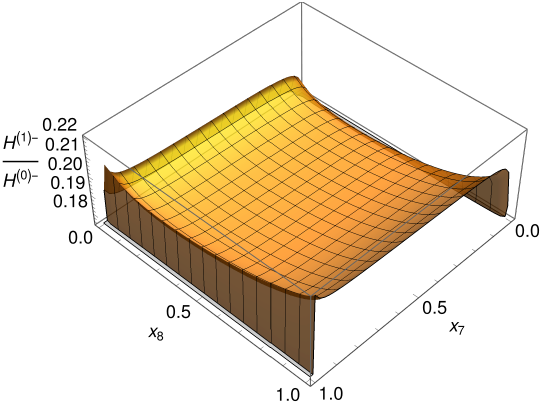} 
    \includegraphics[width=0.328\linewidth]{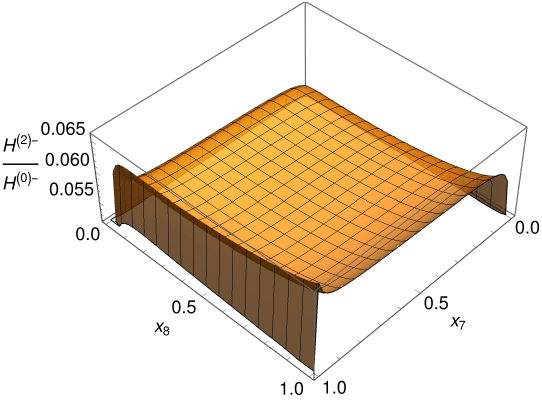}  \\
	$\cH^{(0)-}[\GeV^{-2}]$ \qquad\qquad \qquad\qquad \quad
	$\cH^{(1)-}/\cH^{(0)-}$ \qquad\qquad \qquad\qquad \quad
	$\cH^{(2)-}/\cH^{(0)-}$ 
	\caption{Same as \cref{fig:hardfunctions_x1x2} but for the $(x_7, x_8)$ surface.}
\label{fig:hardfunctions_x7x8}
\end{figure}

\begin{figure}[t]
  \centering
  \includegraphics[width=0.5\linewidth]{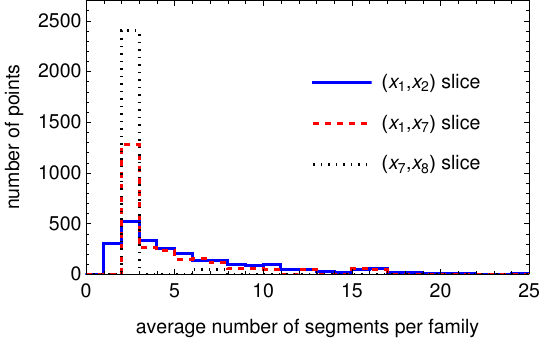}
\caption{Distributions of the average number of segments per integral family
  required for the master-integral evaluation on the $(x_1,x_2)$, $(x_1,x_7)$
  and $(x_7,x_8)$ slices, each consisting of $50\times50$ phase-space points.}
  \label{fig:segments2Dslices}
\end{figure}

\begin{figure}[t!]
    \centering
    \includegraphics[width=0.48\linewidth]{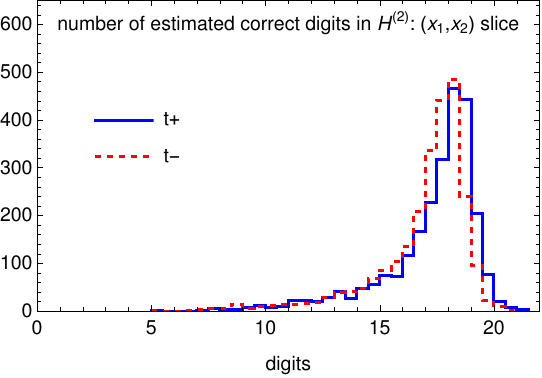}\quad
    \includegraphics[width=0.48\linewidth]{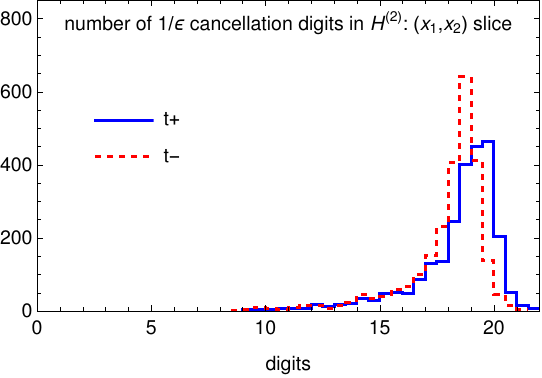}  \\
    \includegraphics[width=0.48\linewidth]{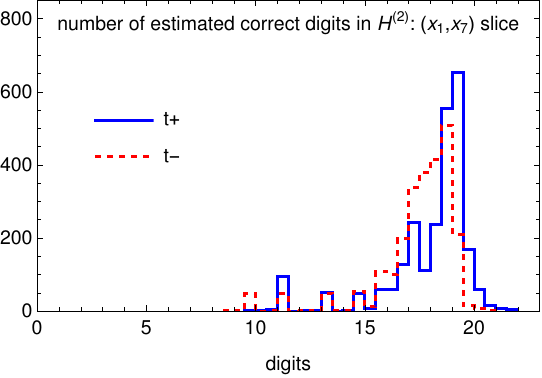}\quad
    \includegraphics[width=0.48\linewidth]{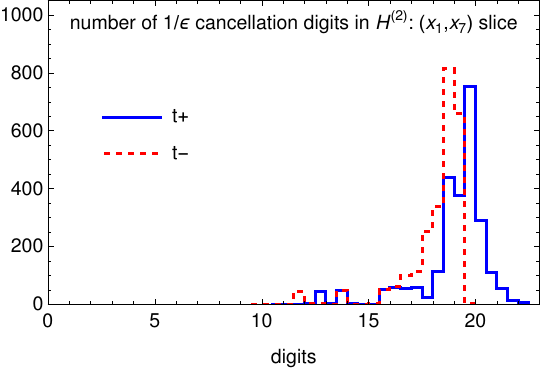}  \\
    \includegraphics[width=0.48\linewidth]{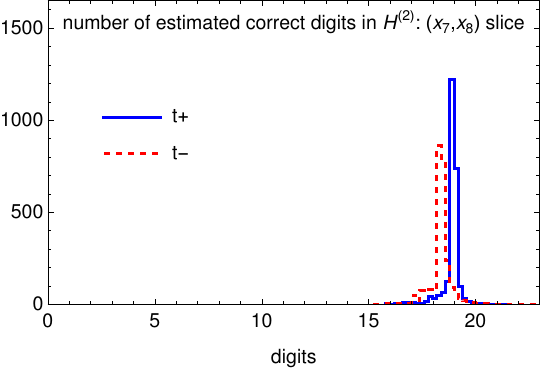}\quad
    \includegraphics[width=0.48\linewidth]{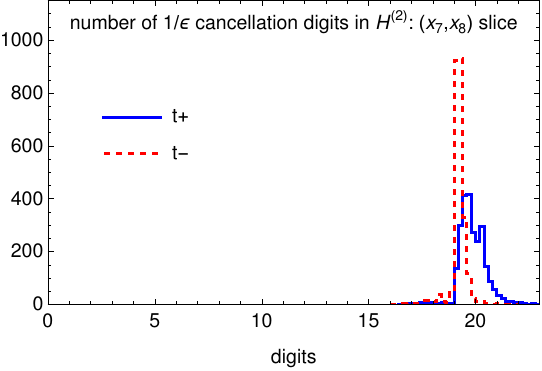}  
	\caption{Estimated number of correct digits for the polarised two-loop hard functions
	(left column) and number of digits to which the $1/\eps$ pole cancels in the polarised two-loop 
	hard functions (right column), for the evaluations on the $(x_1,x_2)$ (top
	row), $(x_1,x_7)$ (middle row) and $(x_7,x_8)$ (bottom row) slices.
	\texttt{t+} (\texttt{t-}) is the two-loop polarised hard function, $\cH^{(2)+}$ ($\cH^{(2)-}$),
	defined in \cref{eq:hardfunctions}.
	}
\label{fig:estimated_correct_digits}
\end{figure}

In \cref{fig:hardfunctions_x1x2,fig:hardfunctions_x1x7,fig:hardfunctions_x7x8},
we show the polarised hard functions at tree level, one loop and two loops as
functions of $(x_1,x_2)$, $(x_1,x_7)$ and $(x_7,x_8)$, respectively,
using the
top-quark reference vector given in \cref{eq:refmom}. Each of the three
surfaces is generated on a $50\times50$ grid of points.
The variables that are not varied in a given plot are fixed to
\begin{equation}
  x_1 = 0.3 \,,\qquad
  x_2 = 0.3 \,,\qquad
  x_3 = 0.15 \,,\qquad
  x_7 = 0.5 \,,\qquad
  x_8 = 0.4 \,,\qquad
  x_9 = 0.4 \,,
\end{equation}
and we have used $m_t = 173~\GeV$ and $\mu_R = 19~\GeV$.
For the numerical evaluation on the $(x_1,x_2)$, $(x_1,x_7)$ and $(x_7,x_8)$
slices, for each phase-space point and each integral family we choose, among
the fourteen sets of boundary values described in \cref{sec:MIs}, the boundary
point that requires the smallest number of segments. In practice, for the
points of these slices the choice always falls on four of the fourteen
boundary points.
With this choice, the average number of
segments per integral family and phase-space point is 6, 5 and 3 for the
$(x_1,x_2)$, $(x_1,x_7)$ and $(x_7,x_8)$ surfaces, respectively. In
\cref{fig:segments2Dslices}, we show the distribution of the average number
of segments per integral family required for the master-integral evaluation
on the three surfaces.
To assess the accuracy of the hard functions, we show in \cref{fig:estimated_correct_digits} 
the
estimated number of correct digits for the two polarised hard functions,
together with the number of $1/\eps$ pole-cancellation digits, for the
evaluations on the $(x_1,x_2)$, $(x_1,x_7)$ and $(x_7,x_8)$ slices.

\begin{figure}[t]
    \centering
    \includegraphics[width=0.4\linewidth]{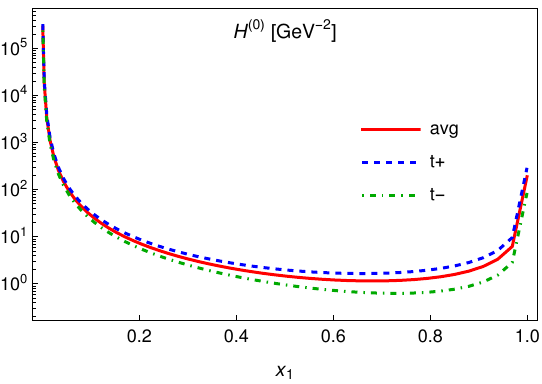}\quad
    \includegraphics[width=0.4\linewidth]{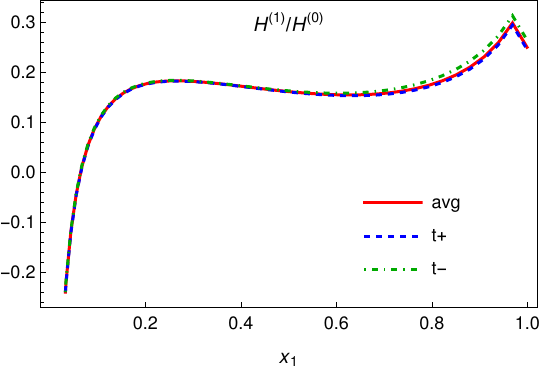} \\
	\vspace{0.35cm}
    \includegraphics[width=0.4\linewidth]{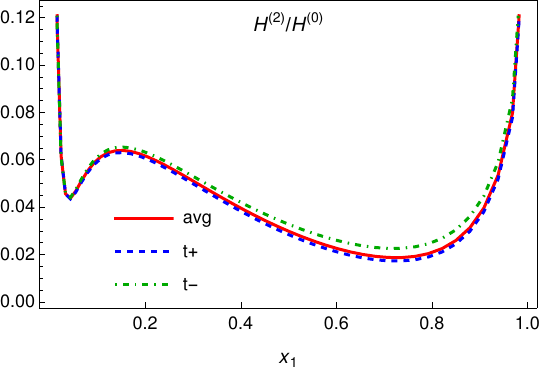} 
	\caption{Polarised and unpolarised hard functions at tree level, one loop and two loops defined in \cref{eq:hardfunctions} 
	for the $\bar{t} \to \bar{b} g \bar{\nu} \ell$ decay process 
	as functions of $x_1$ (see text for the description of the phase-space parametrisation).
	The labels \texttt{avg}, \texttt{t+} and \texttt{t-} denote $\cH^{(L)}$, $\cH^{(L)+}$ and $\cH^{(L)-}$, respectively.
	Both one- and two-loop hard functions are normalised to tree level.
	}
\label{fig:hardfunctions_x1slice}
\end{figure}
\begin{figure}[t]
    \centering
    \includegraphics[width=0.4\linewidth]{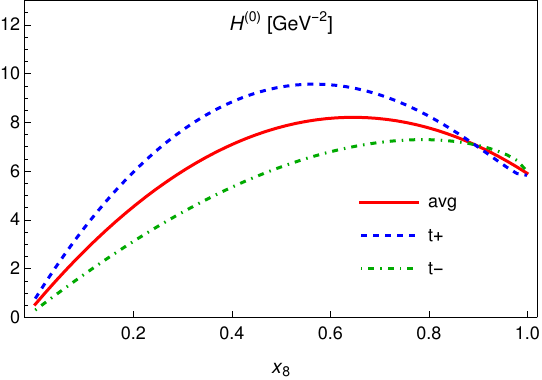}\quad
    \includegraphics[width=0.4\linewidth]{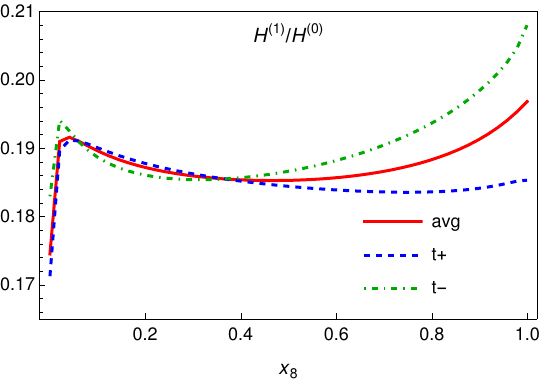} \\
	\vspace{0.35cm}
    \includegraphics[width=0.4\linewidth]{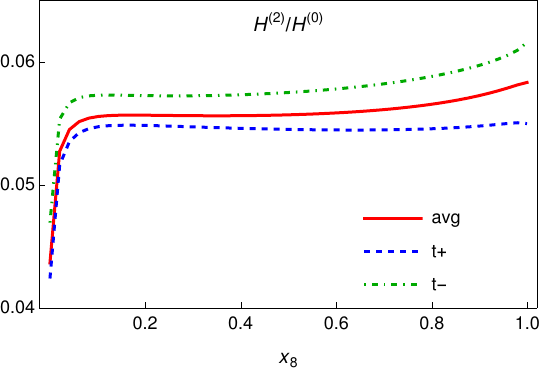} 
	\caption{Same as \cref{fig:hardfunctions_x1slice} but for the $x_8$ univariate slice.}
\label{fig:hardfunctions_x8slice}
\end{figure}

We now turn to the hard functions along one-dimensional slices of the phase
space, obtained by additionally fixing one of the two varied parameters of a
two-dimensional slice.
This allows a closer look at the two polarised hard
functions together with their average. \cref{fig:hardfunctions_x1slice} shows
the polarised and unpolarised hard functions at tree level, one loop and two
loops along a slice in $x_1$,
with the remaining parameters fixed to
\begin{equation}
  x_2 = 0.4815 \,,\qquad
  x_3 = 0.15 \,,\qquad
  x_7 = 0.5 \,,\qquad
  x_8 = 0.4 \,,\qquad
  x_9 = 0.4 \,.
\end{equation}
Similarly, \cref{fig:hardfunctions_x8slice} shows the dependence of the hard
functions on $x_8$, with the remaining parameters fixed to
\begin{equation}
  x_1 = 0.3 \,,\qquad
  x_2 = 0.3 \,,\qquad
  x_3 = 0.15 \,,\qquad
  x_7 = 0.4695 \,,\qquad
  x_9 = 0.4 \,.
\end{equation}

\section{Conclusions}
\label{sec:conclusions}

We have computed the two-loop QCD corrections to the radiative top-quark decay processes
$\bar{t}\to \bar{b}g\bar\nu\ell$ and 
$t\to bg\nu\bar\ell$, including the decay of the
off-shell $W$ boson into a lepton--neutrino pair. This calculation will
enable the NNLO QCD computation of top-quark pair production in association
with a jet, with the top-quark decays included in the narrow-width
approximation (NWA). 
In particular, our results provide the two-loop QCD corrections to the decay
stage for the contribution in which the top-quark pair is produced at leading
order and the jet is radiated in the top-quark decay.
Since we compute helicity amplitudes, the top-quark spin correlations can be retained in the NWA calculation.

We have derived analytic expressions for the coefficients of the master
integrals of the mass-renormalised four-point helicity amplitudes. These
coefficients are reconstructed with finite-field techniques as functions of
momentum-twistor variables. The master integrals
are evaluated by solving their differential equations with the generalised
series expansion method, as implemented in the \textsc{C++} differential-equation
solver of \textsc{AMFlow}. Combining these two ingredients, we have constructed
a numerical evaluation script for the hard functions, which we make publicly
available. We have presented numerical results for the polarised and
unpolarised hard functions at a benchmark phase-space point, as well as on
two- and one-dimensional slices of the phase space, demonstrating that our
results can be evaluated efficiently over large sets of phase-space points.
For large-scale evaluations, higher efficiency can be achieved by appropriately choosing the boundary points for the
master-integral evaluation that minimise the evaluation time per point. 
For phenomenological applications, our evaluation script can
be used either to construct interpolation grids or to perform event
reweighting~\cite{Bevilacqua:2011xh} in the computation of the double-virtual cross section.
We leave the construction of numerical grids, including a study of different interpolation approaches~\cite{Breso-Pla:2024pda}, to future work.

Although our implementation is applicable to phenomenological
studies, recent progress in the computation of Feynman integrals involving elliptic sectors
suggests several directions for improving the amplitude representation and
its numerical evaluation. An analytic cancellation of the poles could
potentially be obtained, without a canonical basis of master integrals, by
finding relations among the $\eps$-expanded master-integral
components~\cite{Ma:2025mog,Bera:2026iqf}. Moreover, given the improved
understanding of how to construct canonical bases for elliptic Feynman
integrals~\cite{Gorges:2023zgv,Dlapa:2022wdu,Frellesvig:2023iwr,e-collaboration:2025frv,Duhr:2025lbz,Chen:2025hzq,Forner:2026vby},
for example as recently achieved for the two-loop QCD amplitudes for
$pp\to t\bar{t}$~\cite{Buccioni:2026zva}, applying these developments to the
$\tbgw$ process would be an interesting avenue to explore.

\section*{Acknowledgements}
We thank Manfred Kraus for collaboration in the early stages of this project, Simon Badger for collaboration on the codebase and Dhimiter Canko for useful discussions on the numerical evaluation of the master integrals.
We also thank Simon Badger, Dhimiter Canko, Rene Poncelet and Simone Zoia for comments on the manuscript.
C.B.~acknowledges funding from the Italian Ministry of Universities and Research (MUR) through FARE grant R207777C4R and from the Max Planck-IAS-NTU Center for Particle Physics, Cosmology and Geometry.
H.B.H.~has been supported by an appointment to the JRG Program at the APCTP through the Science and Technology Promotion Fund and Lottery Fund of the Korean Government and by the Korean Local Governments~--~Gyeongsangbuk-do Province and Pohang City. An AI agent (Claude Code) was used to assist with code optimisation.

\appendix
\crefalias{section}{appendix}
\crefalias{subsection}{subappendix}

\section{Renormalisation constants}
\label{app:renormalisation}

In this appendix, we collect the renormalisation constants entering \cref{eq:mren,eq:ren}. 
Their perturbative expansions in the strong coupling read
\begin{align}
	\bar\alpha_s &= \alpha_s \; \bigg\lbrace 1 + \bigg(\frac{\alpha_s}{4\pi}\bigg) \dZ_{\alpha_s}^{(1)} 
	+ \bigg(\frac{\alpha_s}{4\pi}\bigg)^2 \dZ_{\alpha_s}^{(2)} \bigg\rbrace + \cO\left( \alpha_s^4 \right) \,, \\
	Z_{m} &= 1 + \bigg(\frac{\bar\alpha_s}{4\pi}\bigg) \dZ_{m}^{(1)} + \bigg(\frac{\bar\alpha_s}{4\pi}\bigg)^2 \dZ_{m}^{(2)} + \cO\left( \bar\alpha_s^3 \right) \,, \\
	Z_{t} &= 1 + \bigg(\frac{\bar\alpha_s}{4\pi}\bigg) \dZ_{t}^{(1)} + \bigg(\frac{\bar\alpha_s}{4\pi}\bigg)^2 \dZ_{t}^{(2)} + \cO\left( \bar\alpha_s^3 \right) \,, \\
	Z_{b} &= 1 + \bigg(\frac{\bar\alpha_s}{4\pi}\bigg) \dZ_{b}^{(1)} + \bigg(\frac{\bar\alpha_s}{4\pi}\bigg)^2 \dZ_{b}^{(2)} + \cO\left( \bar\alpha_s^3 \right) \,, \\
	Z_{g} &= 1 + \bigg(\frac{\bar\alpha_s}{4\pi}\bigg) \dZ_{g}^{(1)} + \bigg(\frac{\bar\alpha_s}{4\pi}\bigg)^2 \dZ_{g}^{(2)} + \cO\left( \bar\alpha_s^3 \right) \,,
\end{align}
where $\bar\alpha_s$ and $\alpha_s$ denote the bare and renormalised strong
couplings, respectively. Following Refs.~\cite{Badger:2021owl,Badger:2024gjs,Badger:2025ljy},
we express the mass-renormalisation counterterms in an integral
representation, i.e.\ as rational functions of $\eps$ and $m_t$ multiplying
scalar Feynman integrals. In this way, the counterterms can be added to the
bare amplitudes before the IBP reduction, and the mass-renormalised amplitudes
are reduced to master integrals and reconstructed directly within our
finite-field framework. In those works, the integral
representation of the counterterms was given only in the leading-colour limit.
Here, we provide the full-colour expressions in the tHV scheme (see Refs.~\cite{Gray:1990yh,Melnikov:2000zc} for the analytic results in terms of transcendental constants):
\begin{align} \label{eq:dZm}
	\dZ_m^{(1)} = {} & C_F \; \frac{(1-\eps)(3-2\eps) }{(1-2\eps) m_t^2} \; I^{(1)}_1 \,, \\
	\dZ_m^{(2)} = {} & C_F^2 \; \bigg\lbrace
	 \frac{ (1 - \eps)^2 (3 - 9 \eps + 8 \eps^4) }{ 2 \eps^2 (1 - 2 \eps)^2 m_t^4 }  \, I^{(2)}_1
	+ \frac{ (1 - \eps) (4 - 5 \eps - 6 \eps^2 + 8 \eps^3) }{ \eps (1 - 2 \eps) m_t^2 }  \, I^{(2)}_2 \nonumber \\
	& \qquad\; + \frac{ (1 + \eps) (1 - 2 \eps) (-2 - \eps + 2 \eps^2) }{ 2 \eps^2 m_t^2 }  \, I^{(2)}_3 \bigg\rbrace \nonumber \\
	& + C_F C_A \; \bigg\lbrace 
	-\frac{3 (1 - \eps)^3}{4 \eps^2 (1 - 2 \eps) m_t^4} \, I^{(2)}_1 
	+\frac{(1 - \eps)^2 (-2 + \eps + 4 \eps^2)}{\eps (1 - 4 \eps) m_t^2} \, I^{(2)}_2 \nonumber \\
	& \qquad\qquad\quad - \frac{ (1 + \eps) (1 - 2 \eps) (-2 - \eps + 2 \eps^2) }{ 4 \eps^2 m_t^2 }  \, I^{(2)}_3 \bigg\rbrace  \\
	& + C_F T_F n_l  \; \frac{(1-\eps) (1-2\eps) }{(1-4\eps) m_t^2} \, I^{(2)}_2   \nonumber \\
	& + C_F T_F n_h  \; \bigg\lbrace \frac{3 (1 - \eps)^3 (1 + 2 \eps)}{4 \eps (1 + \eps) (1 - 2 \eps) m_t^4} I^{(2)}_1
	- \frac{(2 - \eps - 5 \eps^2 + 2 \eps^3)}{4 \eps (1 + \eps) m_t^2} I^{(2)}_2  \bigg\rbrace \,. \nonumber
\end{align}
The integrals $I^{(L)}_i$ appearing in the above mass-counterterms are defined as
\begin{align} \label{eq:dZmInt}
	I^{(1)}_1 &= e^{\eps \gamma_E} \int \dk{1} \; \frac{1}{k_1^2-m_t^2} \,, \\
	I^{(2)}_1 &= e^{2\eps \gamma_E} \int \dk{1}\dk{2} \; \frac{1}{(k_1^2-m_t^2) (k_2^2-m_t^2)} \,, \\
	I^{(2)}_2 &= e^{2\eps \gamma_E} \int \dk{1}\dk{2} \; \frac{1}{(k_1^2-m_t^2) k_2^2 (k_1+k_2+p)^2} \,, \\
	I^{(2)}_3 &= e^{2\eps \gamma_E} \int \dk{1}\dk{2} \; \frac{1}{(k_1^2-m_t^2) (k_2^2-m_t^2) ((k_1+k_2+p)^2-m_t^2)} \,,
\end{align}
with $p^2=m_t^2$.
The renormalisation constants of the strong coupling at one and two loops read
\begin{align} \label{eq:Zas}
        \dZ^{(1)}_{\as} &= -\frac{\beta_0}{\epsilon} \,, \\
	\dZ^{(2)}_{\as} & =  \frac{\beta_0^2}{\epsilon^2} - \frac{\beta_1}{2 \epsilon} \,, 
\end{align}
and the top-quark wavefunction renormalisation constants are given by~\cite{Melnikov:2000zc}
\begin{align} \label{eq:Ztop}
	\dZ^{(1)}_{t} = {} & \frac{e^{\eps \gamma_E} \Gamma(1+\eps)}{(m_t^2)^\eps} \; C_F \left( -\frac{3}{\epsilon}
        - \frac{4}{1-2 \epsilon} \right) \,, \\
	\dZ^{(2)}_{t} = {} & \frac{e^{2\eps \gamma_E} \Gamma^2(1+\eps)}{(m_t^2)^{2\eps}} \; \bigg\lbrace  C_F^2 \, \bigg( \frac{9}{2 \epsilon^2} + \frac{51}{4 \epsilon}
    + \frac{433}{8} - 24 \zeta_3 + 96 \zeta_2 \log(2)-78 \zeta_2 \bigg) \nonumber \\
    & + C_F C_A \, \bigg( -\frac{11}{2 \epsilon^2} -\frac{101}{4 \epsilon}
	- \frac{803}{8} +12 \zeta_3 - 48 \zeta_2 \log(2) + 30 \zeta_2 \bigg) \\
    & + C_F T_F n_l \,  \bigg( \frac{2}{\eps^2} + \frac{9}{\eps} + 8 \zeta_2 + \frac{59}{2} \bigg) 
	 + C_F T_F n_h \, \bigg( \frac{4}{\eps^2} + \frac{19}{3\eps} - 32 \zeta_2 + \frac{1139}{18} \bigg)
	\bigg\rbrace \,. \nonumber
\end{align}
Both the massless bottom-quark and gluon wavefunction renormalisation constants receive non-zero contributions only from the heavy-quark loop.
For the bottom quark we have~\cite{Czakon:2007ej}
\begin{align} \label{eq:Zb}
	\dZ^{(1)}_{b} = {} & 0  \,, \\
	\dZ^{(2)}_{b} = {} &  \frac{e^{2\eps \gamma_E} \Gamma^2(1+\eps)}{(m_t^2)^{2\eps}} \; C_F T_F n_h \, \bigg( \frac{1}{\eps} - \frac{5}{6} \bigg) \,,
\end{align}
while for the gluon~\cite{Czakon:2007wk},
\begin{align} \label{eq:Zg}
	\dZ^{(1)}_{g} = {} & - \frac{e^{\eps \gamma_E} \Gamma(1+\eps)}{(m_t^2)^{\eps}} \; \frac{4 T_F n_h}{3\eps}   \,, \\
	\dZ^{(2)}_{g} = {} & \frac{e^{2\eps \gamma_E} \Gamma^2(1+\eps)}{(m_t^2)^{2\eps}} \; \bigg\lbrace 
	C_F T_F n_h \, \frac{4(-1 - 7 \eps + 4 \eps^3)}{(2 - \eps) \eps (1 - 2 \eps) (1 + 2 \eps)}  \nonumber \\
	& \quad - C_A T_F n_h \, \frac{2 (3 + 11 \eps - \eps^2 - 15 \eps^3 + 4 \eps^5) }{(2 - \eps) (1 - \eps) \eps^2 (1 + 2 \eps) (3 + 2 \eps)}
	  + T_F^2 n_h^2 \, \frac{16}{9\eps^2} \,
	\bigg\rbrace \,. \nonumber
\end{align}
The beta-function coefficients are
\begin{align} \label{eq:BetaFunction}
	\beta_0 & = \frac{11}{3} C_A - \frac{4}{3} T_F (n_l + n_h) \,,\\ 
	\beta_1 &= \frac{34}{3} C_A^2 - \frac{20}{3} C_A T_F (n_l + n_h) - 4 C_F T_F (n_l + n_h) \,,
\end{align}
where
\begin{equation} \label{eq:Casimir}
	C_A = N_c \,, \qquad C_F = \frac{N_c^2-1}{2 N_c} \,, \qquad T_F = \frac{1}{2} \,.
\end{equation}

\section{IR singularities}
\label{app:zir}

The subtraction of the IR poles specified in \cref{eq:IRsubtraction} involves
the factor $\zir$, which encodes all IR singularities of the amplitude. For the
$\tbgw$ process, $\zir$ is diagonal in colour space, and its expansion in the
renormalised strong coupling is given by
\begin{equation}
	\zir = 1 + \frac{\as}{4\pi} \, \zir^{(1)} +  \bigg(\frac{\as}{4\pi}\bigg)^2 \, \zir^{(2)}  + \cO(\alpha_s^3) \,,
\end{equation}
where
\begin{subequations}
\label{eq:zirDefs}
\begin{align}
	\zir^{(1)} \; = \; & \frac{\GammaPrime_0}{4\eps^2} + \frac{\GammaBold_0}{2\eps}  \,, \\
	\zir^{(2)} \; = \; &  
			  \frac{\left(\GammaPrime_0\right)^2}{32\eps^4} 
			+ \frac{\GammaPrime_0}{8\eps^3} \bigg( \GammaBold_0 - \frac{3}{2}\hat\beta_0 \bigg)
			+ \frac{\GammaBold_0}{8\eps^2}\bigg(\GammaBold_0 - 2\hat\beta_0 \bigg) + \frac{\GammaPrime_1}{16\eps^2} 
			+ \frac{\GammaBold_1}{4\eps} \nn
		&	 + \frac{2 T_F n_h}{3} \bigg[ \GammaPrime_0 \bigg( \frac{\logM}{2\eps^2} - \frac{\logM^2 + \zeta_2}{4\eps} 
		                                                                       + \frac{\zeta_3}{6} + \frac{\zeta_2 \logM}{4} + \frac{\logM^3}{12} \bigg)  \\ 
		&       \qquad\qquad  + \GammaBold_0 \bigg( \frac{\logM}{\eps} -\frac{\zeta_2}{2} - \frac{\logM^2}{2} \bigg) \bigg] 
		 \,, \nonumber
\end{align}
\end{subequations}
and $\hat\beta_0  = \beta_0|_{n_h = 0}$.
Here, $\GammaBold_i$ and $\GammaPrime_i$ denote the coefficients of the
expansion of the anomalous dimensions in the strong coupling, defined through
\begin{subequations}
\begin{align}
	\GammaBold & = \frac{\as}{4\pi} \, \GammaBold_0 +  \bigg(\frac{\as}{4\pi}\bigg)^2 \, \GammaBold_1 + \cO(\alpha_s^3) \,, \\
	\GammaPrime & = \frac{\as}{4\pi} \, \GammaPrime_0 +  \bigg(\frac{\as}{4\pi}\bigg)^2 \, \GammaPrime_1 + \cO(\alpha_s^3) \,, 
\end{align}
\end{subequations}
where
\begin{subequations}
	\label{eq:GammaDefs}
\begin{align}
	\GammaBold_n & = \frac{\gamma^{\mathrm{cusp}}_n}{2} \bigg( - C_A \logA - C_A \logB + \big(C_A-2C_F\big)\logC  \bigg)  + \gamma^{g}_n + \gamma^{q}_n + \gamma^{t}_n \,, \\
	\GammaPrime_n & = -\left(C_F + C_A\right) \gamma^{\mathrm{cusp}}_n \,.
\end{align}
\end{subequations}
We have used the following shorthand notation for the logarithms appearing above (with $\mu_R=1$):
\begin{align}
\begin{aligned}
	\logM & = \log m_t^2 \,, \\
	\logA & = \log \left( -\frac{1}{2d_{23}} + i0\right) \,, \\
	\logB & = \log \left( \frac{m_t}{2 d_{12}+2 d_{23}+m_t^2-s_W}\right) \,, \\
	\logC & = \log \left( -\frac{m_t}{2 d_{12}} \right) \,.
\end{aligned}
\end{align}
Similarly, the anomalous dimensions $\gamma^{i}$ admit the expansions in $\alpha_s$
\begin{equation}
	\gamma^{i}  = \frac{\as}{4\pi} \, \gamma^i_0 +  \bigg(\frac{\as}{4\pi}\bigg)^2 \, \gamma^i_1 + \cO(\alpha_s^3) \,, \qquad i = \lbrace \mathrm{cusp},g,q,t \rbrace \,,
\end{equation}
where
\begin{subequations}
\label{eq:AnomDim}
\begin{align} 
        \gamma^{\mathrm{cusp}}_0 &= 4 \,, \\
	\gamma^{\mathrm{cusp}}_1 &= \left( \frac{268}{9} - \frac{4\pi^2}{3} \right) C_A - \frac{80}{9} T_F n_l \,, \\
        \gamma^{g}_0 &= - \hat\beta_0 \,, \\
        \gamma^{g}_1 &= C_A^2 \left( - \frac{692}{27} + \frac{11}{18} \pi^2 + 2 \zeta_3  \right)
	                + C_A T_F n_l \left( \frac{256}{27} - \frac{2\pi^2}{9} \right) + 4 C_F T_F n_l \,, \\
        \gamma^{q}_0 &= -3 \, C_F \,, \\
	\gamma^{q}_1 &= C_F^2 \left( -\frac{3}{2} + 2\pi^2 - 24\zeta_3 \right)    
	                + C_F C_A \left( -\frac{961}{54}-\frac{11\pi^2}{6} + 26 \zeta_3 \right)  \nonumber \\
			& \quad + C_F T_F n_l \left( \frac{130}{27} + \frac{2\pi^2}{3} \right)\,, \\
        \gamma^{t}_0 &= -2 \, C_F \,, \\
	\gamma^{t}_1 &= C_F C_A \left( \frac{2\pi^2}{3}-\frac{98}{9}-4 \zeta_3 \right) + \frac{40}{9} C_F T_F n_l  \,.
\end{align}
\end{subequations}

Substituting \cref{eq:GammaDefs,eq:AnomDim} into \cref{eq:zirDefs} we obtain the explicit expressions for $\zir$ 
for each component of the partial amplitudes decomposed in $N_c$, $n_l$, and $n_h$. At one loop they are given by
\begin{subequations}
\begin{align}
	\zir^{(1),N_c}   & = -\frac{3}{2\eps^2} - \frac{1}{\eps} \bigg( \frac{37}{12} + \logA + \logB \bigg) \,, \\
	\zir^{(1),1/N_c} & =  \frac{1}{2\eps^2} + \frac{1}{\eps} \bigg( \frac{5}{4} + \logC \bigg) \,, \\
	\zir^{(1),n_l}   & =  \frac{1}{3\eps} \,, \\
	\zir^{(1),n_h}   & =  0 \,,
\end{align}
\end{subequations}
while at two loops
\begin{subequations}
\begin{align}
	\zir^{(2),N_c^2}    = &  \frac{9}{8\eps^4} 
	                         + \frac{1}{\eps^3} \bigg( \frac{35}{4} + \frac{3}{2}\logA + \frac{3}{2}\logB \bigg)   \nn
			      &  + \frac{1}{\eps^2} \bigg( \frac{731}{96} + \frac{59}{12} \logA + \frac{\logA^2}{2} + \frac{59}{12} \logB +  \logA \logB + \frac{\logB^2}{2} + \frac{3}{4} \zeta_2 \bigg)   \\
			      &  + \frac{1}{\eps} \bigg( -\frac{2905}{288} - \frac{67}{18} \logA - \frac{67}{18} \logB + \frac{19}{24} \zeta_2 +  \logA \zeta_2 + \logB \zeta_2 + \frac{7}{4} \zeta_3 \bigg) \,,  \nn
	\zir^{(2),1}        = &  - \frac{3}{4\eps^4} 
	                         + \frac{1}{\eps^3} \bigg( -\frac{115}{24} - \frac{1}{2}\logA - \frac{1}{2}\logB - \frac{3}{2}\logC \bigg)   \nn
			      &  + \frac{1}{\eps^2} \bigg( -\frac{751}{144} - \frac{5}{4} \logA - \frac{5}{4} \logB - \frac{59}{12} \logC - \logA \logC - \logB \logC - \frac{1}{4} \zeta_2 \bigg)   \\
			      &  + \frac{1}{\eps}   \bigg( \frac{815}{216} + \frac{67}{18} \logC - \frac{5}{8} \zeta_2 - \logC \zeta_2 + \frac{1}{4} \zeta_3 \bigg) \,, \nn
	\zir^{(2),1/N_c^2}  = &  \frac{1}{8\eps^4} 
	                         + \frac{1}{\eps^3} \bigg( \frac{5}{8} + \frac{1}{2} \logC \bigg)   
			         + \frac{1}{\eps^2} \bigg( \frac{25}{32} + \frac{5}{4} \logC + \frac{1}{2} \logC^2 \bigg)  
			         + \frac{1}{\eps}   \bigg( -\frac{3}{32} + \frac{3}{4} \zeta_2 - \frac{3}{2} \zeta_3 \bigg) \,, \\
	\zir^{(2),N_c n_l}  = &  - \frac{5}{4\eps^3} 
			         + \frac{1}{\eps^2} \bigg( -\frac{9}{4} - \frac{2}{3} \logA - \frac{2}{3} \logB \bigg)   
			         + \frac{1}{\eps}   \bigg( \frac{145}{72} + \frac{5}{9} \logA + \frac{5}{9} \logB + \frac{1}{12} \zeta_2 \bigg) \,, \\
	\zir^{(2),N_c n_h}  = &  - \frac{\logM}{\eps^2} 
			         + \frac{1}{\eps}   \bigg( -\frac{37}{18} \logM - \frac{2}{3} \logA \logM - \frac{2}{3} \logB \logM + \frac{1}{2} \logM^2 + \frac{1}{2} \zeta_2 \bigg)  \nn
			      &  + \frac{37}{36} \logM^2 + \frac{1}{3} \logA \logM^2 + \frac{1}{3} \logB \logM^2 - \frac{1}{6} \logM^3 + \frac{37}{36} \zeta_2 + \frac{1}{3} 
				   \logA \zeta_2  + \frac{1}{3} \logB \zeta_2 \\ 
			      &  - \frac{1}{2} \logM \zeta_2 - \frac{1}{3} \zeta_3 \,, \nn
	\zir^{(2),n_l/N_c}  = &    \frac{5}{12\eps^3} 
	                         + \frac{1}{\eps^2} \bigg( \frac{25}{36} + \frac{2}{3} \logC \bigg)   
   			         + \frac{1}{\eps} \bigg( -\frac{179}{216} - \frac{5}{9} \logC - \frac{1}{4} \zeta_2 \bigg) \,,  \\
	\zir^{(2),n_h/N_c}  = &    \frac{\logM}{3\eps^2} 
	                         + \frac{1}{\eps} \bigg( \frac{5}{6} \logM + \frac{2}{3} \logC \logM - \frac{1}{6} \logM^2 - \frac{1}{6} \zeta_2 \bigg)   \nn
			      &  -\frac{5}{12} \logM^2 - \frac{1}{3} \logC \logM^2 + \frac{1}{18} \logM^3 - \frac{5}{12} \zeta_2 - \frac{1}{3} \logC \zeta_2 + \frac{1}{6} \logM \zeta_2 + \frac{1}{9} \zeta_3 \,,  \\
	\zir^{(2),n_l^2}    = &    \frac{1}{6\eps^2}  \,, \\
	\zir^{(2),n_l n_h}  = &  \frac{2}{9\eps}\logM -\frac{1}{9} \logM^2 - \frac{1}{9} \zeta_2 \,, \\
	\zir^{(2),n_h^2}  = &  0 \,.
\end{align}
\end{subequations}
We note that neither the bare amplitudes nor the finite remainders contain
$n_l$ terms at one loop, or $n_l n_h$ and $n_l^2$ terms at two loops (see
\cref{eq:ampNcNfdecomposition,eq:finNcNfdecomposition}). Indeed, the
contributions $\zir^{(1),n_l}$, $\zir^{(2),n_l^2}$ and $\zir^{(2),n_l n_h}$ are
exactly cancelled by the corresponding UV counterterms, such that the
associated partial finite remainders vanish.

\section{Scale dependence of the finite remainders}
\label{app:mudep}

In this appendix, we provide the explicit form of the terms in the one- and
two-loop finite remainders that depend on the renormalisation scale $\mu_R$,
which are needed for evaluations at $\mu_R \neq 1$ and to restore the value
of the top-quark mass. In the following, each finite remainder is split into
a $\mu_R$-independent part, $F^{(L),i}(\mu_R=1)$, and a $\mu_R$-dependent part,
$\delta F^{(L),i}(\mu_R)$,
\begin{equation}
  F^{(L),i}(\mu_R) = F^{(L),i}(\mu_R=1) + \delta F^{(L),i}(\mu_R) \,,
\end{equation}
where the $\mu_R$ dependence is of the form $\log^{n}(\mu_R^2)$, with $n$ a
positive integer. The $\mu_R$-dependent terms are given for each partial
amplitude of the $(N_c,n_l,n_h)$ decomposition. At one loop, they read
\begin{subequations}
\label{eq:deltaF1L}
\begin{align}
	\delta F^{(1),N_c}(\mu_R)  = & F^{(0)} \bigg\lbrace  
				      -\frac{3}{4} \lmurp2
	                              + \lmur \bigg( -\frac{5}{4} - \logA - \logB \bigg)  
	\bigg\rbrace  \,, \\
	\delta F^{(1),1/N_c}(\mu_R)  = & F^{(0)} \bigg\lbrace  
				         \frac{1}{4} \lmurp2
	                                 + \lmur \bigg( \frac{5}{4} + \logC \bigg)  
	\bigg\rbrace  \,, \\
	\delta F^{(1),n_h}(\mu_R)  = & -\frac{1}{3} F^{(0)} \lmur   \,, 
\end{align}
\end{subequations}
while at two loops
\begingroup
\allowdisplaybreaks
\begin{subequations}
\label{eq:deltaF2L}
\begin{align}
	\delta F^{(2),N_c^2}(\mu_R) \; = \; & F^{(1),N_c}(\mu_R=1) \bigg\lbrace  
			  	      - \frac{3}{4} \lmurp2
	                              + \lmur \bigg( \frac{29}{12} - \logA - \logB \bigg) \bigg\rbrace \nn
	                              & + F^{(0)} \bigg\lbrace  
			  	      \frac{9}{32} \lmurp4
	                              + \lmurp3 \bigg( \frac{1}{48} + \frac{3}{4} \logA + \frac{3}{4} \logB \bigg)   \nn
				     & \qquad\qquad + \lmurp2 \bigg( -\frac{227}{32} - \frac{7}{12} \logA + \frac{1}{2} \logA^2 - 
                                                      \frac{7}{12} \logB  \\
						      & \qqqqquad + \logA \logB + \frac{1}{2} \logB^2 + \frac{3}{2} 
                                                      \zeta_2 \bigg)  \nn
	                             & \qquad\qquad + \lmur   \bigg( -\frac{2089}{144} - \frac{67}{9} \logA - \frac{67}{9} \logB + 
                                                       \frac{19}{12} \zeta_2 \nn
						       & \qqqqquad + 2 \logA \zeta_2 + 2 \logB \zeta_2 + \frac{7}{2} \zeta_3 \bigg)  
		\bigg\rbrace  \,,  \nn
	\delta F^{(2),1}(\mu_R) \; = \; & F^{(1),N_c}(\mu_R=1) \bigg\lbrace  
			      	          \frac{1}{4} \lmurp2
	                                 + \lmur \bigg( \frac{5}{4} + \logC \bigg)  \bigg\rbrace \nn
	                                & + F^{(1),1/N_c}(\mu_R=1) \bigg\lbrace  
			  	         - \frac{3}{4} \lmurp2
	                                 + \lmur \bigg( \frac{29}{12} - \logA - \logB \bigg)  \bigg\rbrace \nn
	                                & + F^{(0)} \bigg\lbrace  
			  	          - \frac{3}{16} \lmurp4
	                                  + \lmurp3 \bigg( -\frac{17}{18} - \frac{1}{4} \logA - \frac{1}{4} \logB - \frac{3}{4} \logC \bigg)   \nn
					& \qquad\qquad  + \lmurp2 \bigg( \frac{373}{144} - \frac{5}{4} \logA - \frac{5}{4} \logB + 
                                                                         \frac{7}{12} \logC \\
									 & \qqqqquad- \logA \logC - \logB \logC - \frac{1}{2} \zeta_2 \bigg)  \nn
					& \qquad\qquad  + \lmur   \bigg( \frac{815}{108} + \frac{67}{9} \logC - \frac{5}{4} \zeta_2 - 2 \logC 
                                                                          \zeta_2 + \frac{1}{2} \zeta_3 \bigg)  
		\bigg\rbrace  \,, \nn
	\delta F^{(2),1/N_c^2}(\mu_R) \; = \; & F^{(1),1/N_c}(\mu_R=1) \bigg\lbrace  
			  	      \frac{1}{4} \lmurp2
	                              + \lmur \bigg( \frac{5}{4} + \logC \bigg)  \bigg\rbrace \nn
	                              & + F^{(0)} \bigg\lbrace  
			  	      \frac{1}{32} \lmurp4
	                              + \lmurp3 \bigg( \frac{5}{16} + \frac{1}{4} \logC \bigg)   \\
				      & \qquad\qquad + \lmurp2 \bigg( \frac{25}{32} + \frac{5}{4} \logC + \frac{1}{2} \logC^2 \bigg)  \nn
				      & \qquad\qquad + \lmur   \bigg( -\frac{3}{16} + \frac{3}{2} \zeta_2 - 3 \zeta_3 \bigg)  
		\bigg\rbrace  \,, \nn
	\delta F^{(2),N_c n_l}(\mu_R) \; = \; & - \frac{2}{3} F^{(1),N_c}(\mu_R=1) \lmur \nn
					 &  + F^{(0)} \bigg\lbrace  
			  	             \frac{1}{6} \lmurp3
	                                   + \lmurp2 \bigg( \frac{5}{4} + \frac{1}{3} \logA + \frac{1}{3} \logB \bigg)   \\
					 & \qquad\qquad  + \lmur   \bigg( \frac{67}{36} + \frac{10}{9} \logA + \frac{10}{9} \logB + \frac{1}{6} \zeta_2 \bigg)  
		\bigg\rbrace  \,, \nn
	\delta F^{(2),N_c n_h}(\mu_R) \; = \; & - F^{(1),N_c}(\mu_R=1) \lmur \nn
					 &  + F^{(0)} \bigg\lbrace  
			  	             \frac{3}{4} \lmurp3
	                                   + \lmurp2 \bigg( \frac{5}{4} + \logA + \logB - \frac{3}{4} \logM \bigg)   \\
					 & \qquad\qquad  + \lmur   \bigg( -\frac{13}{6} - \frac{5}{4} \logM - \logA \logM - \logB \logM \bigg)  
		\bigg\rbrace  \,, \nn
	\delta F^{(2),n_l/N_c}(\mu_R) \; = \; & - \frac{2}{3} F^{(1),1/N_c}(\mu_R=1) \lmur \nn
				 	 &  + F^{(0)} \bigg\lbrace  
			  	           - \frac{1}{18} \lmurp3
	                                   + \lmurp2 \bigg( -\frac{25}{36} - \frac{1}{3} \logC \bigg)   \\
					 & \qquad\qquad  + \lmur   \bigg( -\frac{125}{108} - \frac{10}{9} \logC - \frac{1}{2} \zeta_2 \bigg)  
		\bigg\rbrace  \,, \nn
	\delta F^{(2),n_h/N_c}(\mu_R) \; = \; & - F^{(1),1/N_c}(\mu_R=1) \lmur \nn
					 &  + F^{(0)} \bigg\lbrace  
			  	           - \frac{1}{4} \lmurp3
	                                   + \lmurp2 \bigg( -\frac{5}{4} - \logC + \frac{1}{4} \logM \bigg)   \\
					 & \qquad\qquad  + \lmur   \bigg( \frac{1}{2} + \frac{5}{4} \logM + \logC \logM \bigg)  
		\bigg\rbrace  \,, \nn
	\delta F^{(2),n_h^2}(\mu_R)  \; = \; & F^{(0)} \bigg\lbrace \frac{1}{6}\lmurp2 - \frac{1}{3} \logM \lmur \bigg\rbrace \,.
\end{align}
\end{subequations}
\endgroup

\section{Four-point momentum-twistor parametrisation}
\label{app:4ptMomentumTwistors}

For the computation of the four-point helicity sub-amplitudes in the finite-field framework, we parametrise the external kinematics in terms of momentum-twistor variables, following the construction for processes with an external massive fermion of Refs.~\cite{Badger:2021owl,Badger:2024gjs}.
To describe the four-point process with two different external masses, we
write each of the two massive momenta, $p_1$ and $p_W$, as the sum of two
massless momenta. We therefore start from the momentum-twistor parametrisation
for massless six-particle kinematics~\cite{Badger:2016uuq,Hartanto:2019uvl}
\begin{align}
        Z & = \begin{pmatrix}
        \lambda_1 & \lambda_2 & \lambda_3 & \lambda_4 & \lambda_5 & \lambda_6 \\
        \mu_1 & \mu_2 & \mu_3 & \mu_4 & \mu_5 & \mu_6 \\
        \end{pmatrix}  \\
        & = \begin{pmatrix}
        1 & 0 & \frac{1}{z_1} & \frac{1}{z_1} + \frac{1}{z_1 z_2} & \frac{1}{z_1} + \frac{1}{z_1 z_2} + \frac{1}{z_1 z_2 z_3}
        & \frac{1}{z_1} + \frac{1}{z_1 z_2} + \frac{1}{z_1 z_2 z_3} + \frac{1}{z_1 z_2 z_3 z_4} \\
        0 & 1 & 1 & 1 & 1 & 1 \\
        0 & 0 & 0 & \frac{z_5}{z_2} & z_6 & 1 \\
        0 & 0 & 1 & 1 & z_7 & 1 - \frac{z_8}{z_5}
        \end{pmatrix} \,,
\end{align}
where $z_i$ denotes the massless six-particle momentum-twistor variables.
The $\lambda_i$ and $\tilde{\lambda}_i$ spinors are explicitly given by
\begin{subequations}
\begin{alignat}{2}
        \lambda_{1\alpha} & = \begin{pmatrix}
        1 \\ 0
        \end{pmatrix} \,,
        \qquad\qquad
        && \tilde\lambda_{1}^{\dot\alpha}  = \begin{pmatrix}
                -1 +\frac{z_8}{z_5} \\ 1
        \end{pmatrix} \,, \\
        \lambda_{2\alpha} & = \begin{pmatrix}
        0 \\ 1
        \end{pmatrix} \,,
        \qquad\qquad
        && \tilde\lambda_{2}^{\dot\alpha}  = \begin{pmatrix}
                -z_1 \\ 0
        \end{pmatrix} \,, \\
        \lambda_{3\alpha} & = \begin{pmatrix}
                \frac{1}{z_1} \\ 1
        \end{pmatrix} \,,
        \qquad\qquad
        && \tilde\lambda_{3}^{\dot\alpha} = \begin{pmatrix}
                z_1 \\ z_1 z_5
        \end{pmatrix} \,, \\
        \lambda_{4\alpha} & = \begin{pmatrix}
                \frac{1+z_2}{z_1 z_2} \\ 1
        \end{pmatrix} \,,
        \qquad\qquad
        && \tilde\lambda_{4}^{\dot\alpha} = \begin{pmatrix}
                -z_1 z_2 z_3 (-1 + z_7) \\ -z_1 (z_5 + z_3 z_5 - z_2 z_3 z_6)
        \end{pmatrix} \,, \\
        \lambda_{5\alpha} & = \begin{pmatrix}
                \frac{1+z_3+z_2 z_3}{z_1 z_2 z_3} \\ 1
        \end{pmatrix} \,,
        \qquad\qquad
        && \tilde\lambda_{5}^{\dot\alpha} = \begin{pmatrix}
                \frac{z_1 z_2 z_3 \left( (1+z_4) z_5 (-1+z_7) + z_4 z_8 \right)}{z_5} \\
                -z_1 z_3 \left( -z_5 + z_2 ( z_4 ( -1 + z_6 ) + z_6 ) \right)
        \end{pmatrix} \,, \\
        \lambda_{6\alpha} & = \begin{pmatrix}
                \frac{1 + z_4  + (1+z_2) z_3 z_4}{z_1 z_2 z_3 z_4} \\ 1
        \end{pmatrix} \,,
        \qquad\qquad
        && \tilde\lambda_{6}^{\dot\alpha} = \begin{pmatrix}
                -\frac{ z_1 z_2 z_3 z_4 \left( z_5 (-1 + z_7) + z_8 \right)}{z_5} \\ z_1 z_2 z_3 z_4 (-1+z_6)
        \end{pmatrix} \,.
\end{alignat}
\end{subequations}
The four-particle two-mass external momenta $p_i$ are then constructed from the six-particle massless momenta $q_i$ as follows
\begin{equation}
p_1 = q_1 + q_6 \,, \qquad
p_2 = q_2\,, \qquad
p_3 = q_3\,, \qquad
p_W = q_4 + q_5 \,.
\end{equation}
To reduce the degrees of freedom from eight to four we impose the following constraints
\begin{equation}
        \spA{q_3}{q_6} = 0\,, \quad \spB{q_3}{q_6} = 0 \,, \quad
        \spA{q_2}{q_5} = 0 \quad \mathrm{and} \quad \spB{q_2}{q_5} = 0\,,
\end{equation}
where in terms of $z_i$ the constraints above are
\begin{align}
\begin{aligned}
  -\frac{1+z_4+z_3 z_4}{z_1 z_2 z_3 z_4} &= 0 \,, \\
  -z_1^2 z_2 z_3 z_4 \left(-1 - z_5 + z_6 + z_5 z_7 + z_8\right) &= 0 \,, \\
  -\frac{1+z_3+z_2 z_3}{z_1 z_2 z_3} &= 0 \,, \\
  z_1^2 z_3 \left(z_2 z_4 + z_5 - z_2 z_6 - z_2 z_4 z_6\right) &= 0 \,.
\end{aligned}
\end{align}
Solving for $z_2$, $z_3$, $z_5$ and $z_7$ we obtain
\begin{align}
\begin{aligned}
  z_2 &= -\frac{1}{1+z_4} \,, &
  z_3 &= -\frac{1+z_4}{z_4} \,,  \\
  z_5 &= \frac{z_4 - z_6 - z_4 z_6}{1+z_4} \,, &
  z_7 &= \frac{1+2z_4-2z_6-2z_4 z_6-z_8-z_4 z_8}{z_4-z_6-z_4 z_6} \,.
\end{aligned}
\end{align}
The spinors written in terms of independent four-particle momentum-twistor variables are
\begin{subequations}
\begin{alignat}{2}
        \lambda_{1\alpha} & = \begin{pmatrix}
        1 \\ 0
        \end{pmatrix} \,,
        \qquad\qquad
        && \tilde\lambda_{1}^{\dot\alpha}  = \begin{pmatrix}
                -1 - \frac{(1+z_4) z_8}{z_4 (-1+z_6) + z_6} \\ 1
        \end{pmatrix} \,, \\
        \lambda_{2\alpha} & = \begin{pmatrix}
        0 \\ 1
        \end{pmatrix} \,,
        \qquad\qquad
        && \tilde\lambda_{2}^{\dot\alpha}  = \begin{pmatrix}
                -z_1 \\ 0
        \end{pmatrix} \,, \\
        \lambda_{3\alpha} & = \begin{pmatrix}
                \frac{1}{z_1} \\ 1
        \end{pmatrix} \,,
        \qquad\qquad
        && \tilde\lambda_{3}^{\dot\alpha} = \begin{pmatrix}
                z_1 \\ -\frac{z_1 \left( z_4 (-1+z_6) + z_6 \right)}{1+z_4}
        \end{pmatrix} \,, \\
        \lambda_{4\alpha} & = \begin{pmatrix}
                -\frac{z_4}{z_1} \\ 1
        \end{pmatrix} \,,
        \qquad\qquad
        && \tilde\lambda_{4}^{\dot\alpha} = \begin{pmatrix}
                -\frac{z_1 (1+z_4) (-1+z_6+z_8)}{z_4 \left( z_4 (-1+z_6) + z_6 \right)} \\ \frac{z_1}{1+z_4}
        \end{pmatrix} \,, \\
        \lambda_{5\alpha} & = \begin{pmatrix}
                0 \\ 1
        \end{pmatrix} \,,
        \qquad\qquad
        && \tilde\lambda_{5}^{\dot\alpha} = \begin{pmatrix}
                \frac{z_1 (1+z_4) \left( -1 + z_4 (-1+z_6) + z_6 + z_8 \right)}{z_4 \left( z_4 (-1+z_6) + z_6 \right)} \\
                0
        \end{pmatrix} \,, \\
        \lambda_{6\alpha} & = \begin{pmatrix}
                \frac{1}{z_1} \\ 1
        \end{pmatrix} \,,
        \qquad\qquad
        && \tilde\lambda_{6}^{\dot\alpha} = \begin{pmatrix}
                -\frac{z_1 (1+z_4) (-1+z_6)}{z_4 (-1+z_6) + z_6} \\ z_1 (-1+z_6)
        \end{pmatrix} \,.
\end{alignat}
\end{subequations}
The bottom-quark and gluon momenta, $p_2=q_2$ and $p_3=q_3$, are described
directly by the spinors $\lambda_{2,3}$ and $\tilde\lambda_{2,3}$ above. The
momenta of the massive top quark and $W$ boson are not light-like and cannot
be written in terms of a single pair of spinors, so we give them as bi-spinors
$p_{\alpha\dot\alpha} = p_\mu \sigma^\mu_{\alpha\dot\alpha}$,
\begin{equation}
  p_{1,\alpha\dot\alpha} = \begin{pmatrix}
    -1 - \frac{(1+z_4)(-1+z_6+z_8)}{z_4(-1+z_6)+z_6} & z_6 \\[1ex]
    -\frac{z_1 (1+z_4)(-1+z_6)}{z_4(-1+z_6)+z_6} & z_1 (-1+z_6)
  \end{pmatrix} \,, \qquad
  p_{W,\alpha\dot\alpha} = \begin{pmatrix}
    \frac{(1+z_4)(-1+z_6+z_8)}{z_4(-1+z_6)+z_6} & -\frac{z_4}{1+z_4} \\[1ex]
    \frac{z_1 (1+z_4)(-1+z_6)}{z_4(-1+z_6)+z_6} & \frac{z_1}{1+z_4}
  \end{pmatrix} \,.
\end{equation}
We now relabel the kinematic variables using the four-point momentum-twistor
variables $\mtset$, defined in terms of the scalar invariants in
\cref{eq:momtwistor,eq:momtwistordefs}. Explicitly writing $\mtset$ in terms
of the independent four-particle momentum-twistor variables
\begin{align}
  s_{23} &= -\frac{z_1 \left(z_4(-1+z_6)+z_6\right)}{1+z_4} \,, \\
  t_{12} &= -\frac{(1+z_4)\, z_6}{z_4(-1+z_6)+z_6} \,, \\
  t_1    &= \frac{(1+z_4)(-1+z_6)\left(-1+z_6+z_8+z_4(-2+z_6+z_8)\right)}{\left(z_4(-1+z_6)+z_6\right)^2} \,, \\
  t_W &= -\frac{(1+z_4)\left(-1+z_6+z_8+z_4(-1+z_6)\right)}{\left(z_4(-1+z_6)+z_6\right)^2} \,,
\end{align}
we can express $z_i$ in terms of $\mtset$ elements as follows
\begin{align}
  z_1 &= \frac{s_{23}\left(t_1 + t_{12}(1+t_1+t_{12}-t_W)\right)}{1+t_1+t_{12}-t_W} \,, \\
  z_4 &= -\frac{(1+t_{12})(1+t_1+t_{12}-t_W)}{1+t_{12}-t_W} \,, \\
  z_6 &= \frac{t_{12}(1+t_1+t_{12}-t_W)}{t_1 + t_{12}(1+t_1+t_{12}-t_W)} \,, \\
  z_8 &= \frac{-t_1^2 - t_1 t_{12} + t_W + 2 t_1 t_W + t_{12} t_W - t_W^2}{t_1 + t_{12}(1+t_1+t_{12}-t_W)} \,.
\end{align}
With the above variable change, the $\lambda$ and $\tilde{\lambda}$ spinors for the bottom quark and gluon are 
\begin{subequations}
\begin{alignat}{2}
  \lambda_{2\alpha} & = \begin{pmatrix} 0 \\ 1 \end{pmatrix} \,,
  \qquad\qquad
  && \tilde\lambda_{2}^{\dot\alpha} = \begin{pmatrix}
     -\frac{s_{23}\left(t_1 + t_{12}(1+t_1+t_{12}-t_W)\right)}{1+t_1+t_{12}-t_W} \\ 0
  \end{pmatrix} \,, \label{eq:lamspinorbottom} \\
  \lambda_{3\alpha} & = \begin{pmatrix}
     \frac{1+t_1+t_{12}-t_W}{s_{23}\left(t_1 + t_{12}(1+t_1+t_{12}-t_W)\right)} \\ 1
  \end{pmatrix} \,,\label{eq:lamspinorgluon} 
  \qquad\qquad
  && \tilde\lambda_{3}^{\dot\alpha} = \begin{pmatrix}
     \frac{s_{23}\left(t_1 + t_{12}(1+t_1+t_{12}-t_W)\right)}{1+t_1+t_{12}-t_W} \\ s_{23}
  \end{pmatrix} \,,
\end{alignat}
\end{subequations}
while the bi-spinor momenta for the top quark and $W$ boson are
\begin{align}
  p_{1,\alpha\dot\alpha} &= \begin{pmatrix}
    -1-t_1+t_W & \frac{t_{12}(1+t_1+t_{12}-t_W)}{t_1 + t_{12}(1+t_1+t_{12}-t_W)} \\[1ex]
    -\frac{s_{23}\, t_1 \left(t_1 + t_{12}(1+t_1+t_{12}-t_W)\right)}{(1+t_1+t_{12}-t_W)^2} &
    -\frac{s_{23}\, t_1}{1+t_1+t_{12}-t_W}
  \end{pmatrix} \,,  \label{eq:topmomentumbispinor}  \\[1ex]
  p_{W,\alpha\dot\alpha} &= \begin{pmatrix}
    t_1-t_W & -\frac{(1+t_{12})(1+t_1+t_{12}-t_W)}{t_1 + t_{12}(1+t_1+t_{12}-t_W)} \\[1ex]
    \frac{s_{23}\, t_1 \left(t_1 + t_{12}(1+t_1+t_{12}-t_W)\right)}{(1+t_1+t_{12}-t_W)^2} &
    -\frac{s_{23}(1+t_{12}-t_W)}{1+t_1+t_{12}-t_W}
  \end{pmatrix} \,. \label{eq:Wmomentumbispinor} 
\end{align}
To extract the contracted four-point helicity sub-amplitudes, as described in
\cref{sec:partialamps} (see \cref{eq:campsubamps,eq:extractcampsubamps}), we
need to set the reference vector to $\eta=p_2$ and to $\eta=p_3$. We
therefore derive the four-point momentum-twistor parametrisation separately
for each case.

\medskip
\noindent\fbox{$\eta=p_2$} \\ [2ex]
\smallskip
\noindent  The massless projection of the top-quark momentum following \cref{eq:massivemomdecomposition} is
\begin{equation}
  p_1^\flat = p_1 - \frac{m_t^2}{2\, p_1 \cdot p_2}\, p_2 \,.
\end{equation}
Inserting the bi-spinor of $p_1$ in \cref{eq:topmomentumbispinor}, the bi-spinor
$p_{2,\alpha\dot\alpha}=\lambda_{2\alpha}\tilde\lambda_{2\dot\alpha}$ from
\cref{eq:lamspinorbottom}, $m_t^2 = s_{23}\,t_1$ and $2\,p_1\cdot p_2 =
s_{23}\,t_{12}$ (see \cref{eq:momtwistordefs}), we obtain
\begin{equation}
  p^\flat_{1,\alpha\dot\alpha} = \begin{pmatrix}
    -1-t_1+t_W & \frac{t_{12}(1+t_1+t_{12}-t_W)}{t_1 + t_{12}(1+t_1+t_{12}-t_W)} \\[1ex]
    \frac{s_{23}\, t_1 (1+t_1-t_W) \left(t_1 + t_{12}(1+t_1+t_{12}-t_W)\right)}{t_{12}\,(1+t_1+t_{12}-t_W)^2} &
    -\frac{s_{23}\, t_1}{1+t_1+t_{12}-t_W}
  \end{pmatrix} \,.
\label{eq:p1flatmatrix}
\end{equation}
To construct the spinors associated with $p_1^\flat$ we
expand $p^\flat_{1,\alpha\dot\alpha}$ in the basis formed by the spinors of
the massless momenta $p_3$ and $p_2$,
\begin{equation}
  p^\flat_{1,\alpha\dot\alpha}
  = a_1\, \lambda_{3\alpha}\tilde\lambda_{3\dot\alpha}
  + a_2\, \lambda_{2\alpha}\tilde\lambda_{2\dot\alpha}
  + a_3\, \lambda_{3\alpha}\tilde\lambda_{2\dot\alpha}
  + a_4\, \lambda_{2\alpha}\tilde\lambda_{3\dot\alpha} \,.
  \label{eq:p1flatexpansion}
\end{equation}
Since $p_1^\flat$ is massless, we have $\det p_1^\flat \propto a_1 a_2 - a_3 a_4 = 0$, so the
coefficients satisfy $a_1 a_2 = a_3 a_4$. 
Using this relation, \cref{eq:p1flatexpansion} can be rearranged as
\begin{equation}
  p^\flat_{1,\alpha\dot\alpha}
  = \Big(\lambda_{3\alpha} + \frac{a_4}{a_1}\lambda_{2\alpha}\Big)
    \big(a_1\tilde\lambda_{3\dot\alpha} + a_3\tilde\lambda_{2\dot\alpha}\big) \,,
\end{equation}
which factorises as
$p^\flat_{1,\alpha\dot\alpha} = \lambda_{\fl{1}\alpha}\tilde\lambda_{\fl{1}\dot\alpha}$,
with
\begin{equation}
  \lambda_{\fl{1}\alpha} = \lambda_{3\alpha} + \frac{a_4}{a_1}\, \lambda_{2\alpha} \,, \qquad
  \tilde\lambda_{\fl{1}}^{\dot\alpha} = a_1\, \tilde\lambda_{3}^{\dot\alpha} + a_3\, \tilde\lambda_{2}^{\dot\alpha} \,,
\end{equation}
where the little-group freedom 
has been fixed by requiring a unit coefficient for $\lambda_3$. 
From \cref{eq:p1flatmatrix,eq:p1flatexpansion} we find
\begin{equation}
  a_1 = t_{12} \,, \qquad
  a_3 = 1+t_1+t_{12}-t_W \,, \qquad
  \frac{a_4}{a_1} = -\frac{t_1 + t_{12}(1+t_1+t_{12}-t_W)}{t_{12}\,(1+t_1+t_{12}-t_W)} \,,
\end{equation}
such that the spinors associated with $p_1^\flat$ are
\begin{subequations}
\begin{align}
	\lambda_{\fl{1}\alpha} & = \begin{pmatrix}
    \frac{1+t_1+t_{12}-t_W}{s_{23}\left(t_1 + t_{12}(1+t_1+t_{12}-t_W)\right)} \\[1ex]
    -\frac{t_1}{t_{12}\,(1+t_1+t_{12}-t_W)}
  \end{pmatrix} \,, \\
  \tilde\lambda_{\fl{1}}^{\dot\alpha} & = \begin{pmatrix}
    -\frac{s_{23}\,(1+t_1-t_W)\left(t_1 + t_{12}(1+t_1+t_{12}-t_W)\right)}{1+t_1+t_{12}-t_W} \\[1ex]
    s_{23}\, t_{12}
  \end{pmatrix} \,.
	\label{eq:p1flatspinorp2}
\end{align} 
\end{subequations}
The spinors $\lambda_{\fl{1}\alpha}$ and $\tilde\lambda_{\fl{1}}^{\dot\alpha}$ above, together with
the bottom-quark and gluon spinors, \cref{eq:lamspinorbottom,eq:lamspinorgluon}, and 
the top-quark and $W$-boson momenta, \cref{eq:topmomentumbispinor,eq:Wmomentumbispinor}, fully describe the four-particle kinematics
at $\eta = p_2$.

\medskip
\noindent\fbox{$\eta=p_3$} \\ [2ex]
\smallskip
\noindent  We follow the same construction as for $\eta=p_2$. Starting with
\begin{equation}
	p_1^\flat = p_1 - \frac{m_t^2}{2 p_1 \cdot p_3} p_3 \,,
\end{equation}
we have that
\begin{equation}
  p^\flat_{1,\alpha\dot\alpha} = \begin{pmatrix}
    -\frac{1 + t_1 + t_{12} - 2t_W + t_1^2 + t_1 t_{12} - 2 t_1 t_W - t_{12} t_W + t_W^2}{1+t_1+t_{12}-t_W} & 1 \\[1ex]
    0 & 0
  \end{pmatrix} \,.
\end{equation}
The spinors associated with the $p_1^\flat$ momentum are
\begin{subequations}
\begin{align}
	\lambda_{\fl{1}\alpha} & = \begin{pmatrix}
    \frac{1+t_1+t_{12}-t_W}{s_{23}\left(t_1 + t_{12}(1+t_1+t_{12}-t_W)\right)} \\[1ex]
    0
  \end{pmatrix} \,, \\
	\tilde\lambda_{\fl{1}}^{\dot\alpha} &= \begin{pmatrix}
    -\frac{s_{23}\left(t_1 + t_{12}(1+t_1+t_{12}-t_W)\right)
      \left(1 + t_1 + t_{12} - 2t_W + t_1^2 + t_1 t_{12} - 2 t_1 t_W - t_{12} t_W + t_W^2\right)}
      {(1+t_1+t_{12}-t_W)^2} \\[1ex]
    \frac{s_{23}\left(t_1 + t_{12}(1+t_1+t_{12}-t_W)\right)}{1+t_1+t_{12}-t_W}
  \end{pmatrix} \,.
\end{align}
\end{subequations}
As for $\eta = p_2$, the four-particle kinematics at $\eta = p_3$ is then
completely specified by the spinors $\lambda_{\fl{1}\alpha}$ and
$\tilde\lambda_{\fl{1}}^{\dot\alpha}$ derived above, the bottom-quark and
gluon spinors in \cref{eq:lamspinorbottom,eq:lamspinorgluon}, and the
top-quark and $W$-boson momenta in \cref{eq:topmomentumbispinor,eq:Wmomentumbispinor}.

\section{Numerical benchmark for $tW$ production}
\label{app:benchmark_tw}

In this appendix, we provide numerical benchmarks for $tW$ production, both
for an on-shell $W$ boson and for an off-shell $W$ boson decaying leptonically.
For these benchmarks, the master integrals are evaluated directly with
\textsc{AMFlow}, while the rest of the calculation follows the $\tbgvl$
evaluation. The hard functions presented in this appendix 
are also averaged over the spins and colours of the initial-state partons.

We first consider the case of an on-shell $W$ boson,
\begin{equation}
  g(-p_3) + b(-p_2) \to t(p_1) + W^-(p_W) \,,
\end{equation}
at the $2\to 2$ phase-space point
\begin{align}
\label{eq:ps_point_tw}
\begin{aligned}
  p_1 & = \left(511.217920000,\ 293.403064313,\ 158.531456428,\ 348.175503021 \right)\,, \\
  p_2 & = \left(-500,\ 0,\ 0,\ 500 \right) \,, \\
  p_3 & = \left(-500,\ 0,\ 0,\ -500 \right)\,, \\
  p_W & = \left(488.782080000,\ -293.403064313,\ -158.531456428,\ -348.175503021\right)\,.
\end{aligned}
\end{align}
For this benchmark evaluation we use parameters different
from those of the $\tbgvl$ evaluation:
\begin{align}
	\alpha_s & = 0.118 \,, \qquad \alpha^{-1} = 137 \,, \qquad M_W = 80.4~\GeV\,, \qquad M_Z = 91.1876~\GeV\,, \nonumber \\
	\Gamma_W & = \Gamma_Z = 0 \,, \qquad n_l = 5 \,, \quad \mathrm{and} \quad n_h = 1 \,. \nonumber
\end{align}
At $\mu_R = 1~\GeV$ the hard functions are
\begin{equation*}
  \cH^{(0)} = 0.8405354874 \,, \quad
  \cH^{(1)} = -5.422611451 \,, \quad
  \cH^{(2)} = 18.39786977 \,,
\end{equation*}
and at $\mu_R = 19~\GeV$
\begin{equation*}
  \cH^{(0)} = 0.8405354874 \,, \quad
  \cH^{(1)} = -1.446221930 \,, \quad
  \cH^{(2)} = 1.316606597 \,.
\end{equation*}
For the on-shell $W$ boson, instead of contracting with the decay current, we
square the $W$-production current of \cref{eq:A4mu_decomposition} directly,
using the polarisation sum for a massive vector boson,
$\sum_\lambda \varepsilon^\mu_\lambda \varepsilon^{\nu*}_\lambda
= -g^{\mu\nu} + p_W^\mu p_W^\nu/M_W^2$.

For the off-shell $W$ boson, we consider the process
\begin{equation}
  g(-p_3) + b(-p_2) \to t(p_1) + \bar{\nu}_\ell(p_4) + \ell(p_5) \,,
\end{equation}
at the $2\to 3$ phase-space point
\begin{align}
\label{eq:ps_point_tvl}
\begin{aligned}
  p_1 & = \left( 268.626866667,\ 124.731707317,\ 139.233483668,\ -91.1944719298 \right)\,, \\
  p_2 & = \left(-500,\ 0,\ 0,\ 500 \right) \,, \\
  p_3 & = \left(-500,\ 0,\ 0,\ -500 \right)\,, \\
  p_4 & = \left( 303.529882353,\ 155.345879632,\ 164.502473825,\ 202.328898746 \right)\,, \\
  p_5 & = \left( 427.843250980,\ -280.077586949,\ -303.735957493,\ -111.134426817 \right)\,.
\end{aligned}
\end{align}
Both \cref{eq:ps_point_tw,eq:ps_point_tvl} correspond to $m_t = 170$~GeV. 
For this process we use the parameters given in \cref{eq:inputparameters}. The hard functions at $\mu_R = 1~\GeV$ are (in units of $\GeV^{-2}$)
\begin{equation*}
  \cH^{(0)} = 5.499574562 \cdot 10^{-8} \,, \quad
  \cH^{(1)} = -3.866151306 \cdot 10^{-7} \,, \quad
  \cH^{(2)} = 1.425674283 \cdot 10^{-6} \,,
\end{equation*}
and at $\mu_R = 19~\GeV$ (in units of $\GeV^{-2}$)
\begin{equation*}
  \cH^{(0)} = 5.499574562 \cdot 10^{-8} \,, \quad
  \cH^{(1)} = -1.087997034 \cdot 10^{-7} \,, \quad
  \cH^{(2)} = 1.128585717 \cdot 10^{-7} \,.
\end{equation*}

\bibliographystyle{JHEP}
\bibliography{tbgW_2L}

\providecommand{\href}[2]{#2}\begingroup\raggedright\begin{thebibliography}{100}

\bibitem{CMS:2024ttj}
{\scshape CMS} collaboration, A.~Hayrapetyan et~al., \emph{{Differential cross section measurements for the production of top quark pairs and of additional jets using dilepton events from pp collisions at $\sqrt{s}$ = 13 TeV}}, \href{http://dx.doi.org/10.1007/JHEP02(2025)064}{\emph{JHEP} {\bf 02} (2025) 064}, [\href{http://arxiv.org/abs/2402.08486}{{\tt 2402.08486}}].

\bibitem{ATLAS:2024xkd}
{\scshape ATLAS} collaboration, G.~Aad et~al., \emph{{Measurement of differential cross-sections in $ t\overline{t} $ and $ t\overline{t} $+jets production in the lepton+jets final state in pp collisions at $ \sqrt{s} $ = 13 TeV using 140 fb$^{-1}$ of ATLAS data}}, \href{http://dx.doi.org/10.1007/JHEP08(2024)182}{\emph{JHEP} {\bf 08} (2024) 182}, [\href{http://arxiv.org/abs/2406.19701}{{\tt 2406.19701}}].

\bibitem{CMS:2022lmh}
{\scshape CMS} collaboration, A.~Tumasyan et~al., \emph{{Measurement of the inclusive and differential $\mathrm{t\bar{t}}\gamma$ cross sections in the dilepton channel and effective field theory interpretation in proton-proton collisions at $\sqrt{s}$ =13 TeV}}, \href{http://dx.doi.org/10.1007/JHEP05(2022)091}{\emph{JHEP} {\bf 05} (2022) 091}, [\href{http://arxiv.org/abs/2201.07301}{{\tt 2201.07301}}].

\bibitem{ATLAS:2024hmk}
{\scshape ATLAS} collaboration, G.~Aad et~al., \emph{{Measurements of inclusive and differential cross-sections of $ t\overline{t}\gamma $ production in pp collisions at $ \sqrt{s} $ = 13 TeV with the ATLAS detector}}, \href{http://dx.doi.org/10.1007/JHEP10(2024)191}{\emph{JHEP} {\bf 10} (2024) 191}, [\href{http://arxiv.org/abs/2403.09452}{{\tt 2403.09452}}].

\bibitem{CMS:2022tkv}
{\scshape CMS} collaboration, A.~Tumasyan et~al., \emph{{Measurement of the cross section of top quark-antiquark pair production in association with a W boson in proton-proton collisions at $ \sqrt{s} $ = 13 TeV}}, \href{http://dx.doi.org/10.1007/JHEP07(2023)219}{\emph{JHEP} {\bf 07} (2023) 219}, [\href{http://arxiv.org/abs/2208.06485}{{\tt 2208.06485}}].

\bibitem{ATLAS:2024moy}
{\scshape ATLAS} collaboration, G.~Aad et~al., \emph{{Measurement of the total and differential cross-sections of $ t\overline{t}W $ production in pp collisions at $ \sqrt{s} $ = 13 TeV with the ATLAS detector}}, \href{http://dx.doi.org/10.1007/JHEP05(2024)131}{\emph{JHEP} {\bf 05} (2024) 131}, [\href{http://arxiv.org/abs/2401.05299}{{\tt 2401.05299}}].

\bibitem{CMS:2024ttZ}
{\scshape CMS} collaboration, A.~Hayrapetyan et~al., \emph{{Measurements of inclusive and differential cross sections for top quark production in association with a Z boson in proton-proton collisions at $\sqrt{s}$ = 13 TeV}}, \href{http://dx.doi.org/10.1007/JHEP02(2025)177}{\emph{JHEP} {\bf 02} (2025) 177}, [\href{http://arxiv.org/abs/2410.23475}{{\tt 2410.23475}}].

\bibitem{ATLAS:2023eld}
{\scshape ATLAS} collaboration, G.~Aad et~al., \emph{{Inclusive and differential cross-section measurements of $ t\overline{t}Z $ production in pp collisions at $ \sqrt{s} $ = 13 TeV with the ATLAS detector, including EFT and spin-correlation interpretations}}, \href{http://dx.doi.org/10.1007/JHEP07(2024)163}{\emph{JHEP} {\bf 07} (2024) 163}, [\href{http://arxiv.org/abs/2312.04450}{{\tt 2312.04450}}].

\bibitem{CMS:2024ttH}
{\scshape CMS} collaboration, A.~Hayrapetyan et~al., \emph{{Measurement of the $\mathrm{t\bar{t}}$H and tH production rates in the H $\to$ $\mathrm{b\bar{b}}$ decay channel using proton-proton collision data at $\sqrt{s}$ = 13 TeV}}, \href{http://dx.doi.org/10.1007/JHEP02(2025)097}{\emph{JHEP} {\bf 02} (2025) 097}, [\href{http://arxiv.org/abs/2407.10896}{{\tt 2407.10896}}].

\bibitem{ATLAS:2024ttH}
{\scshape ATLAS} collaboration, G.~Aad et~al., \emph{{Measurement of the associated production of a top-antitop-quark pair and a Higgs boson decaying into a $b\bar{b}$ pair in $pp$ collisions at $\sqrt{s}=13$ TeV using the ATLAS detector at the LHC}}, \href{http://dx.doi.org/10.1140/epjc/s10052-025-13740-x}{\emph{Eur. Phys. J. C} (2025) }, [\href{http://arxiv.org/abs/2407.10904}{{\tt 2407.10904}}].

\bibitem{Badger:2025ilt}
S.~Badger, C.~Brancaccio, M.~Becchetti, M.~Czakon, H.~B. Hartanto, R.~Poncelet et~al., \emph{{Higher-Order QCD Corrections to Top-Quark Pair Production in Association with a Jet}}, \href{http://dx.doi.org/10.1103/tv26-7r8g}{\emph{Phys. Rev. Lett.} {\bf 137} (2026) 021901}, [\href{http://arxiv.org/abs/2511.11431}{{\tt 2511.11431}}].

\bibitem{Buonocore:2023ljm}
L.~Buonocore, S.~Devoto, M.~Grazzini, S.~Kallweit, J.~Mazzitelli, L.~Rottoli et~al., \emph{{Precise Predictions for the Associated Production of a W Boson with a Top-Antitop Quark Pair at the LHC}}, \href{http://dx.doi.org/10.1103/PhysRevLett.131.231901}{\emph{Phys. Rev. Lett.} {\bf 131} (2023) 231901}, [\href{http://arxiv.org/abs/2306.16311}{{\tt 2306.16311}}].

\bibitem{Becchetti:2026awn}
M.~Becchetti et~al., \emph{{NNLO QCD predictions for $t\bar t W$ production at hadron colliders}},  \href{http://arxiv.org/abs/2606.09503}{{\tt 2606.09503}}.

\bibitem{Catani:2022mfv}
S.~Catani, S.~Devoto, M.~Grazzini, S.~Kallweit, J.~Mazzitelli and C.~Savoini, \emph{{Higgs Boson Production in Association with a Top-Antitop Quark Pair in Next-to-Next-to-Leading Order QCD}}, \href{http://dx.doi.org/10.1103/PhysRevLett.130.111902}{\emph{Phys. Rev. Lett.} {\bf 130} (2023) 111902}, [\href{http://arxiv.org/abs/2210.07846}{{\tt 2210.07846}}].

\bibitem{Devoto:2024nhl}
S.~Devoto, M.~Grazzini, S.~Kallweit, J.~Mazzitelli and C.~Savoini, \emph{{Precise predictions for $ t\overline{t}H $ production at the LHC: inclusive cross section and differential distributions}}, \href{http://dx.doi.org/10.1007/JHEP03(2025)189}{\emph{JHEP} {\bf 03} (2025) 189}, [\href{http://arxiv.org/abs/2411.15340}{{\tt 2411.15340}}].

\bibitem{Biello:2026nhj}
C.~Biello, C.~Savoini, C.~Signorile-Signorile and M.~Wiesemann, \emph{{Next-to-next-to-leading order event generation for $ t\overline{t}H $ production with approximate two-loop amplitude}}, \href{http://dx.doi.org/10.1007/JHEP06(2026)070}{\emph{JHEP} {\bf 06} (2026) 070}, [\href{http://arxiv.org/abs/2603.06143}{{\tt 2603.06143}}].

\bibitem{Badger:2022mrb}
S.~Badger, M.~Becchetti, E.~Chaubey, R.~Marzucca and F.~Sarandrea, \emph{{One-loop QCD helicity amplitudes for $pp\to t\bar{t}j$ to $O(\varepsilon^2)$}}, \href{http://dx.doi.org/10.1007/JHEP06(2022)066}{\emph{JHEP} {\bf 06} (2022) 066}, [\href{http://arxiv.org/abs/2201.12188}{{\tt 2201.12188}}].

\bibitem{Bera:2025upg}
S.~Bera, C.~Brancaccio, D.~Canko and H.~B. Hartanto, \emph{{One-loop amplitudes for $t\bar{t}j$ and $t\bar{t}\gamma$ productions at the LHC through $\mathcal{O}(\epsilon^2)$}}, \href{http://dx.doi.org/10.21468/SciPostPhys.19.6.165}{\emph{SciPost Phys.} {\bf 19} (2025) 165}, [\href{http://arxiv.org/abs/2505.10406}{{\tt 2505.10406}}].

\bibitem{Badger:2022hwf}
S.~Badger, M.~Becchetti, E.~Chaubey and R.~Marzucca, \emph{{Two-loop master integrals for a planar topology contributing to $pp \to t\bar{t}j$}}, \href{http://dx.doi.org/10.1007/JHEP01(2023)156}{\emph{JHEP} {\bf 01} (2023) 156}, [\href{http://arxiv.org/abs/2210.17477}{{\tt 2210.17477}}].

\bibitem{Badger:2024fgb}
S.~Badger, M.~Becchetti, N.~Giraudo and S.~Zoia, \emph{{Two-loop integrals for $t\bar{t}$+jet production at hadron colliders in the leading colour approximation}}, \href{http://dx.doi.org/10.1007/JHEP07(2024)073}{\emph{JHEP} {\bf 07} (2024) 073}, [\href{http://arxiv.org/abs/2404.12325}{{\tt 2404.12325}}].

\bibitem{Badger:2024gjs}
S.~Badger, M.~Becchetti, C.~Brancaccio, H.~B. Hartanto and S.~Zoia, \emph{{Numerical evaluation of two-loop QCD helicity amplitudes for $gg\to t\bar{t}g$ at leading colour}}, \href{http://dx.doi.org/10.1007/JHEP03(2025)070}{\emph{JHEP} {\bf 03} (2025) 070}, [\href{http://arxiv.org/abs/2412.13876}{{\tt 2412.13876}}].

\bibitem{Badger:2025ljy}
S.~Badger, M.~Becchetti, C.~Brancaccio, M.~Czakon, H.~B. Hartanto, R.~Poncelet et~al., \emph{{Double virtual QCD corrections to $ t\overline{t} $+jet production at the LHC}}, \href{http://dx.doi.org/10.1007/JHEP05(2026)044}{\emph{JHEP} {\bf 05} (2026) 044}, [\href{http://arxiv.org/abs/2511.11424}{{\tt 2511.11424}}].

\bibitem{Buccioni:2023okz}
F.~Buccioni, P.~A. Kreer, X.~Liu and L.~Tancredi, \emph{{One loop QCD corrections to gg {\textrightarrow} $t\overline{t }H$ at $\mathcal{O}\left({\epsilon }^{2}\right)$}}, \href{http://dx.doi.org/10.1007/JHEP03(2024)093}{\emph{JHEP} {\bf 03} (2024) 093}, [\href{http://arxiv.org/abs/2312.10015}{{\tt 2312.10015}}].

\bibitem{FebresCordero:2023pww}
F.~Febres~Cordero, G.~Figueiredo, M.~Kraus, B.~Page and L.~Reina, \emph{{Two-loop master integrals for leading-color $pp \to t\bar{t}H$ amplitudes with a light-quark loop}}, \href{http://dx.doi.org/10.1007/JHEP07(2024)084}{\emph{JHEP} {\bf 07} (2024) 084}, [\href{http://arxiv.org/abs/2312.08131}{{\tt 2312.08131}}].

\bibitem{Agarwal:2024jyq}
B.~Agarwal, G.~Heinrich, S.~P. Jones, M.~Kerner, S.~Y. Klein, J.~Lang et~al., \emph{{Two-loop amplitudes for $t\bar{t}H$ production: the quark-initiated $N_f$-part}}, \href{http://dx.doi.org/10.1007/JHEP05(2024)013}{\emph{JHEP} {\bf 05} (2024) 013}, [\href{http://arxiv.org/abs/2402.03301}{{\tt 2402.03301}}].

\bibitem{Becchetti:2025osw}
M.~Becchetti, M.~Delto, S.~Ditsch, P.~A. Kreer, M.~Pozzoli and L.~Tancredi, \emph{{One-loop QCD corrections to {\={u}}d {\textrightarrow} $ t\overline{t}W $ at $ \mathcal{O}\left({\varepsilon}^2\right) $}}, \href{http://dx.doi.org/10.1007/JHEP09(2025)126}{\emph{JHEP} {\bf 09} (2025) 126}, [\href{http://arxiv.org/abs/2502.14952}{{\tt 2502.14952}}].

\bibitem{Becchetti:2025qlu}
M.~Becchetti, D.~Canko, V.~Chestnov, T.~Peraro, M.~Pozzoli and S.~Zoia, \emph{{Two-loop Feynman integrals for leading colour $ t\overline{t}W $ production at hadron colliders}}, \href{http://dx.doi.org/10.1007/JHEP07(2025)001}{\emph{JHEP} {\bf 07} (2025) 001}, [\href{http://arxiv.org/abs/2504.13011}{{\tt 2504.13011}}].

\bibitem{Becchetti:2026yxl}
M.~Becchetti, D.~Canko, X.~Chen, V.~Chestnov, M.~Delto, S.~Ditsch et~al., \emph{{Two-loop QCD amplitudes for $t\bar{t}W$ production at the LHC in the leading-colour approximation}},  \href{http://arxiv.org/abs/2608.03746}{{\tt 2608.03746}}.

\bibitem{Bera:2026qxx}
S.~Bera, C.~Brancaccio, D.~Canko, F.~Ripani and S.~Zoia, \emph{{Two-loop integrals for $t\bar{t}\gamma$ production at hadron colliders in the leading-colour approximation}},  \href{http://arxiv.org/abs/2610.42062}{{\tt 2610.42062}}.

\bibitem{Chen:2026bxb}
X.~Chen, M.~Grazzini and S.~Kallweit, \emph{{Two-loop QCD contribution to the quark-initiated production of a top-antitop quark pair and a Higgs boson at the LHC}},  \href{http://arxiv.org/abs/2610.40266}{{\tt 2610.40266}}.

\bibitem{CMS:2014mvm}
{\scshape CMS} collaboration, S.~Chatrchyan et~al., \emph{{Measurement of Jet Multiplicity Distributions in $t\bar{t}$ Production in pp Collisions at $\sqrt{s}=7$ TeV}}, \href{http://dx.doi.org/10.1140/epjc/s10052-014-3014-0}{\emph{Eur. Phys. J. C} {\bf 74} (2015) 3014}, [\href{http://arxiv.org/abs/1404.3171}{{\tt 1404.3171}}].

\bibitem{Alioli:2013mxa}
S.~Alioli, P.~Fernandez, J.~Fuster, A.~Irles, S.-O. Moch, P.~Uwer et~al., \emph{{A new observable to measure the top-quark mass at hadron colliders}}, \href{http://dx.doi.org/10.1140/epjc/s10052-013-2438-2}{\emph{Eur. Phys. J. C} {\bf 73} (2013) 2438}, [\href{http://arxiv.org/abs/1303.6415}{{\tt 1303.6415}}].

\bibitem{Bevilacqua:2017ipv}
G.~Bevilacqua, H.~B. Hartanto, M.~Kraus, M.~Schulze and M.~Worek, \emph{{Top quark mass studies with $t\bar{t}j$ at the LHC}}, \href{http://dx.doi.org/10.1007/JHEP03(2018)169}{\emph{JHEP} {\bf 03} (2018) 169}, [\href{http://arxiv.org/abs/1710.07515}{{\tt 1710.07515}}].

\bibitem{Alioli:2022lqo}
S.~Alioli, J.~Fuster, M.~V. Garzelli, A.~Gavardi, A.~Irles, D.~Melini et~al., \emph{{Phenomenology of $t\bar{t}j+X$ production at the LHC}}, \href{http://dx.doi.org/10.1007/JHEP05(2022)146}{\emph{JHEP} {\bf 05} (2022) 146}, [\href{http://arxiv.org/abs/2202.07975}{{\tt 2202.07975}}].

\bibitem{ATLAS:2015pfy}
{\scshape ATLAS} collaboration, G.~Aad et~al., \emph{{Determination of the top-quark pole mass using $t\bar{t}+1$-jet events collected with the ATLAS experiment in 7 TeV $pp$ collisions}}, \href{http://dx.doi.org/10.1007/JHEP10(2015)121}{\emph{JHEP} {\bf 10} (2015) 121}, [\href{http://arxiv.org/abs/1507.01769}{{\tt 1507.01769}}].

\bibitem{ATLAS:2019guf}
{\scshape ATLAS} collaboration, G.~Aad et~al., \emph{{Measurement of the top-quark mass in $t\bar{t}+1$-jet events collected with the ATLAS detector in $pp$ collisions at $\sqrt{s}=8$ TeV}}, \href{http://dx.doi.org/10.1007/JHEP11(2019)150}{\emph{JHEP} {\bf 11} (2019) 150}, [\href{http://arxiv.org/abs/1905.02302}{{\tt 1905.02302}}].

\bibitem{CMS:2022emx}
{\scshape CMS} collaboration, A.~Tumasyan et~al., \emph{{Measurement of the top quark pole mass using $t\bar{t}$+jet events in the dilepton final state in proton-proton collisions at $\sqrt{s}$ = 13 TeV}}, \href{http://dx.doi.org/10.1007/JHEP07(2023)077}{\emph{JHEP} {\bf 07} (2023) 077}, [\href{http://arxiv.org/abs/2207.02270}{{\tt 2207.02270}}].

\bibitem{Dittmaier:2007wz}
S.~Dittmaier, P.~Uwer and S.~Weinzierl, \emph{{NLO QCD corrections to t anti-t + jet production at hadron colliders}}, \href{http://dx.doi.org/10.1103/PhysRevLett.98.262002}{\emph{Phys. Rev. Lett.} {\bf 98} (2007) 262002}, [\href{http://arxiv.org/abs/hep-ph/0703120}{{\tt hep-ph/0703120}}].

\bibitem{Dittmaier:2008uj}
S.~Dittmaier, P.~Uwer and S.~Weinzierl, \emph{{Hadronic top-quark pair production in association with a hard jet at next-to-leading order QCD: Phenomenological studies for the Tevatron and the LHC}}, \href{http://dx.doi.org/10.1140/epjc/s10052-008-0816-y}{\emph{Eur. Phys. J. C} {\bf 59} (2009) 625--646}, [\href{http://arxiv.org/abs/0810.0452}{{\tt 0810.0452}}].

\bibitem{Melnikov:2010iu}
K.~Melnikov and M.~Schulze, \emph{{NLO QCD corrections to top quark pair production in association with one hard jet at hadron colliders}}, \href{http://dx.doi.org/10.1016/j.nuclphysb.2010.07.003}{\emph{Nucl. Phys. B} {\bf 840} (2010) 129--159}, [\href{http://arxiv.org/abs/1004.3284}{{\tt 1004.3284}}].

\bibitem{Melnikov:2011qx}
K.~Melnikov, A.~Scharf and M.~Schulze, \emph{{Top quark pair production in association with a jet: QCD corrections and jet radiation in top quark decays}}, \href{http://dx.doi.org/10.1103/PhysRevD.85.054002}{\emph{Phys. Rev. D} {\bf 85} (2012) 054002}, [\href{http://arxiv.org/abs/1111.4991}{{\tt 1111.4991}}].

\bibitem{Bevilacqua:2015qha}
G.~Bevilacqua, H.~B. Hartanto, M.~Kraus and M.~Worek, \emph{{Top Quark Pair Production in Association with a Jet with Next-to-Leading-Order QCD Off-Shell Effects at the Large Hadron Collider}}, \href{http://dx.doi.org/10.1103/PhysRevLett.116.052003}{\emph{Phys. Rev. Lett.} {\bf 116} (2016) 052003}, [\href{http://arxiv.org/abs/1509.09242}{{\tt 1509.09242}}].

\bibitem{Bevilacqua:2016jfk}
G.~Bevilacqua, H.~B. Hartanto, M.~Kraus and M.~Worek, \emph{{Off-shell Top Quarks with One Jet at the LHC: A comprehensive analysis at NLO QCD}}, \href{http://dx.doi.org/10.1007/JHEP11(2016)098}{\emph{JHEP} {\bf 11} (2016) 098}, [\href{http://arxiv.org/abs/1609.01659}{{\tt 1609.01659}}].

\bibitem{Kardos:2011qa}
A.~Kardos, C.~Papadopoulos and Z.~Trocsanyi, \emph{{Top quark pair production in association with a jet with NLO parton showering}}, \href{http://dx.doi.org/10.1016/j.physletb.2011.09.080}{\emph{Phys. Lett. B} {\bf 705} (2011) 76--81}, [\href{http://arxiv.org/abs/1101.2672}{{\tt 1101.2672}}].

\bibitem{Alioli:2011as}
S.~Alioli, S.-O. Moch and P.~Uwer, \emph{{Hadronic top-quark pair-production with one jet and parton showering}}, \href{http://dx.doi.org/10.1007/JHEP01(2012)137}{\emph{JHEP} {\bf 01} (2012) 137}, [\href{http://arxiv.org/abs/1110.5251}{{\tt 1110.5251}}].

\bibitem{Czakon:2010td}
M.~Czakon, \emph{{A novel subtraction scheme for double-real radiation at NNLO}}, \href{http://dx.doi.org/10.1016/j.physletb.2010.08.036}{\emph{Phys. Lett. B} {\bf 693} (2010) 259--268}, [\href{http://arxiv.org/abs/1005.0274}{{\tt 1005.0274}}].

\bibitem{Czakon:2014oma}
M.~Czakon and D.~Heymes, \emph{{Four-dimensional formulation of the sector-improved residue subtraction scheme}}, \href{http://dx.doi.org/10.1016/j.nuclphysb.2014.11.006}{\emph{Nucl. Phys. B} {\bf 890} (2014) 152--227}, [\href{http://arxiv.org/abs/1408.2500}{{\tt 1408.2500}}].

\bibitem{Czakon:2019tmo}
M.~Czakon, A.~van Hameren, A.~Mitov and R.~Poncelet, \emph{{Single-jet inclusive rates with exact color at $\mathcal{O}(\alpha_s^4)$}}, \href{http://dx.doi.org/10.1007/JHEP10(2019)262}{\emph{JHEP} {\bf 10} (2019) 262}, [\href{http://arxiv.org/abs/1907.12911}{{\tt 1907.12911}}].

\bibitem{Fadin:1993kt}
V.~S. Fadin, V.~A. Khoze and A.~D. Martin, \emph{{How suppressed are the radiative interference effects in heavy instable particle production?}}, \href{http://dx.doi.org/10.1016/0370-2693(94)90837-0}{\emph{Phys. Lett. B} {\bf 320} (1994) 141--144}.

\bibitem{Fadin:1993dz}
V.~S. Fadin, V.~A. Khoze and A.~D. Martin, \emph{{Interference radiative phenomena in the production of heavy unstable particles}}, \href{http://dx.doi.org/10.1103/PhysRevD.49.2247}{\emph{Phys. Rev. D} {\bf 49} (1994) 2247--2256}.

\bibitem{Melnikov:2009dn}
K.~Melnikov and M.~Schulze, \emph{{NLO QCD corrections to top quark pair production and decay at hadron colliders}}, \href{http://dx.doi.org/10.1088/1126-6708/2009/08/049}{\emph{JHEP} {\bf 08} (2009) 049}, [\href{http://arxiv.org/abs/0907.3090}{{\tt 0907.3090}}].

\bibitem{Campbell:2012uf}
J.~M. Campbell and R.~K. Ellis, \emph{{Top-Quark Processes at NLO in Production and Decay}}, \href{http://dx.doi.org/10.1088/0954-3899/42/1/015005}{\emph{J. Phys. G} {\bf 42} (2015) 015005}, [\href{http://arxiv.org/abs/1204.1513}{{\tt 1204.1513}}].

\bibitem{Czakon:2020qbd}
M.~Czakon, A.~Mitov and R.~Poncelet, \emph{{NNLO QCD corrections to leptonic observables in top-quark pair production and decay}}, \href{http://dx.doi.org/10.1007/JHEP05(2021)212}{\emph{JHEP} {\bf 05} (2021) 212}, [\href{http://arxiv.org/abs/2008.11133}{{\tt 2008.11133}}].

\bibitem{Chen:2021gjv}
L.-B. Chen and J.~Wang, \emph{{Analytic two-loop master integrals for $tW$ production at hadron colliders: I}}, \href{http://dx.doi.org/10.1088/1674-1137/ac2a1e}{\emph{Chin. Phys. C} {\bf 45} (2021) 123106}, [\href{http://arxiv.org/abs/2106.12093}{{\tt 2106.12093}}].

\bibitem{Chen:2022yni}
L.-B. Chen, L.~Chen, J.~Wang and Y.~Wang, \emph{{Analytic two-loop master integrals for $tW$ production at hadron colliders. Part II}}, \href{http://dx.doi.org/10.1007/JHEP02(2023)127}{\emph{JHEP} {\bf 02} (2023) 127}, [\href{http://arxiv.org/abs/2211.13713}{{\tt 2211.13713}}].

\bibitem{Chen:2022pdw}
L.-B. Chen, L.~Chen, J.~Wang and Y.~Wang, \emph{{Analytic two-loop QCD amplitudes for $tW$ production: Leading color and light fermion-loop contributions}}, \href{http://dx.doi.org/10.1103/PhysRevD.106.096029}{\emph{Phys. Rev. D} {\bf 106} (2022) 096029}, [\href{http://arxiv.org/abs/2208.08786}{{\tt 2208.08786}}].

\bibitem{Chen:2022wiu}
L.-B. Chen, L.~Chen, J.~Wang and Y.~Wang, \emph{{Complete two-loop QCD amplitudes for $tW$ production at hadron colliders}}, \href{http://dx.doi.org/10.1007/JHEP07(2023)089}{\emph{JHEP} {\bf 07} (2023) 089}, [\href{http://arxiv.org/abs/2212.07190}{{\tt 2212.07190}}].

\bibitem{Chen:2023dsi}
L.-B. Chen, H.~T. Li, Z.~Li, J.~Wang, Y.~Wang and Q.-f. Wu, \emph{{Analytic third-order QCD corrections to top-quark and semileptonic b{\textrightarrow}u decays}}, \href{http://dx.doi.org/10.1103/PhysRevD.109.L071503}{\emph{Phys. Rev. D} {\bf 109} (2024) L071503}, [\href{http://arxiv.org/abs/2309.00762}{{\tt 2309.00762}}].

\bibitem{Chen:2023osm}
L.~Chen, X.~Chen, X.~Guan and Y.-Q. Ma, \emph{{Top-quark decay at next-to-next-to-next-to-leading order in QCD}}, \href{http://dx.doi.org/10.1103/dvlc-58hx}{\emph{Phys. Rev. D} {\bf 114} (2026) 034005}, [\href{http://arxiv.org/abs/2309.01937}{{\tt 2309.01937}}].

\bibitem{Kleiss:1985yh}
R.~Kleiss and W.~J. Stirling, \emph{{Spinor Techniques for Calculating p anti-p ---{\ensuremath{>}} W+- / Z0 + Jets}}, \href{http://dx.doi.org/10.1016/0550-3213(85)90285-8}{\emph{Nucl. Phys. B} {\bf 262} (1985) 235--262}.

\bibitem{Catani:1998twoloopIR}
S.~Catani, \emph{{The Singular behavior of QCD amplitudes at two loop order}}, \href{http://dx.doi.org/10.1016/S0370-2693(98)00332-3}{\emph{Phys. Lett. B} {\bf 427} (1998) 161--171}, [\href{http://arxiv.org/abs/hep-ph/9802439}{{\tt hep-ph/9802439}}].

\bibitem{Becher:2009IRPRL}
T.~Becher and M.~Neubert, \emph{{Infrared singularities of scattering amplitudes in perturbative QCD}}, \href{http://dx.doi.org/10.1103/PhysRevLett.102.162001}{\emph{Phys. Rev. Lett.} {\bf 102} (2009) 162001}, [\href{http://arxiv.org/abs/0901.0722}{{\tt 0901.0722}}].

\bibitem{Becher:2009IRstructure}
T.~Becher and M.~Neubert, \emph{{On the Structure of Infrared Singularities of Gauge-Theory Amplitudes}}, \href{http://dx.doi.org/10.1088/1126-6708/2009/06/081}{\emph{JHEP} {\bf 06} (2009) 081}, [\href{http://arxiv.org/abs/0903.1126}{{\tt 0903.1126}}].

\bibitem{Becher:2009IRmassive}
T.~Becher and M.~Neubert, \emph{{Infrared singularities of QCD amplitudes with massive partons}}, \href{http://dx.doi.org/10.1103/PhysRevD.79.125004}{\emph{Phys. Rev. D} {\bf 79} (2009) 125004}, [\href{http://arxiv.org/abs/0904.1021}{{\tt 0904.1021}}].

\bibitem{Gardi:2009softanomdim}
E.~Gardi and L.~Magnea, \emph{{Factorization constraints for soft anomalous dimensions in QCD scattering amplitudes}}, \href{http://dx.doi.org/10.1088/1126-6708/2009/03/079}{\emph{JHEP} {\bf 03} (2009) 079}, [\href{http://arxiv.org/abs/0901.1091}{{\tt 0901.1091}}].

\bibitem{Gardi:2009IRreview}
E.~Gardi and L.~Magnea, \emph{{Infrared singularities in QCD amplitudes}}, \href{http://dx.doi.org/10.1393/ncc/i2010-10528-x}{\emph{Nuovo Cim. C} {\bf 32N5-6} (2009) 137--157}, [\href{http://arxiv.org/abs/0908.3273}{{\tt 0908.3273}}].

\bibitem{Catani:2000oneloopmassive}
S.~Catani, S.~Dittmaier and Z.~Trocsanyi, \emph{{One loop singular behavior of QCD and SUSY QCD amplitudes with massive partons}}, \href{http://dx.doi.org/10.1016/S0370-2693(01)00065-X}{\emph{Phys. Lett. B} {\bf 500} (2001) 149--160}, [\href{http://arxiv.org/abs/hep-ph/0011222}{{\tt hep-ph/0011222}}].

\bibitem{Ferroglia:2009twoloopPRL}
A.~Ferroglia, M.~Neubert, B.~D. Pecjak and L.~L. Yang, \emph{{Two-loop divergences of scattering amplitudes with massive partons}}, \href{http://dx.doi.org/10.1103/PhysRevLett.103.201601}{\emph{Phys. Rev. Lett.} {\bf 103} (2009) 201601}, [\href{http://arxiv.org/abs/0907.4791}{{\tt 0907.4791}}].

\bibitem{Ferroglia:2009twoloopJHEP}
A.~Ferroglia, M.~Neubert, B.~D. Pecjak and L.~L. Yang, \emph{{Two-loop divergences of massive scattering amplitudes in non-abelian gauge theories}}, \href{http://dx.doi.org/10.1088/1126-6708/2009/11/062}{\emph{JHEP} {\bf 11} (2009) 062}, [\href{http://arxiv.org/abs/0908.3676}{{\tt 0908.3676}}].

\bibitem{Nogueira:1991qform}
P.~Nogueira, \emph{{Automatic Feynman Graph Generation}}, \href{http://dx.doi.org/10.1006/jcph.1993.1074}{\emph{J. Comput. Phys.} {\bf 105} (1993) 279--289}.

\bibitem{Ruijl:2017form42}
B.~Ruijl, T.~Ueda and J.~Vermaseren, \emph{{FORM version 4.2}},  \href{http://arxiv.org/abs/1707.06453}{{\tt 1707.06453}}.

\bibitem{Peraro:2019projectors}
T.~Peraro and L.~Tancredi, \emph{{Physical projectors for multi-leg helicity amplitudes}}, \href{http://dx.doi.org/10.1007/JHEP07(2019)114}{\emph{JHEP} {\bf 07} (2019) 114}, [\href{http://arxiv.org/abs/1906.03298}{{\tt 1906.03298}}].

\bibitem{Peraro:2020tensordecomp}
T.~Peraro and L.~Tancredi, \emph{{Tensor decomposition for bosonic and fermionic scattering amplitudes}}, \href{http://dx.doi.org/10.1103/PhysRevD.103.054042}{\emph{Phys. Rev. D} {\bf 103} (2021) 054042}, [\href{http://arxiv.org/abs/2012.00820}{{\tt 2012.00820}}].

\bibitem{vonManteuffel:2014ixa}
A.~von Manteuffel and R.~M. Schabinger, \emph{{A novel approach to integration by parts reduction}}, \href{http://dx.doi.org/10.1016/j.physletb.2015.03.029}{\emph{Phys. Lett. B} {\bf 744} (2015) 101--104}, [\href{http://arxiv.org/abs/1406.4513}{{\tt 1406.4513}}].

\bibitem{Peraro:2016wsq}
T.~Peraro, \emph{{Scattering amplitudes over finite fields and multivariate functional reconstruction}}, \href{http://dx.doi.org/10.1007/JHEP12(2016)030}{\emph{JHEP} {\bf 12} (2016) 030}, [\href{http://arxiv.org/abs/1608.01902}{{\tt 1608.01902}}].

\bibitem{Peraro:2019svx}
T.~Peraro, \emph{{FiniteFlow: multivariate functional reconstruction using finite fields and dataflow graphs}}, \href{http://dx.doi.org/10.1007/JHEP07(2019)031}{\emph{JHEP} {\bf 07} (2019) 031}, [\href{http://arxiv.org/abs/1905.08019}{{\tt 1905.08019}}].

\bibitem{Chetyrkin:1981qh}
K.~G. Chetyrkin and F.~V. Tkachov, \emph{{Integration by parts: The algorithm to calculate $\beta$-functions in 4 loops}}, \href{http://dx.doi.org/10.1016/0550-3213(81)90199-1}{\emph{Nucl. Phys. B} {\bf 192} (1981) 159--204}.

\bibitem{Tkachov:1981wb}
F.~V. Tkachov, \emph{{A theorem on analytical calculability of 4-loop renormalization group functions}}, \href{http://dx.doi.org/10.1016/0370-2693(81)90288-4}{\emph{Phys. Lett. B} {\bf 100} (1981) 65--68}.

\bibitem{Laporta:2000dsw}
S.~Laporta, \emph{{High-precision calculation of multiloop Feynman integrals by difference equations}}, \href{http://dx.doi.org/10.1016/S0217-751X(00)00215-7}{\emph{Int. J. Mod. Phys. A} {\bf 15} (2000) 5087--5159}, [\href{http://arxiv.org/abs/hep-ph/0102033}{{\tt hep-ph/0102033}}].

\bibitem{Wu:2023upw}
Z.~Wu, J.~B{\"o}hm, R.~Ma, H.~Xu and Y.~Zhang, \emph{{NeatIBP 1.0, a package generating small-size integration-by-parts relations for Feynman integrals}}, \href{http://dx.doi.org/10.1016/j.cpc.2023.108999}{\emph{Comput. Phys. Commun.} {\bf 295} (2024) 108999}, [\href{http://arxiv.org/abs/2305.08783}{{\tt 2305.08783}}].

\bibitem{Lee:2013mka}
R.~N. Lee, \emph{{LiteRed 1.4: a powerful tool for reduction of multiloop integrals}}, \href{http://dx.doi.org/10.1088/1742-6596/523/1/012059}{\emph{J. Phys. Conf. Ser.} {\bf 523} (2014) 012059}, [\href{http://arxiv.org/abs/1310.1145}{{\tt 1310.1145}}].

\bibitem{Abreu:2018zmy}
S.~Abreu, J.~Dormans, F.~Febres~Cordero, H.~Ita and B.~Page, \emph{{Analytic Form of Planar Two-Loop Five-Gluon Scattering Amplitudes in QCD}}, \href{http://dx.doi.org/10.1103/PhysRevLett.122.082002}{\emph{Phys. Rev. Lett.} {\bf 122} (2019) 082002}, [\href{http://arxiv.org/abs/1812.04586}{{\tt 1812.04586}}].

\bibitem{Badger:2021nhg}
S.~Badger, H.~B. Hartanto and S.~Zoia, \emph{{Two-Loop QCD Corrections to Wbb{\textasciimacron} Production at Hadron Colliders}}, \href{http://dx.doi.org/10.1103/PhysRevLett.127.012001}{\emph{Phys. Rev. Lett.} {\bf 127} (2021) 012001}, [\href{http://arxiv.org/abs/2102.02516}{{\tt 2102.02516}}].

\bibitem{Badger:2021imn}
S.~Badger, C.~Br{\o}nnum-Hansen, D.~Chicherin, T.~Gehrmann, H.~B. Hartanto, J.~Henn et~al., \emph{{Virtual QCD corrections to gluon-initiated diphoton plus jet production at hadron colliders}}, \href{http://dx.doi.org/10.1007/JHEP11(2021)083}{\emph{JHEP} {\bf 11} (2021) 083}, [\href{http://arxiv.org/abs/2106.08664}{{\tt 2106.08664}}].

\bibitem{Kotikov:1990kg}
A.~V. Kotikov, \emph{{Differential equations method: New technique for massive Feynman diagrams calculation}}, \href{http://dx.doi.org/10.1016/0370-2693(91)90413-K}{\emph{Phys. Lett. B} {\bf 254} (1991) 158--164}.

\bibitem{Remiddi:1997ny}
E.~Remiddi, \emph{{Differential equations for Feynman graph amplitudes}}, \href{http://dx.doi.org/10.1007/BF03185566}{\emph{Nuovo Cim. A} {\bf 110} (1997) 1435--1452}, [\href{http://arxiv.org/abs/hep-th/9711188}{{\tt hep-th/9711188}}].

\bibitem{Gehrmann:1999as}
T.~Gehrmann and E.~Remiddi, \emph{{Differential equations for two loop four point functions}}, \href{http://dx.doi.org/10.1016/S0550-3213(00)00223-6}{\emph{Nucl. Phys. B} {\bf 580} (2000) 485--518}, [\href{http://arxiv.org/abs/hep-ph/9912329}{{\tt hep-ph/9912329}}].

\bibitem{Henn:2013pwa}
J.~M. Henn, \emph{{Multiloop integrals in dimensional regularization made simple}}, \href{http://dx.doi.org/10.1103/PhysRevLett.110.251601}{\emph{Phys. Rev. Lett.} {\bf 110} (2013) 251601}, [\href{http://arxiv.org/abs/1304.1806}{{\tt 1304.1806}}].

\bibitem{Liu:2017jxz}
X.~Liu, Y.-Q. Ma and C.-Y. Wang, \emph{{A Systematic and Efficient Method to Compute Multi-loop Master Integrals}}, \href{http://dx.doi.org/10.1016/j.physletb.2018.02.026}{\emph{Phys. Lett. B} {\bf 779} (2018) 353--357}, [\href{http://arxiv.org/abs/1711.09572}{{\tt 1711.09572}}].

\bibitem{Liu:2022chg}
X.~Liu and Y.-Q. Ma, \emph{{AMFlow: A Mathematica package for Feynman integrals computation via auxiliary mass flow}}, \href{http://dx.doi.org/10.1016/j.cpc.2022.108565}{\emph{Comput. Phys. Commun.} {\bf 283} (2023) 108565}, [\href{http://arxiv.org/abs/2201.11669}{{\tt 2201.11669}}].

\bibitem{Moriello:2019yhu}
F.~Moriello, \emph{{Generalised power series expansions for the elliptic planar families of Higgs + jet production at two loops}}, \href{http://dx.doi.org/10.1007/JHEP01(2020)150}{\emph{JHEP} {\bf 01} (2020) 150}, [\href{http://arxiv.org/abs/1907.13234}{{\tt 1907.13234}}].

\bibitem{Hidding:2020ytt}
M.~Hidding, \emph{{DiffExp, a Mathematica package for computing Feynman integrals in terms of one-dimensional series expansions}}, \href{http://dx.doi.org/10.1016/j.cpc.2021.108125}{\emph{Comput. Phys. Commun.} {\bf 269} (2021) 108125}, [\href{http://arxiv.org/abs/2006.05510}{{\tt 2006.05510}}].

\bibitem{Buccioni:2019sur}
F.~Buccioni, J.-N. Lang, J.~M. Lindert, P.~Maierh{\"o}fer, S.~Pozzorini, H.~Zhang et~al., \emph{{OpenLoops 2}}, \href{http://dx.doi.org/10.1140/epjc/s10052-019-7306-2}{\emph{Eur. Phys. J. C} {\bf 79} (2019) 866}, [\href{http://arxiv.org/abs/1907.13071}{{\tt 1907.13071}}].

\bibitem{Brucherseifer:2013iv}
M.~Brucherseifer, F.~Caola and K.~Melnikov, \emph{{$\mathcal{O}(\alpha_s^2)$ corrections to fully-differential top quark decays}}, \href{http://dx.doi.org/10.1007/JHEP04(2013)059}{\emph{JHEP} {\bf 04} (2013) 059}, [\href{http://arxiv.org/abs/1301.7133}{{\tt 1301.7133}}].

\bibitem{Bevilacqua:2011xh}
G.~Bevilacqua, M.~Czakon, M.~V. Garzelli, A.~van Hameren, A.~Kardos, C.~G. Papadopoulos et~al., \emph{{HELAC-NLO}}, \href{http://dx.doi.org/10.1016/j.cpc.2012.10.033}{\emph{Comput. Phys. Commun.} {\bf 184} (2013) 986--997}, [\href{http://arxiv.org/abs/1110.1499}{{\tt 1110.1499}}].

\bibitem{Breso-Pla:2024pda}
V.~Bres{\'o}-Pla, G.~Heinrich, V.~Magerya and A.~Olsson, \emph{{Interpolating amplitudes}}, \href{http://dx.doi.org/10.21468/SciPostPhys.19.5.123}{\emph{SciPost Phys.} {\bf 19} (2025) 123}, [\href{http://arxiv.org/abs/2412.09534}{{\tt 2412.09534}}].

\bibitem{Ma:2025mog}
Y.-Q. Ma, C.-H. Qin, A.~Tan and K.~Yan, \emph{{Reduction of {\ensuremath{\epsilon}}-expanded Feynman integrals}}, \href{http://dx.doi.org/10.1007/JHEP02(2026)144}{\emph{JHEP} {\bf 02} (2026) 144}, [\href{http://arxiv.org/abs/2504.16766}{{\tt 2504.16766}}].

\bibitem{Bera:2026iqf}
S.~Bera and H.~B. Hartanto, \emph{{Two-loop QCD amplitudes for $pp\to\gamma\gamma$ with a top-quark loop}},  \href{http://arxiv.org/abs/2611.32553}{{\tt 2611.32553}}.

\bibitem{Gorges:2023zgv}
L.~G{\"o}rges, C.~Nega, L.~Tancredi and F.~J. Wagner, \emph{{On a procedure to derive $\epsilon$-factorised differential equations beyond polylogarithms}}, \href{http://dx.doi.org/10.1007/JHEP07(2023)206}{\emph{JHEP} {\bf 07} (2023) 206}, [\href{http://arxiv.org/abs/2305.14090}{{\tt 2305.14090}}].

\bibitem{Dlapa:2022wdu}
C.~Dlapa, J.~M. Henn and F.~J. Wagner, \emph{{An algorithmic approach to finding canonical differential equations for elliptic Feynman integrals}}, \href{http://dx.doi.org/10.1007/JHEP08(2023)120}{\emph{JHEP} {\bf 08} (2023) 120}, [\href{http://arxiv.org/abs/2211.16357}{{\tt 2211.16357}}].

\bibitem{Frellesvig:2023iwr}
H.~Frellesvig and S.~Weinzierl, \emph{{On $\varepsilon$-factorised bases and pure Feynman integrals}}, \href{http://dx.doi.org/10.21468/SciPostPhys.16.6.150}{\emph{SciPost Phys.} {\bf 16} (2024) 150}, [\href{http://arxiv.org/abs/2301.02264}{{\tt 2301.02264}}].

\bibitem{e-collaboration:2025frv}
{\scshape $\varepsilon$} collaboration, I.~Bree, F.~Gasparotto, A.~Matija{\v{s}}i{\'c}, P.~Mazloumi, D.~Melnichenko, S.~P{\"o}gel et~al., \emph{{Geometric Bookkeeping Guide to Feynman Integral Reduction and $\epsilon$-Factorized Differential Equations}}, \href{http://dx.doi.org/10.1103/pyt8-d7rt}{\emph{Phys. Rev. Lett.} {\bf 136} (2026) 241602}, [\href{http://arxiv.org/abs/2506.09124}{{\tt 2506.09124}}].

\bibitem{Duhr:2025lbz}
C.~Duhr, S.~Maggio, C.~Nega, B.~Sauer, L.~Tancredi and F.~J. Wagner, \emph{{Aspects of canonical differential equations for Calabi-Yau geometries and beyond}}, \href{http://dx.doi.org/10.1007/JHEP06(2025)128}{\emph{JHEP} {\bf 06} (2025) 128}, [\href{http://arxiv.org/abs/2503.20655}{{\tt 2503.20655}}].

\bibitem{Chen:2025hzq}
J.~Chen, L.~L. Yang and Y.~Zhang, \emph{{On an approach to canonicalizing elliptic Feynman integrals}}, \href{http://dx.doi.org/10.1007/JHEP04(2026)077}{\emph{JHEP} {\bf 04} (2026) 077}, [\href{http://arxiv.org/abs/2503.23720}{{\tt 2503.23720}}].

\bibitem{Forner:2026vby}
F.~Forner, C.~C. Mella, C.~Nega, L.~Tancredi and F.~J. Wagner, \emph{{Integrand analysis, leading singularities and canonical bases beyond polylogarithms}}, \href{http://dx.doi.org/10.1007/JHEP10(2026)213}{\emph{JHEP} {\bf 10} (2026) 213}, [\href{http://arxiv.org/abs/2604.25270}{{\tt 2604.25270}}].

\bibitem{Buccioni:2026zva}
F.~Buccioni, C.~Nega, B.~Sauer, L.~Tancredi and F.~J. Wagner, \emph{{Analytic two-loop corrections to top-quark pair production at hadron colliders}},  \href{http://arxiv.org/abs/2610.32543}{{\tt 2610.32543}}.

\bibitem{Badger:2021owl}
S.~Badger, E.~Chaubey, H.~B. Hartanto and R.~Marzucca, \emph{{Two-loop leading colour QCD helicity amplitudes for top quark pair production in the gluon fusion channel}}, \href{http://dx.doi.org/10.1007/JHEP06(2021)163}{\emph{JHEP} {\bf 06} (2021) 163}, [\href{http://arxiv.org/abs/2102.13450}{{\tt 2102.13450}}].

\bibitem{Gray:1990yh}
N.~Gray, D.~J. Broadhurst, W.~Grafe and K.~Schilcher, \emph{{Three Loop Relation of Quark (Modified) Ms and Pole Masses}}, \href{http://dx.doi.org/10.1007/BF01614703}{\emph{Z. Phys. C} {\bf 48} (1990) 673--680}.

\bibitem{Melnikov:2000zc}
K.~Melnikov and T.~van Ritbergen, \emph{{The Three loop on-shell renormalization of QCD and QED}}, \href{http://dx.doi.org/10.1016/S0550-3213(00)00526-5}{\emph{Nucl. Phys. B} {\bf 591} (2000) 515--546}, [\href{http://arxiv.org/abs/hep-ph/0005131}{{\tt hep-ph/0005131}}].

\bibitem{Czakon:2007ej}
M.~Czakon, A.~Mitov and S.~Moch, \emph{{Heavy-quark production in massless quark scattering at two loops in QCD}}, \href{http://dx.doi.org/10.1016/j.physletb.2007.06.020}{\emph{Phys. Lett. B} {\bf 651} (2007) 147--159}, [\href{http://arxiv.org/abs/0705.1975}{{\tt 0705.1975}}].

\bibitem{Czakon:2007wk}
M.~Czakon, A.~Mitov and S.~Moch, \emph{{Heavy-quark production in gluon fusion at two loops in QCD}}, \href{http://dx.doi.org/10.1016/j.nuclphysb.2008.02.001}{\emph{Nucl. Phys. B} {\bf 798} (2008) 210--250}, [\href{http://arxiv.org/abs/0707.4139}{{\tt 0707.4139}}].

\bibitem{Badger:2016uuq}
S.~Badger, \emph{{Automating QCD amplitudes with on-shell methods}}, \href{http://dx.doi.org/10.1088/1742-6596/762/1/012057}{\emph{J. Phys. Conf. Ser.} {\bf 762} (2016) 012057}, [\href{http://arxiv.org/abs/1605.02172}{{\tt 1605.02172}}].

\bibitem{Hartanto:2019uvl}
H.~B. Hartanto, S.~Badger, C.~Br{\o}nnum-Hansen and T.~Peraro, \emph{{A numerical evaluation of planar two-loop helicity amplitudes for a W-boson plus four partons}}, \href{http://dx.doi.org/10.1007/JHEP09(2019)119}{\emph{JHEP} {\bf 09} (2019) 119}, [\href{http://arxiv.org/abs/1906.11862}{{\tt 1906.11862}}].

\end{thebibliography}\endgroup

\end{document}